\documentclass[11pt,a4paper]{article}

\usepackage[margin=24mm]{geometry}
\usepackage{amsmath,amssymb,amsthm,mathtools,bm}
\usepackage{booktabs,multirow,array}
\usepackage{graphicx}
\usepackage{xcolor}
\usepackage{float}

\usepackage[hidelinks]{hyperref}
\usepackage{microtype}
\usepackage{caption}
\usepackage{subcaption}
\usepackage{placeins}
\usepackage{tikz}
\floatstyle{ruled}
\newfloat{algorithm}{tbp}{loa}
\floatname{algorithm}{Algorithm}
\newcommand{\paperkeywords}{Null-collision Monte Carlo, Particle-in-cell Monte Carlo collisions (\texorpdfstring{PIC--MCC}{PIC-MCC}), Time discretization error, Electron swarm simulations, Operator splitting, Backward error analysis, Linear Boltzmann equation, Majorant invariance}
\hypersetup{
  pdftitle={Time-Step Bias and Majorant-Invariant Algorithms for Null-Collision Monte Carlo},
  pdfkeywords={\paperkeywords}
}

\allowdisplaybreaks[2]

\newcommand{\dd}{\mathrm{d}}
\newcommand{\e}{\mathrm{e}}
\newcommand{\E}{\mathbb{E}}
\newcommand{\Pp}{\mathbb{P}}
\newcommand{\Var}{\operatorname{Var}}
\newcommand{\one}{\bm{1}}
\newcommand{\norm}[1]{\left\lVert #1 \right\rVert}
\newcommand{\comm}[2]{\left[#1,#2\right]}
\newcommand{\Ocal}{\mathcal{O}}
\newcommand{\Td}{\,\mathrm{Td}}
\newcommand{\eV}{\,\mathrm{eV}}
\newcommand{\scheme}[1]{\textsf{#1}}

\newtheorem{proposition}{Proposition}
\theoremstyle{remark}
\newtheorem{remark}{Remark}

\title{Time-Step Bias and Majorant-Invariant Algorithms\\for Null-Collision Monte Carlo}
\author{%
  \normalsize Zhengqin Zhu$^{a}$, Hanlin Li$^{a}$, Zhonghe Jiang$^{a,}$\thanks{Corresponding author. Email: \href{mailto:zhhjiang@hust.edu.cn}{zhhjiang@hust.edu.cn}},
  Wei Jiang$^{b}$, Shengyao Deng$^{a}$, Ziyang Wu$^{a}$\\[5pt]
  \small $^{a}$State Key Laboratory of Advanced Electromagnetic Technology,\\
  \small International Joint Research Laboratory of Magnetic Confinement Fusion and Plasma Physics,\\
  \small School of Electrical and Electronic Engineering, Huazhong University of Science and Technology,\\
  \small Wuhan 430074, China\\
  \small $^{b}$School of Physics, Huazhong University of Science and Technology, Wuhan 430074, China%
}
\date{}

\begin{document}
\maketitle

\begin{abstract}
Particle-in-cell simulations with Monte Carlo collisions (PIC--MCC) commonly limit the probability of a collision test to $5\%$ per timestep. Near this limit, the single-candidate scheme of Vahedi and Surendra overpredicts ionization rates by $2$--$6\%$ in uniform-field argon and helium swarms. Backward error analysis shows that discarding collision candidates reduces drag and drives more electrons above the ionization threshold. Excess relaxation partly offsets this heating, so correcting the mean candidate count alone can increase the absolute bias.

This error analysis guides the design of collision schedules that use one field push per interior step and preserve the expected propagation across all admissible values of the majorant collision frequency $\Lambda$. Midpoint Poisson sampling (\scheme{midP}) eliminates collision truncation but leaves a field--collision splitting error. For steps $h$ with $\Lambda h\le1$, placing up to two tests at the endpoints (\scheme{end2}) allows collision and splitting errors to cancel in the swarm growth rate. Allowing a third test (\scheme{end3}) eliminates the leading growth-rate error independently of the relaxation scales, yielding third-order accuracy in the growth rate and second-order accuracy in the step-boundary distribution.

A spectral criterion correctly predicts a reversal in growth-rate accuracy between \scheme{midP} and \scheme{end2} as the reduced field in nitrogen increases from 80 to $150\Td$. At a $1\%$ ionization-count bias tolerance, switching from the single-candidate scheme to \scheme{end3} increases the allowable collision timestep by a factor of about 108 in argon at $30\Td$ and 199 in nitrogen at $80\Td$.
\end{abstract}

\section{Introduction}
\label{sec:intro}

Particle-in-cell simulations with Monte Carlo collisions (PIC--MCC) are widely used to model low-temperature plasmas~\cite{birdsall1991,donko2011,vass2022}. Monte Carlo collisions can enhance numerical thermalization in self-consistent PIC simulations~\cite{turner2006}. To isolate the bias introduced by the collision timestep, we study electron swarms in prescribed fields, where the particles do not feed back on the field. A common guideline limits the probability of testing a particle for a collision to about 5\% per step~\cite{vass2022}. We find that even at this limit, the standard single-candidate scheme overpredicts the ionization rate by nearly 6\% in a uniform-field argon swarm.

The origin of this bias lies in how a fixed timestep $h$ changes the statistics of collision candidates. Electron--neutral cross sections vary strongly with energy, so PIC--MCC codes often use Skullerud's null-collision method~\cite{skullerud1968} to avoid integrating the collision frequency along each trajectory. Let $\nu(v)=\sum_i\nu_i(v)$ be the total physical collision frequency at speed $v$ and $\nu_{\max}=\sup_v\nu(v)$ its supremum over the modeled velocity domain. The method generates Poisson candidates at a constant rate $\Lambda\ge\nu_{\max}$, called the majorant collision frequency. Each candidate produces a collision in channel $i$ with probability $\nu_i(v)/\Lambda$ or a null collision that leaves the velocity unchanged. The sampling rate $\Lambda$ can therefore be varied independently of the physical maximum $\nu_{\max}$.

In continuous time, this procedure implements uniformization of a Markov process~\cite{grossmiller1984}. Exact propagation between candidate times yields the same evolution under the linear Boltzmann equation for every valid majorant~\cite{longo2002}. Electron swarm codes such as Magboltz and METHES sample free flights in continuous time~\cite{biagi1999,rabie2016}, avoiding the bias from limiting each particle to one candidate per step. In PIC--MCC, synchronization with field updates motivates collision schedules that fit within a global timestep.

The fixed-step scheme of Vahedi and Surendra (V\&S)~\cite{vahedi1995} breaks this invariance by testing each particle at most once per step, with probability $1-\e^{-\Lambda h}$. At $\chi=\Lambda h=0.05$, only 0.12\% of Poisson steps contain two or more candidates, yet the fraction of \emph{candidates} discarded is $[\chi-(1-\e^{-\chi})]/\chi\simeq2.46\%$~\cite{roucka2011}.

In direct simulation Monte Carlo (DSMC) for dilute gases, Green--Kubo analysis predicts a quadratic dependence of transport-coefficient errors on the timestep~\cite{hadji2000}, consistent with numerical experiments~\cite{garcia2000}. In fixed-step null-collision methods, truncating the candidate count introduces an additional error that can be first order in $h$.

Rou\v{c}ka and Hrach~\cite{roucka2011} showed in a constant-frequency model with velocity reset that the drift and energy errors depend on when the particles are observed. Raising the test probability to $\chi$ restored the mean candidate count but could worsen the time-averaged drift. Parodi and Petronio~\cite{parodi2025} examined finite-step count statistics and their dependence on the majorant in PIC--MCC. When collision frequencies depend on energy, however, two questions remain: how can discarding candidates lead to \emph{more} ionization, and what part of that bias can be detected by varying the majorant?

Backward error analysis~\cite{hairer2006,debussche2012} separates two competing effects: reduced drag populates the ionizing tail of the electron energy distribution function (EEDF), while excess relaxation partly offsets this heating. Varying the majorant at fixed $h$ exposes only the heating term at leading order. In argon at a reduced field $E/n_g=30\Td$ ($n_g$ is the neutral density and $1\Td=10^{-21}\,\mathrm{V\,m^2}$), restoring the mean candidate count removes this heating contribution and turns a $5.8\%$ overprediction into a $6.7\%$ underprediction near the conventional limit.

The number and timing of candidate tests define a \emph{collision schedule}. Multi-candidate sampling is available in AlgoPlasma~\cite{zhao2026}. In Longo's continuous-time representation~\cite{longo2002}, conditional on the count, the candidate times are the order statistics of independent uniform draws (Appendix~\ref{app:operators}, Eq.~\eqref{eq:coupled_dyson}). Advancing between them~\cite{roucka2011,palacky2025} divides the field push into a random number of segments.

For fixed-step PIC--MCC, we propose the midpoint Poisson schedule (\scheme{midP}). We draw $N\sim\operatorname{Pois}(\Lambda h)$ and process all $N$ tests at the V\&S leapfrog midpoint, each using the velocity left by the preceding test. To our knowledge, this combination of a full Poisson count, sequential midpoint tests, and one uninterrupted field push per interior step has not previously been proposed as a direct replacement for the V\&S collision stage. This is the limit of V\&S collision subcycling at a fixed midpoint. Comparing it with continuous-time evolution isolates the Strang splitting error~\cite{strang1968}.

Can a bounded number of tests yield a more accurate growth rate than \scheme{midP}? By placing tests at the two ends of a field push, we can control how collision and splitting errors combine in the growing mode. With at most two tests (\scheme{end2}), the resulting gain depends on the relative rates of momentum and energy relaxation; with at most three (\scheme{end3}), the leading growth-rate error is canceled independently of those rates.

Sections~\ref{sec:theory}--\ref{sec:vs_results} trace the V\&S bias to the ionizing tail. Section~\ref{sec:algorithms} derives the endpoint schedules. Section~\ref{sec:algo_results} tests their predictions for growth, reaction counts and transport, and Section~\ref{sec:pic_compat} examines when larger collision steps save work in PIC--MCC.

\section{Time-Step Bias of the Single-Candidate Scheme}
\label{sec:theory}

We separate the error introduced by a single collision test from the error of coupling collisions to field acceleration. We then ask which contributions a change of majorant reveals in steady reaction rates and event counts. Table~\ref{tab:notation} summarizes the notation. We use $\chi=\Lambda h$ for the candidate count law and report pure-gas benchmark steps as $\chi_0=\Lambda_0 h$ so that a fixed $\chi_0$ corresponds to the same physical timestep when we vary the sampling majorant. The two coincide at $\Lambda=\Lambda_0$.

\begin{table}[!htbp]
  \centering
  \caption{Core notation used across the theoretical analysis and benchmarks. Channel rates are per electron ($\mathrm{s}^{-1}$).}
  \label{tab:notation}
  \footnotesize
  \setlength{\tabcolsep}{5pt}
  \begin{tabular}{@{}ll@{}}
    \toprule
    Symbol & Definition \\
    \midrule
    $h,\;\xi=E/n_g$ & Timestep and reduced electric field at neutral density $n_g$ \\
    $\nu_i(v),\;\nu(v)$ & Channel and total physical collision frequencies at speed $v$ \\
    $\nu_{\max}=\sup_v\nu(v)$ & Supremum of the total physical collision frequency \\
    $\Lambda\ge\nu_{\max}$ & Majorant collision frequency (Poisson candidate rate) \\
    $\Lambda_0$ & Tight reference majorant (Section~\ref{sec:phys_model}) \\
    $\chi=\Lambda h,\;\chi_0=\Lambda_0 h$ & Sampling and reference step parameters \\
    $\beta(\chi)=(1-\e^{-\chi})/\chi$ & V\&S candidate retention factor \\
    \midrule
    $A,\;L,\;G=A+L$ & Field, collision and total generators \\
    $P_\Lambda=I+L/\Lambda$ & Single-candidate transition operator \\
    $F=\e^{hA},\;F_{h/2}=\e^{hA/2}$ & Full and half field pushes \\
    $f_*,\;f_h,\;\psi$ & Continuous and discrete right modes and continuous left mode \\
    $\lambda,\;\kappa_h$ & Principal growth rate and discrete multiplier \\
    \midrule
    $R_{i,h}^{\mathrm{dist}},\;R_{i,h}^{\mathrm{count}}$ & Step-boundary rate integral and exposure-normalized count rate \\
    $s_i=\xi\partial_\xi\ln R_i$ & Logarithmic field sensitivity of channel $i$ \\
    $W_{\mathrm{F},h},\;\bar W_{\mathrm{F},h}$ & Step-boundary and orbit-averaged flux drift velocities \\
    \bottomrule
  \end{tabular}
\end{table}

\subsection{Pure-collision propagation and counting}
\label{sec:pure_collision}

We begin by isolating the collision substep in the absence of an electric field. The electron velocity distribution $f$ is written in forward column-vector notation and normalized so that $\one^{\mathsf{T}} f = 1$ when particle number is conserved, where $\one^{\mathsf T} f = \int f(\bm{v})\,\dd^3\bm{v}$ is the velocity-space integral. We use $\psi^{\mathsf T}f$ for the dual pairing in continuous velocity space and $G^{\mathsf T}$ for the corresponding adjoint. The notation also applies to the discretized operators, with left modes represented by rows. For a uniform neutral gas of density $n_g$, the linear Boltzmann collision generator is given by
\begin{equation}
  (Lf)(\bm{v}) = \sum_i \int \mathcal{K}_i(\bm{v} \mid \bm{v}')\,\nu_i(v') f(\bm{v}')\,\dd^3\bm{v}' - \nu(v) f(\bm{v}),
  \qquad \nu(v) = \sum_i \nu_i(v).
  \label{eq:generator}
\end{equation}
Here $v=|\bm{v}|$ and $v'=|\bm{v}'|$ are speeds. The quantity $\nu_i(v')$ is the collision frequency of channel $i$ at incident speed $v'$ (averaged over the thermal neutral distribution when the neutral gas temperature $T_g > 0$), and $\mathcal{K}_i(\bm{v} \mid \bm{v}')$ is the post-collision velocity kernel, weighted by the number of outgoing electrons in channel $i$. Let $\nu_{\max}$ denote the supremum of the total collision frequency over the modeled velocity domain, and choose a constant sampling majorant $\Lambda \ge \nu_{\max}$. The collision substep uses the timestep $h$ as its integration interval.

The expected population update for one candidate test is $P_\Lambda = I + L/\Lambda$. This is a Markov operator when collisions conserve particle number. For each incident electron, the test executes channel $i$ with probability $\nu_i(v')/\Lambda$. A null outcome, with probability $1-\nu(v')/\Lambda$, leaves the electron unchanged. We define the dimensionless step size $\chi$ and the candidate retention factor $\beta(\chi)$ as
\begin{equation}
  \chi = \Lambda h, \qquad \beta(\chi) = \frac{1 - \e^{-\chi}}{\chi}, \qquad b_\Lambda(h) = h\beta(\chi).
  \label{eq:beta_def}
\end{equation}
The standard V\&S scheme applies one candidate test over a substep $h$ with probability $1 - \e^{-\chi}$, whereas exact continuous-time uniformization draws a Poisson count $N \sim \operatorname{Pois}(\chi)$ and applies $P_\Lambda$ sequentially $N$ times. Thus $\beta(\chi)$ is the ratio of the mean number of candidates retained by V\&S to the Poisson mean $\chi$, and the fraction of candidates discarded is $1-\beta(\chi)$. Averaging over the candidate count produces the two propagators for collisions alone,
\begin{align}
  K_\Lambda(h) &= \e^{-\chi} I + (1 - \e^{-\chi}) P_\Lambda = I + b_\Lambda(h) L,
  \label{eq:vs_prop} \\
  U_L(h) &= \sum_{n=0}^{\infty} \frac{\e^{-\chi} \chi^n}{n!} P_\Lambda^n = \e^{hL}.
  \label{eq:exact_prop}
\end{align}
On a shared Poisson candidate stream, the V\&S rule keeps only the first candidate and clips any additional arrivals, so $K_\Lambda(h)=\E[P_\Lambda^{\min(N,1)}]$. Clipping occurs whenever two or more candidates arrive in the same step, which happens with probability $1-(1+\chi)\e^{-\chi}$. Operator norm bounds and state-dependent majorants are treated separately in Appendix~\ref{app:operators}.

If the first candidate produces a physical collision, both schemes record it; only a null outcome on the first test can cause V\&S to miss the first physical collision in the step. During a pure collision substep, a particle retains its incident speed $v'$ until its first physical collision. The probability of at least one physical collision is therefore $p_{\mathrm{VS}}(v') = b_\Lambda(h)\nu(v')$ in the V\&S scheme, compared with $p_{\mathrm{exact}}(v') = 1 - \e^{-h\nu(v')}$ under exact Poisson sampling. Hence the V\&S collision probability never exceeds the exact one, and expanding both expressions for small timesteps reveals the leading collision deficit,
\begin{equation}
  p_{\mathrm{VS}}(v') - p_{\mathrm{exact}}(v') = -\frac{h^2}{2}\bigl(\Lambda - \nu(v')\bigr)\nu(v') + \Ocal(h^3).
  \label{eq:null_blocking}
\end{equation}
We call the mechanism in Eq.~\eqref{eq:null_blocking} \emph{null blocking} because a null collision consumes the sole V\&S test slot, preventing the algorithm from recording a later physical collision in the same step. Until the first physical collision, the rates of null and physical collisions are $\Lambda-\nu(v')$ and $\nu(v')$; integrating their product over the ordered arrival times $0<t_1<t_2<h$ yields the leading blocking probability $\tfrac{h^2}{2}(\Lambda-\nu(v'))\nu(v')$.

Channel counts also include events after the first physical collision, when the velocity and hence the channel probabilities may have changed. We define the instantaneous channel-$i$ event rate as $r_i^{\mathsf{T}} f = \int \nu_i(v') f(\bm{v}')\,\dd^3\bm{v}'$. For a unit-normalized distribution, this is a per-electron rate in $\mathrm{s}^{-1}$. Given the pre-collision distribution $f$ at the start of the collision substep, the expected event counts are
\begin{equation}
  \bar{N}_i^{\mathrm{VS}}(h; f) = b_\Lambda(h)\, r_i^{\mathsf{T}} f,
  \qquad
  \bar{N}_i^{\mathrm{exact}}(h; f) = \int_0^h r_i^{\mathsf{T}} \e^{tL} f\,\dd t.
  \label{eq:counts}
\end{equation}
To follow the effect of missed events into subsequent steps, we require the error in the outgoing distribution. A small-$h$ expansion of the V\&S propagator in Eq.~\eqref{eq:vs_prop} gives the local pure-collision defect,
\begin{equation}
  K_\Lambda(h) - \e^{hL} = -\frac{h^2}{2}(\Lambda L + L^2) + \Ocal(h^3).
  \label{eq:local_pure}
\end{equation}
Restoring the mean candidate count by setting the test probability to $\chi\le1$ removes the $\Lambda L$ term in Eq.~\eqref{eq:local_pure} and recovers the forward-Euler rule $I+hL$, whose physical channel probabilities require $h\nu_{\max}\le1$. Implementing it by rescaling the conditional channel probabilities while retaining the V\&S test probability would require $h\nu_{\max}\le 1-\e^{-\Lambda h}$, which fails at a tight majorant $\Lambda=\nu_{\max}>0$ for every $h>0$.

\subsection{Midpoint Poisson sampling and the modified generator}
\label{sec:splitting}

We now couple collisions to acceleration in a uniform electric field. With the neutral gas model, field direction, and gas density $n_g$ fixed, the field strength is parameterized by the reduced field $\xi \equiv E/n_g$. The velocity-space field advection generator is $Af = -\bm{a}_E \cdot \nabla_{\bm{v}} f$ with $\bm{a}_E = q_e\bm{E}/m_e$, which scales linearly with $\xi$. Here $q_e=-e$ is the electron charge, with $e>0$. We denote the total continuous generator by $G = A + L$ and the collisionless field push over time $t$ by $F_t = \e^{tA}$, with $F = F_h$. Over one timestep, we compare three propagators:
\begin{equation}
  S_\Lambda = F_{h/2} K_\Lambda(h) F_{h/2},
  \qquad
  S_{\mathrm{midP}} = F_{h/2} U_L(h) F_{h/2},
  \qquad
  U_G(h) = \e^{hG}.
  \label{eq:three_props}
\end{equation}
In V\&S (\scheme{single}) and \scheme{midP}, successive half pushes merge into one full push per interior step ($F_{h/2}^2=F$). At the same midpoint, \scheme{single} retains only the first of the Poisson candidates processed by \scheme{midP}. Thus $S_\Lambda-S_{\mathrm{midP}}$ isolates collision truncation, while comparing \scheme{midP} with continuous evolution (\scheme{event}) isolates the $\Ocal(h^3)$ local splitting error.

For $m$ independent V\&S substeps at a fixed midpoint, the candidate count is binomial with parameters $m$ and $1-\e^{-\Lambda h/m}$. It converges in law to $\operatorname{Pois}(\Lambda h)$, and Eq.~\eqref{eq:vs_prop} implies
\[
  \lim_{m\to\infty} F_{h/2} K_\Lambda(h/m)^m F_{h/2}
  = F_{h/2}\e^{hL}F_{h/2} = S_{\mathrm{midP}},
\]
so \scheme{midP} realizes this limit directly with an average of $\Lambda h$ tests per trajectory.

We consider the limit $h\to0$ at fixed majorant and fixed finite-dimensional velocity operators satisfying discrete mass balance. From the series for $h^{-1}\log K_\Lambda(h)$ and the symmetric Baker--Campbell--Hausdorff (BCH) formula, we obtain the modified generator of the V\&S step:
\begin{align}
  G_{\Lambda,h} := h^{-1}\log S_\Lambda &= G + h B_\Lambda + \Ocal(h^2),
  \label{eq:mod_gen} \\
  B_\Lambda &= -\frac{1}{2}(\Lambda L + L^2).
  \label{eq:B_mu}
\end{align}

The two contributions to $hB_\Lambda$ act in opposite directions on a collision mode with decay rate $\gamma>0$, for which $Lf=-\gamma f$.
\begin{enumerate}
  \item \emph{Majorant-dependent heating ($-\tfrac{h}{2}\Lambda L$).} To first order, the candidate deficit scales down all collision rates by the same fraction $1-\beta(\chi)\approx\Lambda h/2$. This shifts the collision eigenvalue by $+h\Lambda\gamma/2$, slowing relaxation. In a driven swarm, scaling the collision rates by $\beta$ is equivalent to reducing the neutral density and raising the effective reduced field to $\xi/\beta$. The resulting increase in the high-energy population enhances ionization.
  \item \emph{Over-relaxation from collision truncation ($-\tfrac{h}{2}L^2$).} The forward-Euler update $I+hL$ omits the quadratic term in $\e^{hL}$. On the same mode, its multiplier $1-h\gamma$ falls below $\e^{-h\gamma}$ by $h^2\gamma^2/2+\Ocal(h^3)$. The leading shift in the collision eigenvalue is $-h\gamma^2/2$. In argon and helium, this excess relaxation cools the high-energy tail and partly offsets the heating.
\end{enumerate}

Both terms in Eq.~\eqref{eq:B_mu} contribute to the absolute bias at first order in $h$. Varying the majorant at fixed $h$ changes only the heating term proportional to $\Lambda L$, leaving the $L^2$ contribution unchanged at this order. For \scheme{midP}, the first-order defect vanishes and the leading error is $h^2 C_S$, where
\begin{equation}
  C_S=-\frac{1}{24}\comm{A}{\comm{A}{L}}-\frac{1}{12}\comm{L}{\comm{A}{L}}.
  \label{eq:C_S}
\end{equation}
Additional operator identities, including the coupled Dyson expansion of the exact flow, the second-order V\&S coefficient, transient error formulas, and readout-phase effects, are collected in Appendix~\ref{app:operators}.

\subsection{Majorant sensitivity of steady reaction rates}
\label{sec:steady_response}

We next translate the operator error in Eq.~\eqref{eq:B_mu} into steady observables and explain why step-boundary rate integrals and count rates can respond in opposite directions when the majorant changes. Consider first a number-conserving swarm with a unique steady state $f_*$ satisfying $Gf_* = 0$ and $\one^{\mathsf{T}}f_* = 1$. Let $G_0$ denote the invertible restriction of $G$ to the zero-mass subspace. The discrete steady state $f_{\Lambda,h}$ (defined by $S_\Lambda f_{\Lambda,h} = f_{\Lambda,h}$ with unit norm) can then be expanded for small timesteps as
\begin{equation}
  f_{\Lambda,h} = f_* + h\eta_\Lambda + \Ocal(h^2),
  \qquad
  \eta_\Lambda = -G_0^{-1} B_\Lambda f_*.
  \label{eq:steady_corr}
\end{equation}

Suppose the majorant is changed from $\Lambda_1$ to $\Lambda_2$ while the timestep and electric field remain fixed. Because the $L^2$ contribution cancels in the first-order difference, the remaining response can be expressed in terms of the field dependence of the continuous steady state. Differentiating the continuous balance $G(\xi)f_*(\xi) = 0$ with respect to the reduced field yields $G(\xi\partial_\xi f_*) = -Af_* = Lf_*$ on the zero-mass subspace. Substituting this identity into Eq.~\eqref{eq:steady_corr} yields the first-order response to a change in the majorant,
\begin{align}
  \Delta_\Lambda f_h := f_{\Lambda_2,h} - f_{\Lambda_1,h}
  &= \frac{h(\Lambda_2 - \Lambda_1)}{2}\,\xi\partial_\xi f_* + \Ocal(h^2),
  \label{eq:steady_delta} \\
  \Delta_\Lambda O_h := O_{\Lambda_2,h} - O_{\Lambda_1,h}
  &= \frac{h(\Lambda_2 - \Lambda_1)}{2}\,\xi\partial_\xi O + \Ocal(h^2),
  \label{eq:obs_delta}
\end{align}
for the linear readout $O=w^{\mathsf T}f_*$ with field-independent weight $w$, where $O_{\Lambda,h}=w^{\mathsf T}f_{\Lambda,h}$. For $O\ne0$, let $s_O=(\xi/O)\partial_\xi O$ be its relative reduced-field slope. Physically, scaling the collision operator by $\beta(\chi)$ shifts the reduced field to $\xi/\beta(\chi)$ because $A(\xi) + \beta(\chi)L = \beta(\chi)G(\xi/\beta(\chi))$. Equation~\eqref{eq:steady_delta} captures this pure effective-field shift, whereas the absolute bias in Eq.~\eqref{eq:steady_corr} also retains the opposing cooling term.

For a reaction channel $i$ with continuous steady per-electron rate $R_i = r_i^{\mathsf{T}}f_*$ in $\mathrm{s}^{-1}$, the step-boundary rate integral and the count rate are
\begin{equation}
  R_{i,\Lambda,h}^{\mathrm{dist}} = r_i^{\mathsf{T}}f_{\Lambda,h},
  \qquad
  R_{i,\Lambda,h}^{\mathrm{count}} = \beta(\Lambda h)\, r_i^{\mathsf{T}} F_{h/2} f_{\Lambda,h}.
  \label{eq:rate_defs}
\end{equation}
In the second expression, $F_{h/2}f_{\Lambda,h}$ is the pre-collision distribution after the half-step field push and before the first candidate test. The retention factor $\beta(\Lambda h)$ converts the corresponding rate integral into the count rate. Raising the majorant shifts the distribution toward higher energies while lowering $\beta(\Lambda h)$, so these two diagnostics respond differently to a change in $\Lambda$.

\begin{proposition}[Majorant sensitivity of steady reaction rates]
\label{prop:majorant_rates}
Under the assumptions of Section~\ref{sec:steady_response}, let $R_i = r_i^{\mathsf{T}}f_* > 0$ be a continuous steady reaction rate with logarithmic reduced-field slope $s_i = \xi\partial_\xi \ln R_i$. When the global majorant changes from $\Lambda_1$ to $\Lambda_2$ at fixed timestep $h$, both the $L^2$ over-relaxation term and the phase shift due to the half-step field push cancel at first order, so that
\begin{equation}
  \boxed{\begin{aligned}
    \frac{\Delta_\Lambda R_{i,h}^{\mathrm{dist}}}{R_i} &= \frac{h(\Lambda_2-\Lambda_1)}{2}\,s_i+\Ocal(h^2), \\[2pt]
    \frac{\Delta_\Lambda R_{i,h}^{\mathrm{count}}}{R_i} &= \frac{h(\Lambda_2-\Lambda_1)}{2}\,(s_i-1)+\Ocal(h^2).
  \end{aligned}}
  \label{eq:rate_pair}
\end{equation}
In particular, whenever $0<s_i<1$, increasing the majorant at fixed $h$ raises the step-boundary rate integral while lowering the count rate at first order.
\end{proposition}
\begin{proof}
The first relation follows directly when the discrete steady state is expanded with Eq.~\eqref{eq:steady_delta}. For the count rate, expanding both the half-step field push and the retention factor in Eq.~\eqref{eq:rate_defs} produces
\begin{equation*}
  R_{i,\Lambda,h}^{\mathrm{count}} - R_i = h\left(r_i^{\mathsf{T}}\eta_\Lambda + \frac{1}{2}r_i^{\mathsf{T}}Af_* - \frac{\Lambda}{2}R_i\right) + \Ocal(h^2),
\end{equation*}
as detailed in Appendix~\ref{app:response}. Subtracting the expressions at $\Lambda_2$ and $\Lambda_1$ cancels both the contribution of the $L^2$ term to $\eta_\Lambda$ and the half-step advection shift, leaving the second relation in Eq.~\eqref{eq:rate_pair}.
\end{proof}

At fixed timestep, raising the majorant increases the probability of null blocking, so weaker collisional drag raises the effective reduced field and imparts the same response proportional to $s_i$ to both rates. In the count rate, however, the decrease in the retention factor reduces this coefficient to $s_i-1$ (Eq.~\eqref{eq:rate_pair}). For steep high-threshold channels such as ionization ($s_i>1$), heating dominates and both rates rise; when $0<s_i<1$, as in high-field metastable excitation, the count rate falls even as the step-boundary rate integral rises. Appendix~\ref{app:response} derives the full absolute rate expansions and provides a closed-form two-state example that exhibits this sign reversal for every $h > 0$.

\subsection{Ionizing swarms and exposure-normalized counting}
\label{sec:ionizing}

In an ionizing swarm, the electron population grows even after the normalized velocity distribution has settled. The principal mode determines the population growth rate and the shape of the distribution.

When electron-impact ionization creates secondary electrons, the gain term in Eq.~\eqref{eq:generator} represents the expected post-collision electron measure while the loss term removes the incident electron at rate $\nu(v)$. The propagator identities and BCH expansions from Sections~\ref{sec:pure_collision} and~\ref{sec:splitting} apply directly to this linear evolution equation for the expected electron velocity distribution. We assume that the continuous generator has a simple, isolated principal real eigenvalue $\lambda$,
\begin{equation}
  Gf_* = \lambda f_*, \qquad G^{\mathsf{T}}\psi = \lambda\psi,
  \qquad \one^{\mathsf{T}}f_* = 1, \qquad \psi^{\mathsf{T}}f_* = 1.
  \label{eq:eigenpair}
\end{equation}
The discrete principal multiplier $\kappa_{\Lambda,h}$ of the V\&S step then defines the discrete growth rate $\lambda_{\Lambda,h} = h^{-1}\ln\kappa_{\Lambda,h}$, and first-order spectral perturbation theory gives
\begin{align}
  \lambda_{\Lambda,h} &= \lambda + h\,\psi^{\mathsf{T}} B_\Lambda f_* + \Ocal(h^2),
  \label{eq:lambda_pert} \\
  (G - \lambda I)\eta_\Lambda &= -\bigl(B_\Lambda - (\psi^{\mathsf{T}} B_\Lambda f_*) I\bigr)f_*,
  \qquad \one^{\mathsf{T}}\eta_\Lambda = 0.
\end{align}
Applying the field-scaling identity from Section~\ref{sec:steady_response} then determines the response of the ionizing growth mode to a change in the majorant,
\begin{equation}
  \Delta_\Lambda f_h = \frac{h(\Lambda_2 - \Lambda_1)}{2}\,\xi\partial_\xi f_* + \Ocal(h^2),
  \qquad
  \Delta_\Lambda \lambda_h = \frac{h(\Lambda_2 - \Lambda_1)}{2}\,(\xi\partial_\xi\lambda - \lambda) + \Ocal(h^2).
  \label{eq:ion_majorant}
\end{equation}

While the growth rate depends only on the population ratio across the step, inferring a rate per electron from event counts also requires the time that each electron spends in the swarm. We define the \emph{electron exposure} $\mathcal{T}_h=\int_0^h\mathcal{N}(t)\,\dd t$ as the time integral of the expected electron population $\mathcal{N}(t)$ over the step. Dividing the expected number of ionizations $\bar N_{\mathrm{ion}}$ by this exposure gives the per-electron count rate $R_{\mathrm{ion},h}^{\mathrm{count}}=\bar N_{\mathrm{ion}}/\mathcal{T}_h$.

On the normalized discrete growth mode, midpoint collisions cause $\mathcal{N}(t)$ to jump from $1$ to $\kappa_{\Lambda,h}$ at $h/2$. If field advection conserves particle number and ionization is the only number-changing reaction, the event count is $\kappa_{\Lambda,h} - 1$ and the exposure is $h(1 + \kappa_{\Lambda,h})/2$. With $\theta=t/h$ denoting the fractional collision time, the midpoint count rate is
\begin{equation}
  R_{\mathrm{ion},h}^{\mathrm{count}}(\tfrac12) = \frac{2(\kappa_{\Lambda,h} - 1)}{h(1 + \kappa_{\Lambda,h})} = \frac{2}{h}\tanh\!\left(\frac{h\lambda_{\Lambda,h}}{2}\right)
  = \lambda_{\Lambda,h} - \frac{h^2}{12}\lambda_{\Lambda,h}^3 + \Ocal(h^4).
  \label{eq:exposure_mid}
\end{equation}
Equation~\eqref{eq:exposure_mid} relates the ionization count rate to the temporal growth rate at any timestep. Their difference is of order $h^2\lambda^3$, so the same first-order projection governs both. We compare temporal growth and channel rates directly. The spatial Townsend coefficient $\alpha$ follows from a separate generalized eigenproblem~\cite{hagelaar2005}.

For a channel $i$ in the ionizing swarm, the count rate in Eq.~\eqref{eq:rate_defs} acquires the factor $h/\mathcal{T}_h=1-h\lambda/2+\Ocal(h^2)$. The resulting first-order term $-h\lambda R_i/2$ is independent of $\Lambda$ and cancels when the majorant changes at fixed $h$. Together with the distribution response in Eq.~\eqref{eq:ion_majorant}, this shows that Eq.~\eqref{eq:rate_pair} also describes the first-order response of the two rates in a growing swarm.

The modified generator determines how the step changes the distribution and its growth rate. Predicting a measured reaction rate also requires the counting rule and the exposure associated with that step. This explains why a majorant scan can miss part of the ionization bias and why the same scan can give opposite trends for two readouts. In Section~\ref{sec:algorithms} we reverse the question and ask which collision schedules suppress the leading error in the principal growth rate.

\section{Swarm Models and Verification Methods}
\label{sec:argon_model}

The benchmarks use spatially homogeneous electron swarms in prescribed, uniform, constant electric fields. We use argon to locate the electrons responsible for the V\&S ionization bias and helium to test whether the same mechanism persists without a Ramsauer minimum (Section~\ref{sec:vs_results}). In nitrogen, vibrational energy losses weaken the separation between momentum and energy relaxation. This lets us test the predicted reversal in growth-rate accuracy between \scheme{midP} and \scheme{end2} (Section~\ref{sec:algo_results}).

Two independent calculations use the same collision models. The deterministic Boltzmann solver resolves timestep biases without sampling noise, and the particle solver tests those predictions without a velocity grid. Both use C++ with Kokkos and CUDA.

\subsection{Physical models}
\label{sec:phys_model}

Our primary benchmark is pure argon in a uniform, constant electric field with a 300~K Maxwellian neutral background. We study reduced fields of 30, 50, and $100\Td$, across which the continuous ionization rate increases nearly 190-fold, together with a $300\Td$ case that probes the $0 < s_i < 1$ sign-reversal regime. The IST-Lisbon argon cross-section set~\cite{alves2014,loki_gm} includes one elastic momentum-transfer channel with a deep Ramsauer--Townsend minimum near $0.3\eV$, 37 excitation channels starting at the $11.55\eV$ metastable state $\mathrm{Ar}(^3P_2)$, and ionization at $15.76\eV$. The electron-to-atom mass ratio is $m_e/M_{\mathrm{Ar}} = 1.371\times 10^{-5}$, and the reduced majorant is $\Lambda_0/n_g = 3.23034\times 10^{-13}\,\mathrm{m^3/s}$. Because the elastic cross section drops sharply at low energy, the ratio $\nu/\Lambda_0$ is only 0.025 at $1\eV$ and 0.275 at $5\eV$. Bulk electrons in argon therefore undergo a large fraction of null collisions.

For pure helium we use the IST-Lisbon data~\cite{alves2014,loki_gm,santos2014} at 15, 30, and $50\Td$, with a separate sign-reversal test at $200\Td$. Helium has a tenfold larger electron-to-atom mass ratio ($m_e/M_{\mathrm{He}} = 1.3714\times 10^{-4}$). Its cross-section set contains 42 excitation channels, starting from the lowest triplet metastable state $\mathrm{He}(2^3S)$ at $19.82\eV$, and ionization at $24.5873\eV$, with a reduced majorant of $\Lambda_0/n_g = 8.99077\times 10^{-14}\,\mathrm{m^3/s}$. The bulk collision frequency in helium stays close to the majorant: $\nu/\Lambda_0$ is already 0.45 at $1\eV$ and exceeds 0.90 between 5 and $15\eV$.

We model pure $\mathrm{N}_2$ at 80 and $150\Td$, with a prescribed 300~K Maxwellian neutral background and fixed ground-state internal populations. The IST-Lisbon set~\cite{alves2014,loki_gm} includes ten vibrational excitations, thirteen electronic excitations, and two ionization channels at $15.6$ and $18.8\eV$. We recover the elastic momentum-transfer cross section by subtracting the explicit inelastic contributions from the tabulated effective cross section. The electron-to-molecule mass ratio is $m_e/M_{\mathrm{N}_2}=1.95921\times10^{-5}$, and the reduced majorant for this collision model is $\Lambda_0/n_g=3.60985\times10^{-13}\,\mathrm{m^3/s}$. This benchmark includes vibrational excitation and omits rotational and superelastic transitions.

For each pure gas, we set $\Lambda_0/n_g=(1+2\times10^{-12})\max_g[g\,\sigma_{\mathrm{tot}}(g)]$, where $g$ is the electron--neutral relative speed and $\sigma_{\mathrm{tot}}$ is the total cross section. Because $\Lambda_0$ bounds $n_g g\,\sigma_{\mathrm{tot}}(g)$ for every neutral velocity, it also bounds the thermally averaged collision frequency, $\Lambda_0\ge\nu_{\max}$. We interpolate the cross sections linearly in collision energy $\varepsilon$ and check both interval endpoints and any interior maximum of $g\,\sigma_{\mathrm{tot}}$. Above 1~keV the $1/\varepsilon$ continuation makes this product decrease.

Elastic and excitation events scatter isotropically in the center-of-mass frame with finite neutral recoil. In ionization, each outgoing electron has an isotropic direction and half the excess energy in the electron--neutral center-of-mass frame. The model neglects the recoil energy of the residual ion and uses the center-of-mass velocity to transform the outgoing electrons to the laboratory frame.

\subsection{Deterministic finite-step operator benchmark}
\label{sec:det_solver}

Deterministic solvers for the electron Boltzmann equation range from the classical two-term BOLSIG+ formulation~\cite{hagelaar2005} to multi-term Galerkin methods built from spherical harmonics and radial B-splines~\cite{fernando2026}. Here we discretize the velocity distribution using an axisymmetric Legendre expansion in angle and cubic B-splines in speed. On this common velocity basis, we compute the principal eigenmodes of both the continuous generator and each expected finite-step propagator. Comparing the resulting observables resolves time-discretization biases below $0.001\%$ without Monte Carlo noise.

The left and right eigenmodes of the continuous generator provide the spectral projections of the leading error operators directly. Each discrete eigenmode then yields the finite-step bias under the matching event-count and exposure definitions.

For these unmagnetized swarms, we orient the polar axis $\hat{\bm{z}}$ along the electric acceleration $\bm{a}_E$ and write $v_z=\bm{v}\cdot\hat{\bm{z}}$. The continuous flux drift velocity is $W_{\mathrm{F},*}=\int v_z f_*\,\dd^3\bm{v}$, with step-boundary counterpart $W_{\mathrm{F},h}=\int v_z f_h\,\dd^3\bm{v}$ for the normalized distribution $f_h$. By contrast, the bulk drift velocity of the swarm centroid also depends on where electrons are created or lost~\cite{dujko2008}. We define the orbit-averaged flux drift velocity $\bar W_{\mathrm{F},h}$ as the expected weighted displacement along $\hat{\bm{z}}$ divided by electron exposure; both $W_{\mathrm{F},h}$ and $\bar W_{\mathrm{F},h}$ converge to $W_{\mathrm{F},*}$ as $h\to0$. The solver also evaluates the mean energy $\bar{\varepsilon}$ on $f_h$, computes the growth multiplier and physical ionization counts, and monitors particle escape across the upper velocity cutoff. This check supports the energy-resolved breakdown in Section~\ref{sec:energy_decomp}.

In argon and helium, escape across the upper velocity cutoff stays below $3.4\times10^{-7}$ of the ionization rate. At $\chi_0=0.20$, refining the velocity grid to 480 radial cells and $\ell_{\max}=12$ changes the ionization, metastable excitation, energy, and drift biases of the second-order schemes by at most $2\times10^{-4}$ percentage points (pp). Supplementary Section~\ref{app:argon_details} and Table~\ref{tab:grids} give the discretization and grids.

\subsection{Paired GPU particle benchmark}
\label{sec:particle_solver}

We independently estimate the same observables with the particle solver on an NVIDIA RTX 4070 SUPER GPU. At each ionization event, we sample one daughter velocity from the equal-energy sharing distribution and double the particle weight $w_p$. This preserves the expected electron velocity distribution with a fixed number of trajectories. We monitor the effective sample size to track the concentration of weight on rapidly multiplying trajectories.

We accumulate weighted velocity and energy moments at the ends of the observation intervals and divide by the accumulated electron weight. The velocity moment estimates $W_{\mathrm{F},h}$ at step boundaries in the fixed-step runs and $W_{\mathrm{F},*}$ in the event-driven reference. In the nitrogen comparison we also accumulate weighted displacement and electron exposure to estimate $\bar W_{\mathrm{F},h}$.

To improve precision when ionization is rare, we share a Poisson candidate stream across compatible schedules and estimate channel counts by conditional expectation. Both direct and conditional counts are normalized by electron exposure. The 95\% confidence intervals use independent blocks and account for paired comparisons and cross-step covariance in linear fits (Supplementary Section~\ref{app:particle_checks}).

\section{V\&S Bias in Argon and Helium}
\label{sec:vs_results}

The continuous-time ionization rate spans more than two orders of magnitude across the argon and helium benchmarks. The deterministic reference agrees with paired GPU particle results within their confidence intervals for ionization, mean energy, and drift velocity at every field (Supplementary Table~\ref{tab:cont_ref}). We use this reference to isolate finite-step biases and trace their origin in the electron energy distribution.

\subsection{Error decomposition and majorant-sensitivity verification}
\label{sec:majorant_test}

\begin{figure}[t]
  \centering
  \includegraphics[width=\linewidth]{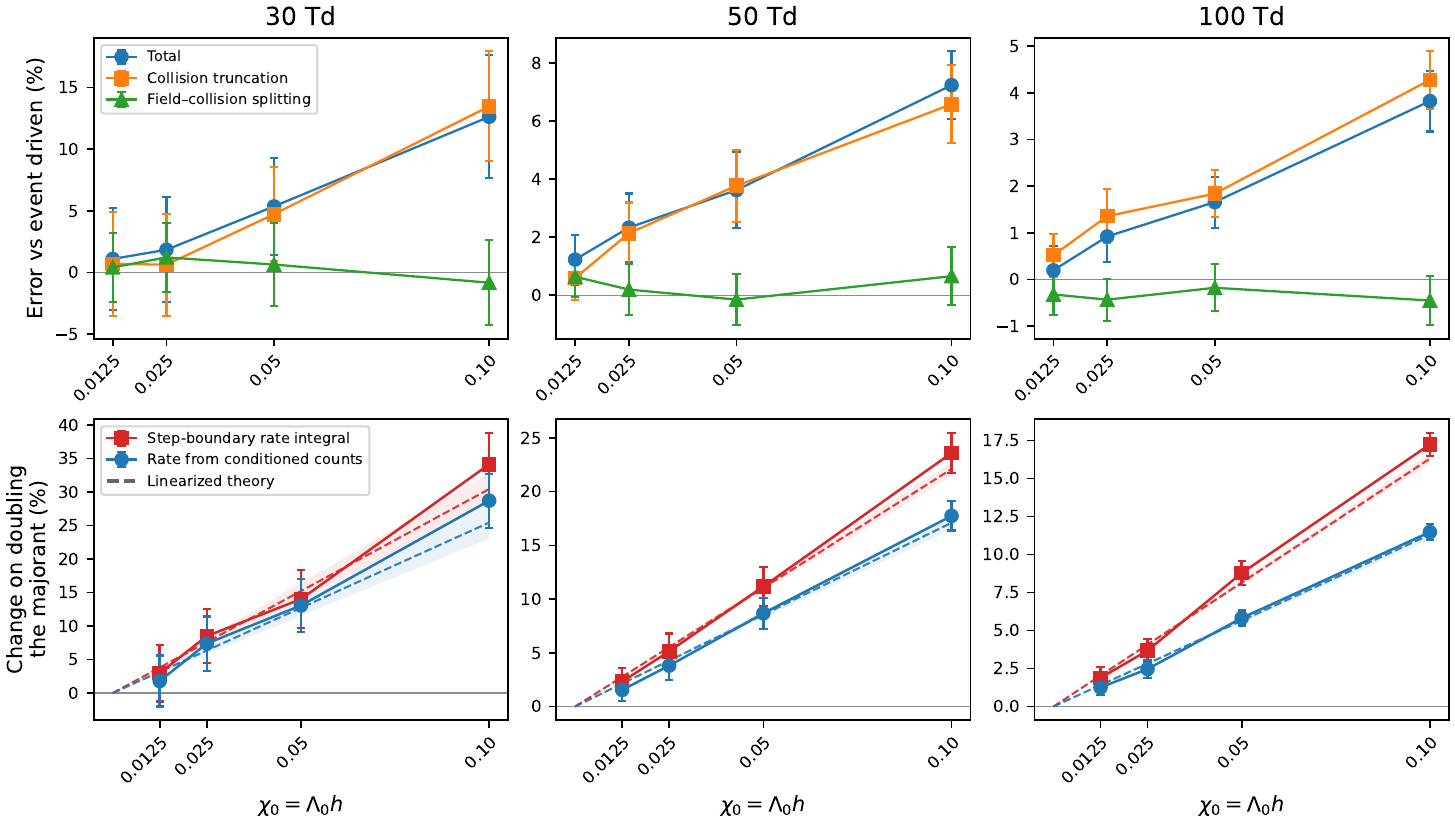}
  \caption{Paired GPU particle step-size scan ($48$ blocks $\times 8192$ trajectories) for ionizing argon at $30$, $50$, and $100\Td$. The top row decomposes the total V\&S ionization-rate bias (\scheme{single} minus \scheme{event}) into collision truncation (\scheme{single} minus \scheme{midP}) and field--collision splitting (\scheme{midP} minus \scheme{event}), using rates from conditional-expectation counts. The bottom row shows the relative change on doubling the majorant ($\Lambda_0 \to 2\Lambda_0$ at fixed $h$). At $\chi_0 = 0.05$, the first-order predictions are $2.5s_{\mathrm{ion}}\%$ for the step-boundary rate integral and $2.5(s_{\mathrm{ion}}-1)\%$ for the count rate, with slopes from independent adjacent-field event-driven simulations.}
  \label{fig:scan}
\end{figure}

In the paired argon scan, restoring the full Poisson count at the midpoint removes nearly all of the V\&S ionization bias (Figure~\ref{fig:scan}). The V\&S bias grows roughly linearly with step size, while the residual splitting error of \scheme{midP} stays within particle uncertainty.

To test how much of this bias a majorant scan detects, we estimate reaction-rate slopes from independent simulations at adjacent fields. With these slopes, Eq.~\eqref{eq:rate_pair} correctly predicts that doubling the majorant at fixed step size raises the V\&S ionization rate by several percent.

\begin{table}[!htbp]
  \centering
  \caption{Verification of the first-order majorant-doubling laws in Eqs.~\eqref{eq:obs_delta}, \eqref{eq:rate_pair}, and \eqref{eq:ion_majorant} across six observables in argon. Linear origin-constrained fits across the three finest step sizes (scaled to $\chi_0 = 0.05$, $48$ blocks with cross-step covariance) are compared against independent predictions $2.5s_O\%$ for distribution integrals and transport observables and $2.5(s_i - 1)\%$ for count rates. The slopes come from event-driven simulations at $\pm 5\%$ around each reduced field.}
  \label{tab:majorant_fit}
  \footnotesize
  \setlength{\tabcolsep}{3.5pt}
  \begin{tabular}{@{}l cc cc cc@{}}
    \toprule
    & \multicolumn{2}{c}{$30\Td$ (\%)} & \multicolumn{2}{c}{$50\Td$ (\%)} & \multicolumn{2}{c}{$100\Td$ (\%)} \\
    \cmidrule(lr){2-3}\cmidrule(lr){4-5}\cmidrule(lr){6-7}
    Observable & Scan fit & Field slope & Scan fit & Field slope & Scan fit & Field slope \\
    \midrule
    Ionization (count)  & $+13.11 \pm 3.53$ & $+12.72 \pm 1.20$ & $+8.36 \pm 1.25$ & $+8.55 \pm 0.32$ & $+5.61 \pm 0.44$ & $+5.65 \pm 0.16$ \\
    Ionization (dist.)  & $+14.48 \pm 3.71$ & $+15.22 \pm 1.20$ & $+10.91 \pm 1.58$ & $+11.05 \pm 0.32$ & $+8.45 \pm 0.64$ & $+8.15 \pm 0.16$ \\
    Metastable (count)  & $+1.25 \pm 0.39$ & $+1.37 \pm 0.11$ & $+0.43 \pm 0.31$ & $+0.66 \pm 0.08$ & $-0.13 \pm 0.18$ & $+0.11 \pm 0.06$ \\
    Metastable (dist.)  & $+3.76 \pm 0.41$ & $+3.87 \pm 0.11$ & $+2.96 \pm 0.32$ & $+3.16 \pm 0.08$ & $+2.42 \pm 0.19$ & $+2.61 \pm 0.06$ \\
    Flux drift $W_{\mathrm{F},h}$ & $+2.11 \pm 0.45$ & $+2.28 \pm 0.17$ & $+2.06 \pm 0.40$ & $+2.17 \pm 0.09$ & $+2.33 \pm 0.41$ & $+2.23 \pm 0.13$ \\
    Mean energy $\bar{\varepsilon}$ & $+0.26 \pm 0.07$ & $+0.24 \pm 0.01$ & $+0.26 \pm 0.05$ & $+0.28 \pm 0.01$ & $+0.33 \pm 0.04$ & $+0.37 \pm 0.01$ \\
    \bottomrule
  \end{tabular}
\end{table}

The particle fits confirm the field-slope predictions for all six observables, including the $2.5$~pp gap between count and step-boundary responses (Table~\ref{tab:majorant_fit}). Near the metastable crossover at $100\Td$ ($s_{\mathrm{meta}}\simeq1$), doubling the majorant raises the step-boundary integral while leaving the count-rate change consistent with zero.

\begin{figure}[!htb]
  \centering
  \includegraphics[width=\linewidth]{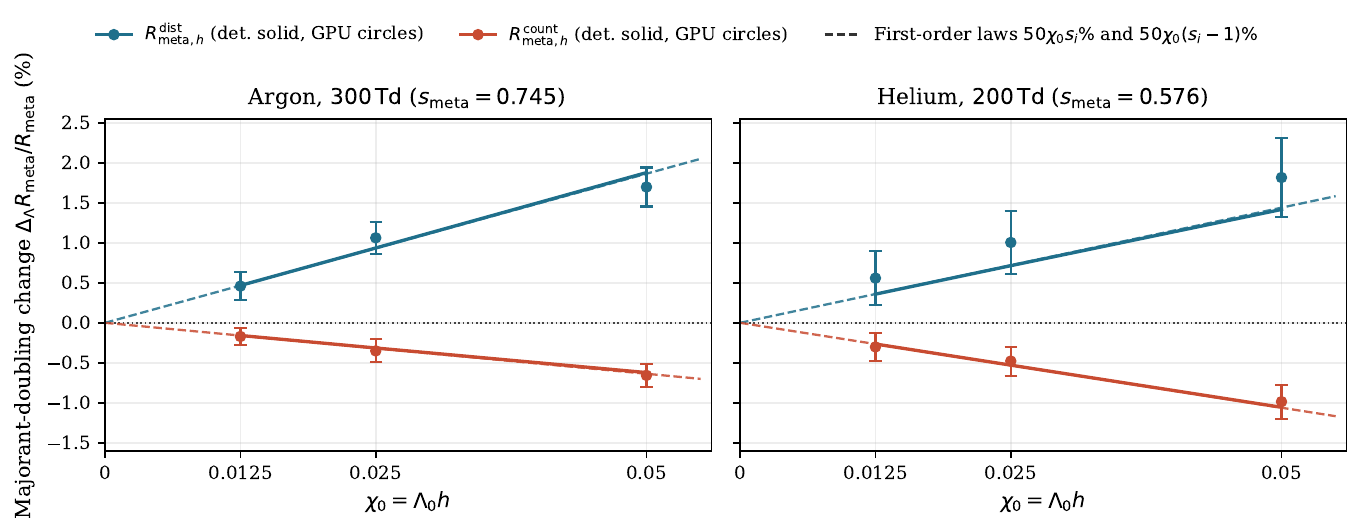}
  \caption{Opposite responses to majorant doubling for $0<s_i<1$ in Eq.~\eqref{eq:rate_pair} for metastable excitation in argon at $300\Td$ ($s_{\mathrm{meta}}=0.745$) and helium at $200\Td$ ($s_{\mathrm{meta}}=0.576$). Relative changes on doubling $\Lambda_0\to 2\Lambda_0$ at fixed $h$ are shown across $\chi_0=0.0125, 0.025, 0.05$ for the step-boundary rate integral and the count rate estimated by conditional expectation. Curves give the first-order laws $50\chi_0 s_i\%$ and $50\chi_0(s_i-1)\%$ (dashed) and the finite-step deterministic predictions (solid). Circles show paired $96$-block GPU particle results ($95\%$ confidence intervals, CIs). All $12$ deterministic predictions lie within the particle intervals.}
  \label{fig:reversal}
\end{figure}

\FloatBarrier
At higher fields ($0<s_i<1$), the two responses have opposite signs down to the finest step in both gases (Figure~\ref{fig:reversal}). The EEDF integral rises while the collision count rate falls, so convergence tests for reaction yields should track the counts directly (Supplementary Section~\ref{app:particle_checks}).

\subsection{Cancellation in the absolute ionization bias}
\label{sec:abs_bias}

\begin{table}[!htbp]
  \centering
  \caption{Decomposition of the first-order absolute V\&S ionization-rate bias in argon $-\tfrac{h}{2\lambda}\psi^{\mathsf{T}}(\Lambda_0 L + L^2)f_*$ scaled to $\chi_0 = \Lambda_0 h = 0.05$ ($480$-cell, $\ell_{\max}=12$ operator), compared with three-step origin-constrained linear fits of the paired particle scan.}
  \label{tab:first_order_abs}
  \footnotesize
  \setlength{\tabcolsep}{4.5pt}
  \begin{tabular}{@{}r rrr r c@{}}
    \toprule
    $E/n_g$ & $\Lambda_0 L$ term & $L^2$ term & Deterministic sum & Cancellation $|L^2|/|\Lambda_0 L|$ & Particle linear fit (95\% CI) \\
    \midrule
    $30\Td$  & $+12.509\%$ & $-6.851\%$ & $\mathbf{+5.658\%}$ & $54.8\%$ & $+4.98 \pm 4.73\%$ \\
    $50\Td$  & $+8.579\%$  & $-4.937\%$ & $\mathbf{+3.642\%}$ & $57.5\%$ & $+3.88 \pm 1.38\%$ \\
    $100\Td$ & $+5.557\%$  & $-3.510\%$ & $\mathbf{+2.047\%}$ & $63.2\%$ & $+1.65 \pm 0.63\%$ \\
    \bottomrule
  \end{tabular}
\end{table}

At fixed $h$, doubling the majorant isolates the original heating contribution to first order because the cooling term cancels in this comparison while partly offsetting heating in the bias relative to continuous time. The shift on doubling the majorant can therefore exceed the original bias.

In argon at $30\Td$, for example, the first-order heating term alone predicts a $12.51\%$ increase in ionization at $\chi_0=0.05$, whereas the $L^2$ term subtracts $6.85$~pp, leaving a net increase of $5.66\%$ (Table~\ref{tab:first_order_abs}) compared with $+5.83\%$ from the finite-step operator. Restoring the mean candidate count with the linear update $I+hL$~\cite{roucka2011,parodi2025} removes the heating term and exposes the cooling defect; the bias then shifts to $-6.73\%$, increasing in magnitude even as it reverses sign (Supplementary Section~\ref{app:particle_checks}).

As the field rises, more electrons move out of the Ramsauer minimum into energies where $\nu/\Lambda_0$ is larger, so real collisions account for a larger share of candidates and the cooling term offsets $63\%$ of the heating at $100\Td$.

\begin{figure}[t]
  \centering
  \includegraphics[width=\linewidth]{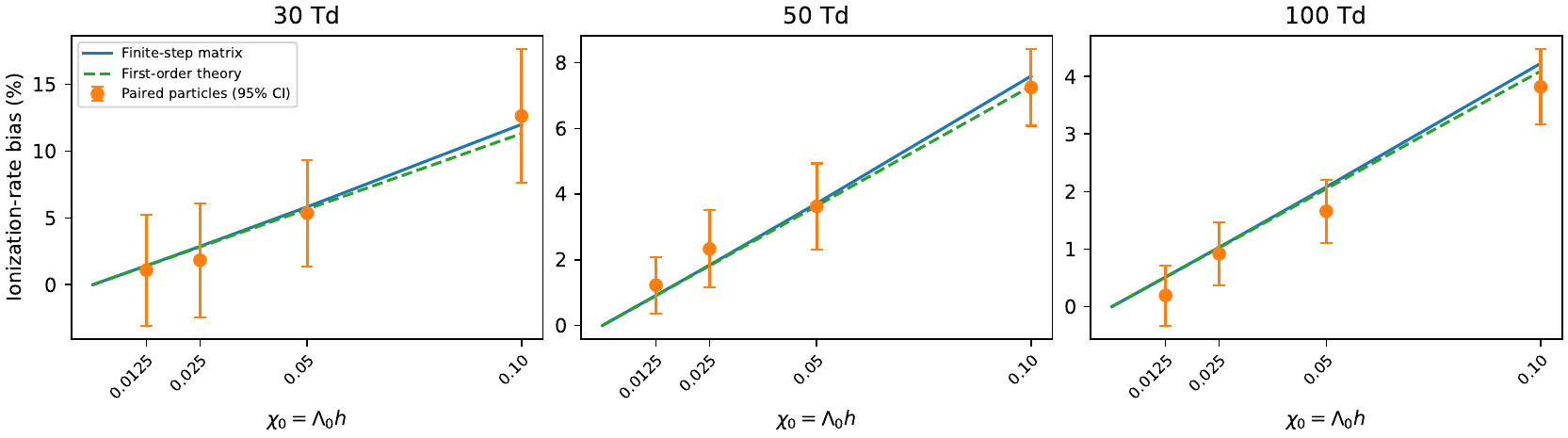}
  \caption{Pointwise comparison of the V\&S exposure-normalized ionization-rate bias in argon relative to the continuous-time reference across $\chi_0 = 0.0125$--$0.10$: finite-step operator predictions (solid), first-order perturbation theory (dashed), and paired GPU particle simulations with $95\%$ confidence intervals.}
  \label{fig:absolute}
\end{figure}

The first-order approximation tracks the finite-step bias up to the conventional $\chi_0 = 0.05$ guideline, where the ionization bias still reaches several percent (Figure~\ref{fig:absolute}). The operator predictions agree with the paired particle results across the scan (Supplementary Table~\ref{tab:pointwise_vs}). The largest tested V\&S steps meeting the 1\% ionization tolerance in argon range from $\chi_0=0.00625$ to $0.0125$, one-eighth to one-quarter of the guideline value (Supplementary Table~\ref{tab:argon_timing_full}).

A similar cancellation occurs in helium despite the absence of a Ramsauer minimum: cooling offsets $51$--$61\%$ of the heating, leaving a V\&S bias of $+1.9$ to $+5.3\%$ at $\chi_0=0.05$, and restoring the mean count reverses the sign there as well (Supplementary Table~\ref{tab:helium_vs} and Section~\ref{app:particle_checks}).

\subsection{Energy-resolved origin of the ionization bias}
\label{sec:energy_decomp}

\begin{figure}[t]
  \centering
  \includegraphics[width=\linewidth]{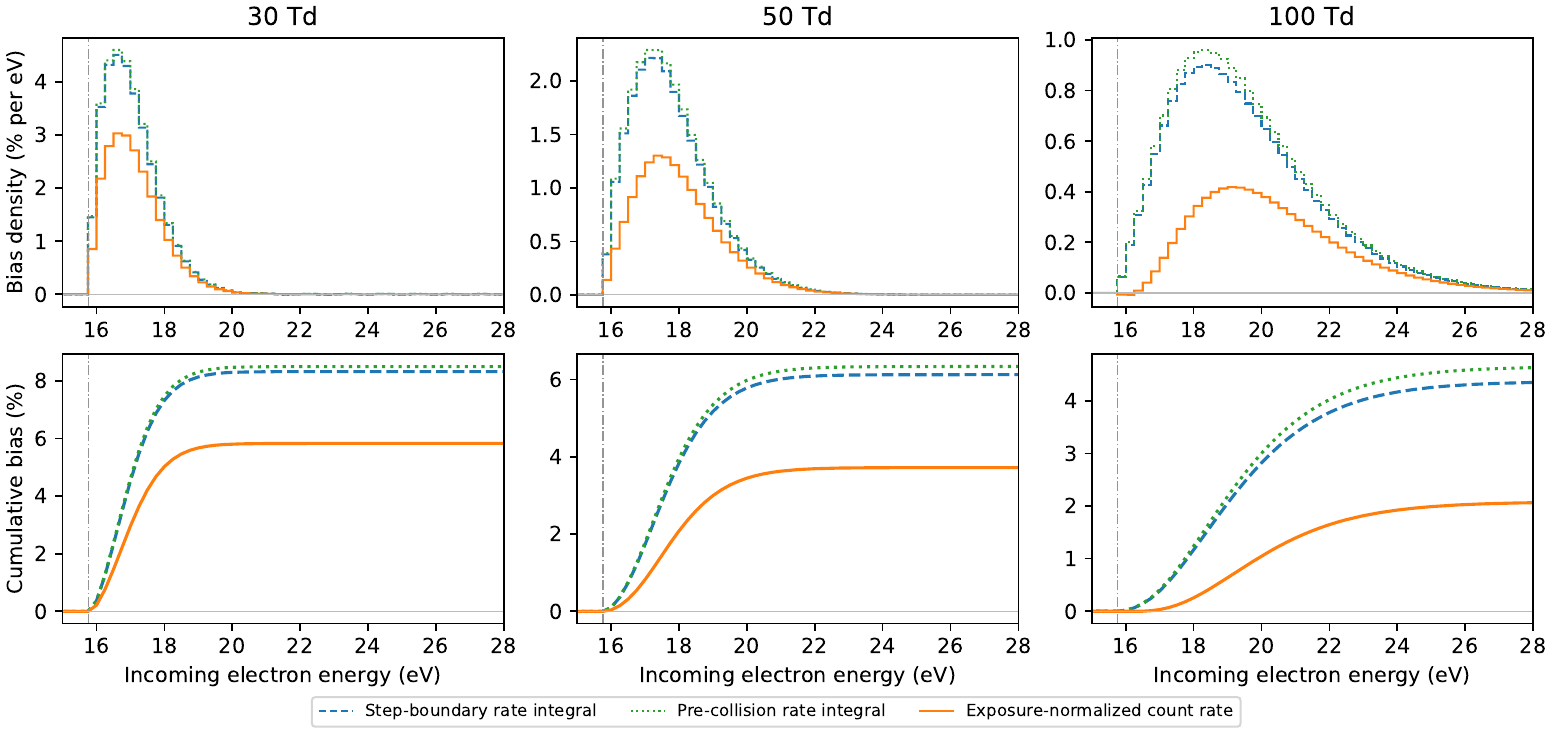}
  \caption{Energy-resolved decomposition of the V\&S ionization-rate bias in argon at $\chi_0 = 0.05$ ($480$-cell, $\ell_{\max}=12$ operator). The top row shows bias density and the bottom row shows cumulative contribution for the step-boundary rate integral, pre-collision rate integral, and exposure-normalized count rate.}
  \label{fig:energy}
\end{figure}

Integrating the thermally averaged ionization kernel over incident-energy bins shows where the bias originates (Figure~\ref{fig:energy}). Weakened collisional drag lets more electrons cross the excitation threshold and accumulate just above the $15.76\eV$ ionization threshold. At $30\Td$, most of the positive count bias comes from a band only about $2\eV$ wide. The band broadens and shifts to higher energies as the field rises (Supplementary Table~\ref{tab:energy_summary}).

Candidate clipping lowers the integrated bias by roughly $2.5$~pp through the retention factor $\beta(\chi_0)$. The net bias still reaches several percent because the excess electrons lie above the ionization threshold, even though the mean energy shifts by only a fraction of a percent. The ionization bias thus depends on where the distribution error is concentrated in energy space.

\FloatBarrier
\section{Majorant-Invariant Bounded-Candidate Algorithms}
\label{sec:algorithms}

In argon at $30\Td$, restoring the mean candidate count alone increased the absolute ionization bias. We now turn to the swarm growth rate and ask how to cancel its leading error. For a second-order schedule with modified generator $G+h^2C+\Ocal(h^3)$ and a simple isolated mode normalized by $\psi^{\mathsf T}f_*=1$, the leading bias is $h^2\psi^{\mathsf T}Cf_*$. For \scheme{midP}, only the splitting defect $C_S$ contributes to this projection.

Our construction proceeds in two steps. We first match Poisson factorial moments to make the expected pure-collision update independent of the majorant. We then distribute the tests between the two endpoints to control the growth-mode projection. Table~\ref{tab:scheme_overview} compares \scheme{midP}, \scheme{end2} and \scheme{end3} with the V\&S and continuous-time baselines. The remaining four schedules isolate the effects of count and timing.

\begin{table}[H]
  \centering
  \caption{Summary of propagation order, majorant invariance, admissibility range, candidate counts, and field pushes across the eight discrete schedules and the continuous-time reference (\scheme{event}). The upper block uses one unsegmented push per interior step and the lower block uses segmented pushes. The admissibility range assumes $\Lambda\ge\nu_{\max}$. The order refers to the full distribution under exact field flow.}
  \label{tab:scheme_overview}
  \footnotesize
  \setlength{\tabcolsep}{3.5pt}
  \begin{tabular}{@{}l c c c c c l@{}}
    \toprule
    Method & Order & \shortstack{$\Lambda$-inv.\\propagator} & Range & Candidates & Pushes & Distinguishing property \\
    \midrule
    \scheme{single} & $1$ & No  & $\chi > 0$ & $\le 1$ & $1$ (merged) & Classic V\&S \\
    \scheme{clip2} & $2$ & No  & $\chi > 0$ & $\le 2$ & $1$ (merged) & Clipped Poisson count \\
    \scheme{free2} & $2$ & Yes & $0<\chi\le1$ & $\le 2$ & $1$ (merged) & PGF count at the midpoint \\
    \scheme{midP} & $2$ & Yes & $\chi > 0$ & $\operatorname{Pois}(\chi)$ & $1$ (merged) & Exact collision substep \\
    \scheme{end2} & $2$ & Yes & $0<\chi\le1$ & $\le 2$ & $1$ (full) & Exact two-term steady momentum for fixed $f_0$ \\
    \scheme{end3} & $2$ & Yes & $0<\chi\le1$ & $\le 3$ & $1$ (full) & Third-order principal growth \\
    \midrule
    \scheme{dyson2} & $2$ & Yes & $0<\chi\le1$ & $\le 2$ & $N+1$ & Pure collision truncation $C_L$ \\
    \scheme{dyson3} & $3$ & Yes & $0<\chi\le1$ & $\le 3$ & $N+1$ & Third-order full propagation \\
    \scheme{event} & Exact & Yes & $\chi>0$ & $\operatorname{Pois}(\chi)$ & $N+1$ & Continuous-time reference \\
    \bottomrule
  \end{tabular}
\end{table}

\subsection{Limitations of Poisson clipping}
\label{sec:clipped_two}

Clipping the Poisson stream after $m$ candidates yields $K_\Lambda^{[m]} = \E[P_\Lambda^{\min(N,m)}]$. For $m = 2$, this clipped two-candidate scheme (labeled \scheme{clip2} in plots and tables) has the expected pure-collision propagator
\begin{equation}
  K_\Lambda^{[2]}(h) = \e^{-\chi} I + \chi\e^{-\chi} P_\Lambda + \bigl[1 - (1+\chi)\e^{-\chi}\bigr] P_\Lambda^2.
  \label{eq:two_prop}
\end{equation}
The second candidate acts on the velocity produced by the first test, and null outcomes still consume candidate slots. The probabilities in Eq.~\eqref{eq:two_prop} are nonnegative for every $\chi \ge 0$. Clipping changes the update only when at least three candidates arrive, an event of probability $\Ocal(h^3)$ at fixed $\Lambda$. The local collision error is therefore $\Ocal(h^3)$, and symmetric splitting gives a second-order method. Its leading modified-generator error still depends explicitly on the majorant:
\begin{equation}
  C_{\mathrm{clip2}} = C_S - \frac{1}{6}(\Lambda^2 L + 2\Lambda L^2 + L^3).
  \label{eq:C_two}
\end{equation}
Using $m$ V\&S substeps at the midpoint reduces the collision defect to $\Ocal(h/m)$ but retains the splitting error of \scheme{midP} in the limit (Section~\ref{sec:splitting} and Supplementary Table~\ref{tab:subcycle_vs}). To preserve majorant invariance at finite $m$, we choose the count probabilities directly.

\subsection{Probability-generating-function construction}
\label{sec:pgf_family}

We seek a count law supported on $0,\ldots,m$ whose expected collision update matches $\e^{hL}$ through order $m$ and is independent of $\Lambda$. A natural target is the degree-$m$ Taylor polynomial of $\e^{hL}$. Its coefficients in powers of $L$ are fixed by the physical dynamics. Its coefficients in powers of $P_\Lambda$ can serve as sampling probabilities wherever they are nonnegative. We substitute $hL = \chi(P_\Lambda - I)$ and expand the target polynomial in powers of $P_\Lambda$. This defines the probability generating function (PGF) of the candidate-count probabilities $p_j(\chi) = \Pp(N=j)$:
\begin{equation}
  \sum_{j=0}^{m} p_j(\chi)\, z^j = \sum_{k=0}^{m} \frac{\chi^k (z - 1)^k}{k!}.
  \label{eq:pgf}
\end{equation}
Differentiating Eq.~\eqref{eq:pgf} at $z = 1$ shows that the first $m$ factorial moments of the candidate count match those of a Poisson distribution with mean $\chi$. Because $P_\Lambda = I + L/\Lambda$, every power of the majorant cancels identically:
\begin{equation}
  \sum_{j=0}^{m} p_j(\chi)\, P_\Lambda^j
  = \sum_{k=0}^{m} \frac{\chi^k}{k!}(P_\Lambda - I)^k
  = \sum_{k=0}^{m} \frac{h^k}{k!} L^k.
  \label{eq:free_pure}
\end{equation}

\paragraph{Connection with linear SSP theory.}
Let $R_m(x)=\sum_{k=0}^m x^k/k!$. From the Taylor expansion of $R_m$ about $-\chi$ in Eq.~\eqref{eq:pgf}, the weights take the form
\begin{equation}
  p_j(\chi)=\frac{\chi^j}{j!}R_m^{(j)}(-\chi),\qquad 0\le j\le m.
\end{equation}
For $\chi>0$, nonnegativity of all weights is equivalent to absolute monotonicity of $R_m$ at $-\chi$. The classical radius of absolute monotonicity (threshold factor) is one for every $m\ge1$~\cite{kraai1986}. Indeed, $R_m^{(j)}(-\chi)=R_{m-j}(-\chi)$ is a nonnegative alternating sum for $0\le\chi\le1$, whereas $p_{m-1}(\chi)=\chi^{m-1}(1-\chi)/(m-1)!$ is negative for $\chi>1$.

Since $P_\Lambda=I+L/\Lambda$ is a forward Euler step of length $1/\Lambda$, Eq.~\eqref{eq:free_pure} expresses the pure collision update as a convex combination of iterated forward Euler steps. This is the classical strong-stability-preserving (SSP) representation of the $m$-stage, order-$m$ explicit stability polynomial for linear autonomous systems, with optimal linear SSP coefficient one~\cite[Propositions~3.1--3.2]{gottlieb2001}.

For $m=2$, the candidate-count probabilities are
\begin{equation}
  (p_0, p_1, p_2) = \left(1 - \chi + \frac{\chi^2}{2},\; \chi - \chi^2,\; \frac{\chi^2}{2}\right).
  \label{eq:w_m2}
\end{equation}
We call a schedule \emph{majorant-invariant} if, at fixed $h$ and fixed physical operators, its expected one-step propagator is the same for every admissible $\Lambda$ (for the endpoint schedules constructed here, $\nu_{\max}\le\Lambda\le1/h$). This propagator advances the expected electron distribution in an ionizing swarm and defines the Markov transition kernel in a number-conserving model.

For single trajectories, including those with weight doubling, the law of physical collisions and direct event counts is invariant under changes in $\Lambda$, while the expected number of tests remains $\Lambda h$.\footnote{The variance of candidate-level conditional-expectation estimators and the population variance under explicit within-step branching can depend on $\Lambda$.}

\paragraph{Placement of collision tests.}
Sampling a term of the SSP mixture fixes the number of tests. Their timing relative to the field push remains free. For example, \scheme{end3} and \scheme{dyson3} share the count law in Eq.~\eqref{eq:w_m3} of Appendix~\ref{app:dyson3_proof}, but only \scheme{end3} places all tests at the endpoints.

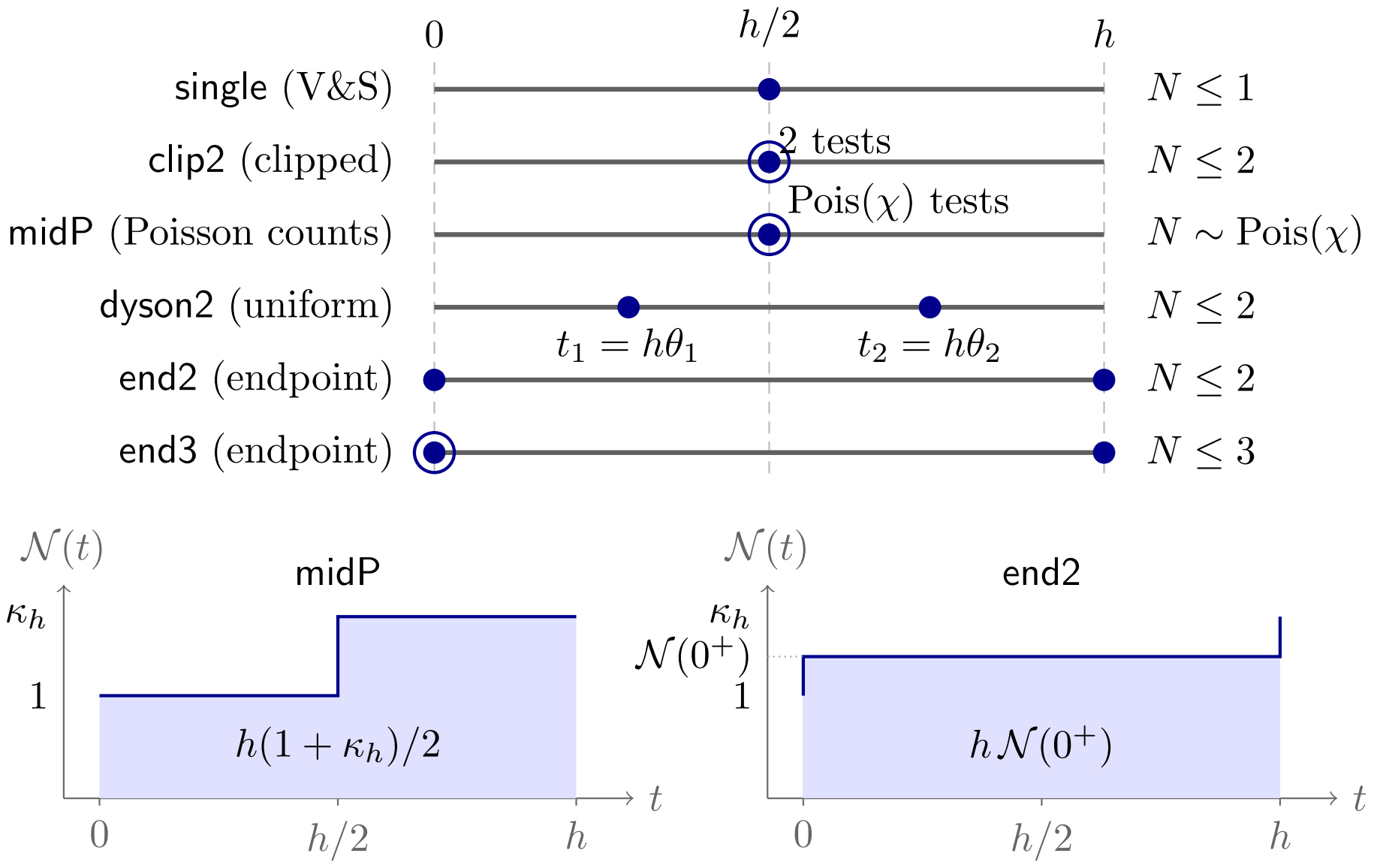
\begin{figure}[!htbp]
  \centering
  \begin{tikzpicture}[x=1.18cm,y=0.64cm,font=\small]
    \draw[gray!55,densely dashed] (0,0.37) -- (0,-5.38)
      (2.5,0.37) -- (2.5,-5.38) (5,0.37) -- (5,-5.38);
    \node[above] at (0,0.37) {$0$};
    \node[above] at (2.5,0.37) {$h/2$};
    \node[above] at (5,0.37) {$h$};
    \foreach \method/\row/\nlabel in {%
      {\sffamily single} (V\&S)/0/{$N\le 1$},%
      {\sffamily clip2} (clipped)/-1/{$N\le 2$},%
      {\sffamily midP} (Poisson counts)/-2/{$N\sim\operatorname{Pois}(\chi)$},%
      {\sffamily dyson2} (uniform)/-3/{$N\le 2$},%
      {\sffamily end2} (endpoint)/-4/{$N\le 2$},%
      {\sffamily end3} (endpoint)/-5/{$N\le 3$}} {
      \node[anchor=east] at (-0.18,\row) {\method};
      \draw[very thick,gray!75!black] (0,\row) -- (5,\row);
      \node[anchor=west] at (5.20,\row) {\nlabel};
    }
    \foreach \cx/\cy in {2.5/0,2.5/-1,2.5/-2,1.45/-3,3.70/-3,0/-4,5/-4,0/-5,5/-5}
      \fill[blue!55!black] (\cx,\cy) circle (2.8pt);
    \draw[blue!55!black,thick] (2.5,-1) circle (5.0pt);
    \draw[blue!55!black,thick] (0,-5) circle (5.0pt);
    \draw[blue!55!black,thick] (2.5,-2) circle (5.0pt);
    \node[above right,inner sep=2pt] at (2.5,-1) {$2$ tests};
    \node[above right,inner sep=2pt] at (2.57,-1.96) {$\operatorname{Pois}(\chi)$ tests};
    \node[below] at (1.45,-3.08) {$t_1=h\theta_1$};
    \node[below] at (3.70,-3.08) {$t_2=h\theta_2$};
  \end{tikzpicture}

  \medskip
  \begin{tikzpicture}[x=1.05cm,y=0.80cm,font=\small]
    \foreach \offset/\method in {0/midP,6.2/end2} {
      \begin{scope}[xshift=\offset cm]
        \draw[->,gray!80!black] (-0.30,0) -- (4.48,0) node[right] {$t$};
        \draw[->,gray!80!black] (-0.30,0) -- (-0.30,2.35) node[above] {$\mathcal{N}(t)$};
        \node[above] at (2,2.18) {\scheme{\method}};
        \foreach \position/\time in {0/0,2/{h/2},4/h} {
          \draw[gray!80!black] (\position,0) -- ++(0,-0.08) node[below] {$\time$};
        }
        \node[left] at (-0.30,1.13) {$1$};
        \node[left] at (-0.30,2.00) {$\kappa_h$};
      \end{scope}
    }
    \fill[blue!12] (0,0) -- (0,1.13) -- (2,1.13) -- (2,2.00) -- (4,2.00) -- (4,0) -- cycle;
    \draw[thick,blue!55!black] (0,1.13) -- (2,1.13) -- (2,2.00) -- (4,2.00);
    \node at (2,0.57) {$h(1+\kappa_h)/2$};
    \begin{scope}[xshift=6.2cm]
      \fill[blue!12] (0,0) rectangle (4,1.56);
      \draw[thick,blue!55!black] (0,1.13) -- (0,1.56) -- (4,1.56) -- (4,2.00);
      \draw[gray!70,densely dotted] (-0.30,1.56) -- (0,1.56);
      \node[left] at (-0.30,1.56) {$\mathcal{N}(0^+)$};
      \node at (2,0.57) {$h\,\mathcal{N}(0^+)$};
    \end{scope}
  \end{tikzpicture}
  \caption{Candidate timing and electron exposure. Lines show field propagation and markers show tests, including null outcomes. Concentric circles indicate simultaneous tests. Each bounded schedule illustrates a branch reaching its cap. Adjacent midpoint half pushes merge across steps. In \scheme{dyson2}, the $t_j=h\theta_j$ are sorted uniform times. Shading shows exposure for an initial population of one and a final population of $\kappa_h$. Both endpoint schedules use the rectangular area determined by the expected population after the start tests.}
  \label{fig:candidate_timing}
\end{figure}

\subsection{Two-candidate endpoint schedule (\scheme{end2})}
\label{sec:end2}

For the count law in Eq.~\eqref{eq:w_m2}, two timing moments determine the second-order error (Figure~\ref{fig:candidate_timing}). Given two tests, draw normalized times $0\le\theta_1\le\theta_2\le1$ with midpoint symmetry $(\theta_1,\theta_2)\stackrel{d}{=}(1-\theta_2,1-\theta_1)$. Given one test, draw its time from $Q=\tfrac12(Q_1+Q_2)$, the average of the two marginals.

\begin{proposition}[Majorant invariance and unified two-candidate error coefficient]
\label{prop:pgf_unified}
Consider the two-candidate count probabilities in Eq.~\eqref{eq:w_m2} paired with any symmetric timing law that has marginal variance $\sigma_\theta^2 = \Var_Q(\theta)$ and mean spacing $d = \E[\theta_2-\theta_1]$. Across $\nu_{\max}\le \Lambda\le 1/h$, the expected one-step propagator $S$ is independent of $\Lambda$ and has the modified generator
\begin{equation}
  \begin{aligned}
    h^{-1}\log S &= G + h^2 C + \Ocal(h^3), \\[2pt]
    C &= C_L + \frac{1}{2}\!\left(\sigma_\theta^2 - \frac{1}{12}\right)\comm{A}{\comm{A}{L}}
      + \frac{1}{4}\!\left(d - \frac{1}{3}\right)\comm{L}{\comm{A}{L}},
    \qquad C_L := -\frac{1}{6} L^3.
  \end{aligned}
  \label{eq:unified_C}
\end{equation}
\end{proposition}
\begin{proof}
When $P_\Lambda = I + L/\Lambda$ is substituted into the expected propagator, the zero-insertion terms sum to $(p_0+p_1+p_2)F = F$. Every single insertion of $L$ occurs at a time drawn from $Q$, with coefficient $(p_1 + 2p_2)/\Lambda = h$, while the two-insertion term has coefficient $p_2/\Lambda^2 = h^2/2$ and depends on the timing only through the joint law of $(\theta_1,\theta_2)$. The expected propagator is therefore independent of $\Lambda$ across $\nu_{\max}\le\Lambda\le 1/h$. Expanding the field push through third order, using $\E_Q[\theta]=1/2$ by symmetry, and subtracting $\e^{h(A+L)}$ then leads to Eq.~\eqref{eq:unified_C}.
\end{proof}

Equation~\eqref{eq:unified_C} shows how timing controls the two commutators at fixed collision defect $C_L$ (Figure~\ref{fig:candidate_timing}). Midpoint tests (\scheme{free2}) yield $(\sigma_\theta^2,d)=(0,0)$ and $C=C_S+C_L$, whereas uniform interior times (\scheme{dyson2}) yield $(1/12,1/3)$ and cancel both commutators, leaving $C_L$ alone at the cost of segmented pushes (Appendix~\ref{app:dyson3}). Placing the tests at $0$ and $h$ instead produces $(1/4,1)$ while retaining one uninterrupted push.

\paragraph{Sampling at the endpoints.} The endpoint choice produces $C_{\mathrm{end2}}=C_L-2C_S$, reversing the sign of the midpoint splitting term and doubling its magnitude so that cancellation becomes possible on the growth mode. To implement \scheme{end2}, we split the one-candidate probability equally between the two endpoints and place a test at each endpoint whenever two candidates are drawn. A single uniform draw selects the start and end counts:
\begin{equation}
\begin{array}{c@{\qquad}l}
(k_0,k_1) & q_{k_0,k_1}(\chi)\text{ (per branch)}\\[1pt]
(0,0) & 1-\chi+\chi^2/2\\
(1,0),\ (0,1) & (\chi-\chi^2)/2\\
(1,1) & \chi^2/2 .
\end{array}
\label{eq:end2_branches}
\end{equation}

For any fixed linear field push $F$, averaging over these branches produces
\begin{align}
  S_{\mathrm{end2}}
  &= p_0 F + \frac{p_1}{2}(FP_\Lambda + P_\Lambda F) + p_2 P_\Lambda F P_\Lambda
  = F + \frac{h}{2}(FL + LF) + \frac{h^2}{2} L F L \nonumber \\
  &= \frac{1}{2} F + \frac{1}{2}(I + hL)\,F\,(I + hL).
  \label{eq:S_end2}
\end{align}
For $F=\e^{hA}$, Eq.~\eqref{eq:S_end2} is the linear specialization of Ohwada's characteristic formula~\cite[Eq.~(16)]{ohwada1998}. It also coincides with the two-stage integrating-factor Runge--Kutta method (IFRK2)~\cite{isherwood2018,ju2021}. In our notation, the predictor and corrector are
\begin{equation}
 f^{(1)}=F(I+hL)f^n,\qquad
 f^{n+1}=\tfrac12 Ff^n+\tfrac12(I+hL)f^{(1)}.
 \label{eq:end2_ifrk}
\end{equation}
Eliminating $f^{(1)}$ recovers Eq.~\eqref{eq:S_end2}. Ohwada~\cite[Sec.~V]{ohwada1998} formulated the direct simulation Monte Carlo update for the quadratic Boltzmann operator using binary collisions. For linear null collisions, the four probabilities above realize the same convex weights on a single particle. The cancellation of $\Lambda$ holds for any fixed linear $F$.

\paragraph{Error cancellation and momentum relaxation.} Proposition~\ref{prop:end2_structure} relates the optimal timing to the growth mode and establishes a separate identity for steady momentum balance.

\pagebreak[3]
\begin{proposition}[Extremal optimality and exact two-term momentum balance]
\label{prop:end2_structure}
\leavevmode\nopagebreak
\begin{enumerate}
  \item[\textnormal{(a)}] \emph{Extremal optimality.} On the principal ionizing eigenmode in Eq.~\eqref{eq:eigenpair}, define $c_X=\psi^{\mathsf T}C_Xf_*$ for $X=S,L$. The growth-mode projection of Eq.~\eqref{eq:unified_C} reduces to
  \begin{equation}
    \psi^{\mathsf T} C f_* = c_L + (12\sigma_\theta^2 - 6d + 1)c_S,
    \qquad
    12\sigma_\theta^2 - 6d + 1 \ge 3(d-1)^2 - 2 \ge -2,
    \label{eq:end2_extremal}
  \end{equation}
  with equality only at $(\theta_1,\theta_2)=(0,1)$ almost surely (\scheme{end2}). For $c_S\ne0$, define the projection ratio $\rho=c_L/c_S$. Whenever $\rho \ge 2$, \scheme{end2} minimizes $|\psi^{\mathsf T}Cf_*|$ over all symmetric two-candidate schedules and leaves the residual projection
  \begin{equation}
    c_L-2c_S = \frac{1}{6}\,\psi^{\mathsf T} L (A - \lambda I) L f_*.
    \label{eq:end2_proj}
  \end{equation}
  \item[\textnormal{(b)}] \emph{Exact steady momentum in the two-term model with fixed $f_0$.} Consider the unmagnetized two-term momentum equation with a frozen isotropic part $f_0$, namely $\partial_t f_1 = L_1 f_1 + A_{10}f_0$ (or a field-aligned component decoupled from transverse gyromotion), for an arbitrary speed-dependent momentum-transfer operator $L_1$. Writing the block field and collision maps as
  \begin{equation}
    F = \begin{pmatrix} I & 0 \\ hA_{10} & I \end{pmatrix},
    \qquad
    L = \begin{pmatrix} 0 & 0 \\ 0 & L_1 \end{pmatrix},
    \label{eq:twoterm_blocks}
  \end{equation}
  the \scheme{end2} propagator satisfies
  \begin{equation}
    (S_{\mathrm{end2}} - I)\begin{pmatrix} f_0 \\ f_1 \end{pmatrix}
    = \begin{pmatrix} 0 \\ h\!\left(I + \tfrac{h}{2}L_1\right)(A_{10}f_0 + L_1 f_1) \end{pmatrix}.
    \label{eq:end2_twoterm}
  \end{equation}
  Assume $L_1$ is invertible. The continuous steady momentum distribution $f_{1,*}=-L_1^{-1}A_{10}f_0$ is a fixed point of \scheme{end2}. It is the unique discrete fixed point when $I+\tfrac{h}{2}L_1$ is invertible. The expected distribution averaged over a step at this fixed point is also $f_{1,*}$, so the flux drift and the two-term Joule heating rate are exact for both readouts at any admissible $h$ satisfying this invertibility condition. Appendix~\ref{app:magnetized} analyzes how this property changes in crossed $\bm{E}\times\bm{B}$ fields.
\end{enumerate}
\end{proposition}

Appendix~\ref{app:end2_proof} gives the proof. For fixed-speed scattering with nonnegative mean scattering cosines, the discrete factor in part~(b) is invertible throughout the admissible range (Appendix~\ref{app:mixture_stability}).

Optimality here concerns the symmetric two-candidate family. Comparing \scheme{end2} with \scheme{midP}, which permits arbitrarily many candidates, requires a separate criterion (Section~\ref{sec:spectral_criterion}).

The residual projection in Eq.~\eqref{eq:end2_proj} helps explain why $\rho$ is close to 2 in our argon and helium swarms. Elastic collisions relax momentum much faster than energy at small $m_e/M$. In a spherical-harmonic basis, the $\ell=1$ momentum block dominates the projection of $L^3$ in these gases. In $LAL$, the field operator $A$ couples adjacent harmonics, so the two factors of $L$ cannot both act on the $\ell=1$ block. The remaining diagonal term $-\lambda L^2$ carries the small swarm growth rate. Section~\ref{sec:algo_det} quantifies the residual in all three gases.

Part~(b) isolates the effect of test placement on steady momentum. In the same frozen-isotropic two-term model, the competing schemes give
\begin{equation}
  f_{1,h}^{\mathrm{midP}} = \left(I + \frac{1}{12}h^2 L_1^2 + \cdots\right) f_{1,*},
  \qquad
  f_{1,h}^{\mathrm{dyson2}} = \left(I + \frac{1}{6}h^2 L_1^2 + \cdots\right) f_{1,*}.
  \label{eq:f1_inflation}
\end{equation}
The leading correction to $f_1$ for \scheme{dyson2} is twice that for \scheme{midP}. The \scheme{end2} update preserves the steady solution exactly in this model.

\paragraph{Counting ionizations at the endpoints.} In \scheme{end2}, ionization at the start contributes electron exposure over the full interval $h$. Ionization at the end contributes to the event count but adds zero exposure in that step. The shaded area in Figure~\ref{fig:candidate_timing} (lower right) is therefore $h\,\mathcal{N}(0^+)$, where $\mathcal{N}(0^+)$ is the expected population just after the start test. If ionization is the only number-changing reaction, the exposure-normalized rate on the discrete principal mode $f_h$ for \scheme{end2} is
\begin{equation}
  R_{\mathrm{ion},h}^{\mathrm{count}} = \frac{\kappa_h - 1}{h\,\one^{\mathsf{T}}\bigl(I + \tfrac{h}{2}L\bigr)f_h}
  = \lambda_h + \frac{h^2}{6}\lambda^3 + \Ocal(h^3).
  \label{eq:exposure_end2}
\end{equation}
The expected one-step count for channel $r_i^{\mathsf{T}}$ is given by
\begin{equation}
  \bar{N}_i^{\mathrm{end2}} = \frac{h}{2}\, r_i^{\mathsf{T}}\bigl[I + F(I + hL)\bigr]f_h.
  \label{eq:count_end2}
\end{equation}

\begin{remark}[Two-candidate order barrier]
\label{rem:third_order}
Two tests cannot reproduce a three-jump transition of order $h^3$. For a third-order reference, \scheme{dyson3} draws the count from the $m=3$ law in Eq.~\eqref{eq:pgf}, sorts that many independent uniform times on $[0,h]$, and advances the field exactly between tests. The first omitted Dyson term introduces a local defect $-h^4L^4/24+\Ocal(h^5)$ (Appendix~\ref{app:dyson3}), yielding third-order accuracy for the full distribution at the cost of segmented field pushes.
\end{remark}

\subsection{Three-candidate endpoint schedule (\scheme{end3})}
\label{sec:end3}

The cancellation in \scheme{end2} depends on the relaxation scales through $\rho$. We seek a schedule that cancels the leading growth-rate error for every gas and field with a simple isolated principal mode. A sufficient condition is $C=[G,Y]$ for some operator $Y$. Since the left and right principal modes share the same eigenvalue, $\psi^{\mathsf T}GYf_*=\psi^{\mathsf T}YGf_*=\lambda\psi^{\mathsf T}Yf_*$. Thus the commutator has zero projection even when it changes the distribution.

The two-candidate law in Eq.~\eqref{eq:w_m2} leaves too little freedom even for growth alone: when $A=0$ and $L$ has a simple principal eigenvalue $\lambda\ne0$, every placement produces
\[
 \lambda_h=h^{-1}\ln(1+h\lambda+h^2\lambda^2/2)
 =\lambda-h^2\lambda^3/6+\Ocal(h^3).
\]
To isolate the effect of test timing on the growth rate, we use the same candidate-count law for \scheme{end3} and \scheme{dyson3}. Both reproduce the cubic collision term. With segmented pushes, \scheme{dyson3} achieves third-order accuracy for the full distribution. We now ask whether endpoint tests alone can achieve the same order for the growth rate.

A related distinction between finite-time accuracy and long-time sampling accuracy arises in ergodic stochastic differential equations. In Langevin dynamics, the ordering of the split operators can improve configurational sampling~\cite{leimkuhler2013}. Invariant-measure order conditions~\cite{abdulle2014} and postprocessing~\cite{vilmart2015} can yield higher accuracy for stationary averages than the finite-time weak order would suggest.

Effective-order methods use a change of variables to raise the order of a numerical propagator~\cite{butcher1969,blanes1999,blanes2006}. This idea has also been studied for strong-stability-preserving Runge--Kutta methods~\cite{hadjimichael2013}. For a growing ionizing swarm, we apply this principle to the expected propagator to improve the accuracy of the principal eigenvalue while allowing second-order errors in the eigenfunctions. The joint sampling probabilities must remain nonnegative.

For a mirror-symmetric endpoint schedule matching the pure-collision terms through $L^3$, the second-order modified-generator defect is
\[
 C=\tfrac{1}{12}[A,[A,L]]+
 \tfrac12(c_{11}-\tfrac16)[L,[A,L]],
\]
where $c_{11}$ multiplies $h^2 LFL$. Chin's correctability criterion~\cite{chin2004} equates the two double-commutator coefficients, which sets $c_{11}=1/3$ and $C=[G,Y]$ with $Y=[A,L]/12$. Because the similarity transform in Appendix~\ref{app:end3} leaves the principal multiplier unchanged, the growth rate gains one order without applying a processor to the particles. To realize this coefficient with at most three candidates, we combine the count law in Eq.~\eqref{eq:w_m3} with the following joint probabilities for the start and end counts:
\begin{equation}
\begin{array}{c@{\qquad}l}
(k_0,k_1) & q_{k_0,k_1}(\chi)\text{ (per branch)}\\[1pt]
(0,0) & 1-\chi+\chi^2/2-\chi^3/6\\
(1,0),\ (0,1) & \chi/2-\chi^2/2+\chi^3/4\\
(2,0),\ (0,2) & \chi^2(1-\chi)/12\\
(1,1) & \chi^2(1-\chi)/3\\
(2,1),\ (1,2) & \chi^3/12 .
\end{array}
\label{eq:end3_branches}
\end{equation}
Summing over branches with the same $k_0+k_1$ recovers the three-candidate law in Eq.~\eqref{eq:w_m3}. Each branch applies $k_0$ tests, the full field push $F=\e^{hA}$, and $k_1$ tests, with at most two tests at either endpoint.

\begin{proposition}[Majorant invariance and growth accuracy of \scheme{end3}]
\label{prop:end3}
For fixed linear $A$ and $L$ and $\nu_{\max}\le\Lambda\le1/h$, the expected one-step propagator is
\begin{align}
 S_{\mathrm{end3}}={}&F+\frac{h}{2}(LF+FL)
 +\frac{h^2}{12}(L^2F+4LFL+FL^2)
 +\frac{h^3}{12}(L^2FL+LFL^2).
 \label{eq:S_end3}
\end{align}
With $Y=[A,L]/12$, its modified generator is $G+h^2[G,Y]+\Ocal(h^3)$. On the simple isolated principal mode of Eq.~\eqref{eq:eigenpair}, the growth rate $\lambda_h=h^{-1}\ln\kappa_h$ has the expansion
\begin{equation}
 \lambda_h=\lambda-\frac{h^3}{24}\psi^{\mathsf T}
       \bigl(L^4+[A,L]^2\bigr)f_*+\Ocal(h^4).
 \label{eq:end3_growth}
\end{equation}
The step-boundary distribution generally has an $\Ocal(h^2)$ error.
\end{proposition}

Since $\psi^{\mathsf T}[G,Y]f_*=0$, the quadratic growth-rate error vanishes for any relaxation scales. The cubic coefficient in Eq.~\eqref{eq:end3_growth} differs from that of \scheme{dyson3} by $-\psi^{\mathsf T}[A,L]^2f_*/24$.

\paragraph{Order limit for a single field push.} For general noncommuting $A$ and $L$, \scheme{end3} attains the highest possible order within the class $\sum_{a,b}c_{ab}h^{a+b}L^a F L^b$ with fixed coefficients. Appendix~\ref{app:end3} proves this third-order limit for any candidate cap.

\paragraph{Channel counts.} As in \scheme{end2}, the electron exposure is $h$ times the expected population after the start tests. For \scheme{end3} this is $h\,\one^{\mathsf T}(I+hL/2+h^2L^2/12)f_h$. For a channel with continuous rate $R_i=r_i^{\mathsf T}f_*$ and number-conserving field flow, its exposure-normalized count rate satisfies
\begin{equation}
 R_{i,h}^{\mathrm{count}}-R_i
 =\frac{h^2\lambda}{12}\bigl(\lambda R_i+r_i^{\mathsf T}Af_*\bigr)
  +\Ocal(h^3).
 \label{eq:end3_rate}
\end{equation}
Thus the count rate for each channel is third-order accurate in a conserving steady state. In a growing or decaying swarm, the second-order count term is proportional to the net growth rate $\lambda$. Appendix~\ref{app:end3} derives these identities.

\paragraph{Drift along the orbit.} The choice of velocity sample can suppress the leading drift error. In the unmagnetized frozen-isotropic two-term model of Proposition~\ref{prop:end2_structure}(b), the step-boundary momentum error of \scheme{end3} starts at $-h^2 L_1^2 f_{1,*}/12$. Averaging velocity over the field push cancels this term and leaves an $\Ocal(h^4)$ drift error (Appendix~\ref{app:end3}). This motivates measuring drift from particle displacements in the full swarm benchmarks.

Algorithm~\ref{alg:end2} implements both endpoint schedules with one field push.

\begin{algorithm}[H]
\caption{Single field--collision step for \scheme{end2} and \scheme{end3}.}
\label{alg:end2}
\small
\textbf{Require} a particle state, timestep $h$, majorant $\Lambda\ge\nu_{\max}$ with $\chi=\Lambda h\le1$, and full collisionless field push $F$. When sampling neutral velocities explicitly, require $\Lambda\ge n_g\sup_g[g\sigma_{\mathrm{tot}}(g)]$ (Section~\ref{sec:phys_model}).
\par\smallskip
Draw one $u\sim\mathcal U(0,1)$ and use the branch probabilities to sample the start and end counts $(k_0,k_1)$.
Use Eq.~\eqref{eq:end2_branches} for \scheme{end2} or Eq.~\eqref{eq:end3_branches} for \scheme{end3}.
\par\smallskip
\noindent\begin{tabular}{@{}ll@{}}
  \textbf{Start} & Perform $k_0$ sequential candidate tests at $t^n$. \\
  \textbf{Field push} & Apply $F$ once and add $hw_p$ to the exposure using the weight after the start tests. \\
  \textbf{End} & Perform $k_1$ sequential candidate tests at $t^{n+1}$.
\end{tabular}
\par\smallskip
Each test updates velocity, weight, and channel counts according to its outcome. Complete the end tests of step $n$ before the start tests of step $n+1$. At ionization, explicitly tracked daughters inherit the remaining tests and draw independent outcomes. Sharing the schedule preserves the expected update but can correlate the numbers of descendants.
\vspace{2pt}
\end{algorithm}

\subsection{A spectral criterion for growth-rate accuracy}
\label{sec:spectral_criterion}

For a simple isolated principal mode, write $\Delta\lambda_j=\lambda_{h,j}-\lambda$ for schedule $j$. The modified generators $G+h^2C_j+\Ocal(h^3)$ give
\begin{equation}
\begin{array}{c|cc}
 j & C_j & \psi^{\mathsf T}C_j f_*\\ \hline
 \mathrm{midP} & C_S & c_S\\
 \mathrm{end2} & C_L-2C_S & c_L-2c_S\\
 \mathrm{end3} & [G,Y] & 0
\end{array}
\qquad
\Delta\lambda_j=h^2\psi^{\mathsf T}C_j f_*+\Ocal(h^3).
\label{eq:schedule_projections}
\end{equation}
Each entry in the last column can be computed from the continuous eigenmodes before running any discrete schedule. For $c_S\ne0$, the ratio of absolute errors satisfies
\begin{equation}
  \lim_{h\to0}\frac{|\Delta\lambda_{\mathrm{end2}}|}{|\Delta\lambda_{\mathrm{midP}}|}
  =|\rho-2|,\qquad \rho=c_L/c_S .
  \label{eq:rho_ratio}
\end{equation}
Thus \scheme{end2} has the smaller leading growth-rate error for $1<\rho<3$, and \scheme{midP} for $\rho<1$ or $\rho>3$. At $\rho=1$ or $3$, higher orders determine their ranking. For \scheme{end3}, the growth-mode projection of the quadratic error vanishes for every $\rho$. Appendix~\ref{sec:three_state} compares the full propagators and checks majorant invariance on a three-state system. The gas benchmarks below test whether the ranking from Eq.~\eqref{eq:rho_ratio} persists at practical timesteps on both sides of the $\rho=3$ crossover.

\section{Numerical Accuracy and Computational Efficiency}
\label{sec:algo_results}

We first test whether the growth-mode projection predicts which schedule is more accurate. We then examine how the ranking changes with the observable and how much work each schedule requires at a fixed ionization tolerance.

\subsection{Testing the spectral criterion across gases}
\label{sec:algo_det}
\label{sec:multi_gas}

\begin{figure}[!htbp]
  \centering
  \includegraphics[width=\linewidth]{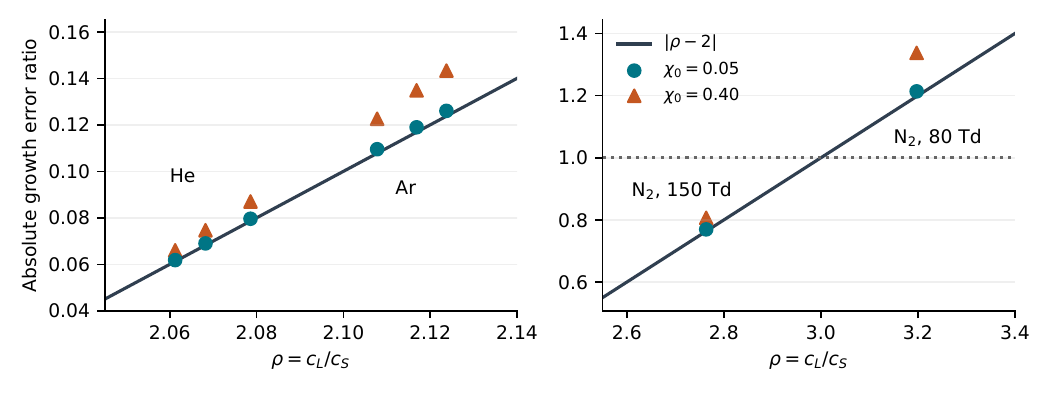}
  \caption{Absolute principal growth-rate error of \scheme{end2} divided by that of \scheme{midP}. The line uses continuous-mode projections on the same velocity grid as each pair of discrete propagators. Left: He at 15, 30 and $50\Td$ and Ar at 30, 50 and $100\Td$. Right: nitrogen at $80$ and $150\Td$, on opposite sides of the crossover at $\rho=3$. The dotted line denotes equal errors. Ratios below one favor \scheme{end2}.}
  \label{fig:rho_ratio}
\end{figure}

The continuous nitrogen modes give $\rho=3.20$ at $80\Td$ and $2.76$ at $150\Td$. Equation~\eqref{eq:rho_ratio} therefore predicts that the leading absolute growth-rate error of \scheme{end2} is 20\% larger than that of \scheme{midP} at the lower field and 24\% smaller at the higher field. At both tested timesteps, the discrete growth rates confirm the reversal in nitrogen (Figure~\ref{fig:rho_ratio}) and the ranking predicted by the limiting ratio in all eight gas--field cases. The largest absolute difference between the discrete and limiting ratios is below $0.017$ at $\chi_0=0.05$ and reaches $0.140$ at $\chi_0=0.40$.

To identify the physical origin of the crossover, we resolve the collision contribution by angular harmonic. Since $L$ is block diagonal in harmonic degree (Supplementary Eq.~\eqref{eq:radial_coll}), the signed contribution of degree $\ell$ to $c_L$ is $c_{L,\ell}=-\psi_\ell^{\mathsf T}L_\ell^3 f_{*,\ell}/6$. We report each share as $c_{L,\ell}/c_L$, with $c_L=\sum_\ell c_{L,\ell}$.

In argon and helium, the $\ell=1$ momentum block contributes 98.6--99.3\% and $\rho$ ranges from 2.06 to 2.12. The residual projection $c_L-2c_S$ in \scheme{end2} is roughly 3--6\% of $c_L$, keeping the ionization bias at $\chi_0 = 0.40$ below $0.5\%$ in argon and $0.2\%$ in helium, as predicted by the angular structure in Proposition~\ref{prop:end2_structure}. By contrast, the clipped midpoint schedule \scheme{clip2} removes the first-order bias but retains a majorant-dependent error, while the uniform interior schedule \scheme{dyson2} retains the uncanceled $C_L$ term and produces roughly twice the ionization bias of \scheme{midP} (Supplementary Tables~\ref{tab:argon_schemes} and~\ref{tab:multi_gas_obs}).

In nitrogen, vibrational energy loss weakens the separation between momentum and energy relaxation, so that the $\ell=1$ shares fall to 89.2\% at $80\Td$ and 93.1\% at $150\Td$. The isotropic block contributes 2.0\% and 1.3\%, respectively, and the $\ell\ge2$ blocks account for the remaining 8.8\% and 5.6\%. Field coupling between adjacent harmonics enters the residual $c_L-2c_S$ through $LAL$ in Eq.~\eqref{eq:end2_proj}. The residual amounts to 37.4\% and 27.6\% of $c_L$, respectively, placing the two fields on opposite sides of the $\rho=3$ crossover.

The near cancellation in argon and helium depends on the angular relaxation rates. Even at fixed momentum-transfer cross section, anisotropic scattering can change the relaxation of higher harmonics and hence $\rho$. The commutator cancellation for \scheme{end3} holds independently of the relative contributions of these harmonics.

The spectral criterion ranks the schedules by their growth-rate errors. We next test whether this ranking carries over to reaction counts and transport.

\subsection{Ionization, excitation, energy, and drift}
\label{sec:end3_nitrogen}

In nitrogen the ionization counts at $\chi_0=0.40$ follow the predicted change in ranking. Switching from \scheme{midP} to \scheme{end2} raises the ionization-count bias from $1.99\%$ to $2.66\%$ at $80\Td$ and lowers it from $1.24\%$ to $1.00\%$ at $150\Td$. At both fields, \scheme{end2} increases the absolute biases in mean energy and $v=0\to1$ vibrational excitation, yet reduces the absolute step-boundary drift bias by a factor of 25--30, consistent with Proposition~\ref{prop:end2_structure}(b) (Table~\ref{tab:endpoint_gases} and Supplementary Table~\ref{tab:end3_nitrogen}).

Allowing a third test improves ionization accuracy at both fields. Relative to \scheme{end2}, \scheme{end3} reduces the absolute ionization-count bias at $\chi_0=0.40$ by a factor of 14 at $80\Td$ and 12 at $150\Td$ (Table~\ref{tab:endpoint_gases}). The gain persists on both sides of the $\rho=3$ crossover because the growth-rate cancellation in Proposition~\ref{prop:end3} is independent of $\rho$. Across the four cases, the absolute mean-energy bias of \scheme{end3} stays within $0.032\%$.

In a growing swarm, the coefficient of the quadratic count error in Eq.~\eqref{eq:end3_rate} is proportional to $\lambda$. For the six argon and helium cases, $\lambda/\Lambda_0$ ranges from $1.07\times10^{-6}$ to $5.65\times10^{-4}$ (Supplementary Table~\ref{tab:cont_ref}). Whenever the quadratic coefficient is nonzero, this term dominates as $h\to0$.

Over the measured timestep ranges, however, the ionization-count errors exhibit nearly cubic convergence. The observed orders range from $2.93$ to $3.10$ for $\chi_0=0.0125$--$0.05$ in nitrogen and $0.005$--$0.05$ in argon and helium.

Comparing \scheme{end3} with \scheme{dyson3} isolates the effect of test timing at a fixed candidate-count law. The cubic growth-rate errors of both schedules share the pure-collision contribution $-\psi^{\mathsf T}L^4f_*/24$. In the argon, helium, and nitrogen benchmarks, the additional term $-\psi^{\mathsf T}[A,L]^2f_*/24$ in \scheme{end3} partially cancels this contribution (Eq.~\eqref{eq:end3_growth}).

In nitrogen at $\chi_0=0.05$, the absolute growth-rate error of \scheme{end3} is $58\%$ smaller than that of \scheme{dyson3} at $80\Td$ and $65\%$ smaller at $150\Td$. The reduction reaches $95\%$ in argon at $100\Td$ and $98\%$ in helium at $50\Td$.

\begin{table}[!htbp]
  \centering
  \caption{Signed deterministic relative biases (\%) of \scheme{midP} and the endpoint schedules at $\chi_0=0.40$ and $\Lambda=\Lambda_0$. The shared velocity grids for each case have $(n_r,\ell_{\max})=(320,10)$ in argon, $(360,10)$ in helium, $(560,14)$ in nitrogen at $80\Td$, and $(440,12)$ at $150\Td$. The drift biases for $W_{\mathrm{F},h}$ and $\bar W_{\mathrm{F},h}$ both use the continuous reference $W_{\mathrm{F},*}$.}
  \label{tab:endpoint_gases}
  \small
  \begin{tabular}{@{}l r l rrrr@{}}
    \toprule
    Gas & $E/n_g$ & Method & $R_{\mathrm{ion},h}^{\mathrm{count}}$ & $\bar{\varepsilon}$ & $W_{\mathrm{F},h}$ & $\bar W_{\mathrm{F},h}$ \\
    \midrule
    Ar & $100\Td$ & \scheme{midP} & $+1.5650$ & $-0.0250$ & $+0.8446$ & $+0.8444$ \\
       &          & \scheme{end2} & $+0.1919$ & $+0.0104$ & $-0.0095$ & $-0.0100$ \\
       &          & \scheme{end3} & $+0.0010$ & $+0.0015$ & $-0.8191$ & $+0.0117$ \\
    \addlinespace[2pt]
    He & $50\Td$  & \scheme{midP} & $+1.1906$ & $+0.1897$ & $+0.9953$ & $+0.9944$ \\
       &          & \scheme{end2} & $+0.0786$ & $+0.0173$ & $-0.0008$ & $+0.0043$ \\
       &          & \scheme{end3} & $+0.0077$ & $+0.0098$ & $-1.0969$ & $+0.0132$ \\
    \addlinespace[2pt]
    $\mathrm{N}_2$ & $80\Td$ & \scheme{midP} & $+1.9876$ & $+0.1746$ & $+0.3214$ & $+0.3214$ \\
                   &         & \scheme{end2} & $+2.6586$ & $+0.4471$ & $+0.0106$ & $-0.0001$ \\
                   &         & \scheme{end3} & $-0.1886$ & $-0.0315$ & $-0.3409$ & $-0.0017$ \\
    \addlinespace[2pt]
    $\mathrm{N}_2$ & $150\Td$ & \scheme{midP} & $+1.2438$ & $+0.1536$ & $+0.3667$ & $+0.3666$ \\
                   &          & \scheme{end2} & $+1.0036$ & $+0.1881$ & $+0.0144$ & $+0.0073$ \\
                   &          & \scheme{end3} & $-0.0815$ & $-0.0155$ & $-0.4137$ & $-0.0023$ \\
    \bottomrule
  \end{tabular}
\end{table}

Drift is particularly sensitive to the choice of sampling time. In helium at $50\Td$ and $\chi_0=0.40$, \scheme{end3} has the smallest absolute ionization bias of the three schedules but the largest absolute bias in step-boundary drift (Table~\ref{tab:endpoint_gases}). Using displacement per unit electron exposure for $\bar W_{\mathrm{F},h}$ (Section~\ref{sec:det_solver}) reduces the absolute drift bias from $1.0969\%$ to $0.0132\%$ on the same trajectories, an 83-fold reduction.

The step-boundary drift in \scheme{end3} converges at order $2.00$--$2.01$, consistent with the eigenvector error. Orbit averaging raises the observed order in nitrogen to $2.96$--$3.15$ and keeps the absolute drift bias at or below $0.0023\%$ at $\chi_0=0.40$. When drift is sampled at step boundaries, \scheme{end2} is the most accurate of the three schedules at this timestep in all four cases.

\begin{figure}[!t]
  \centering
  \includegraphics[width=0.92\linewidth]{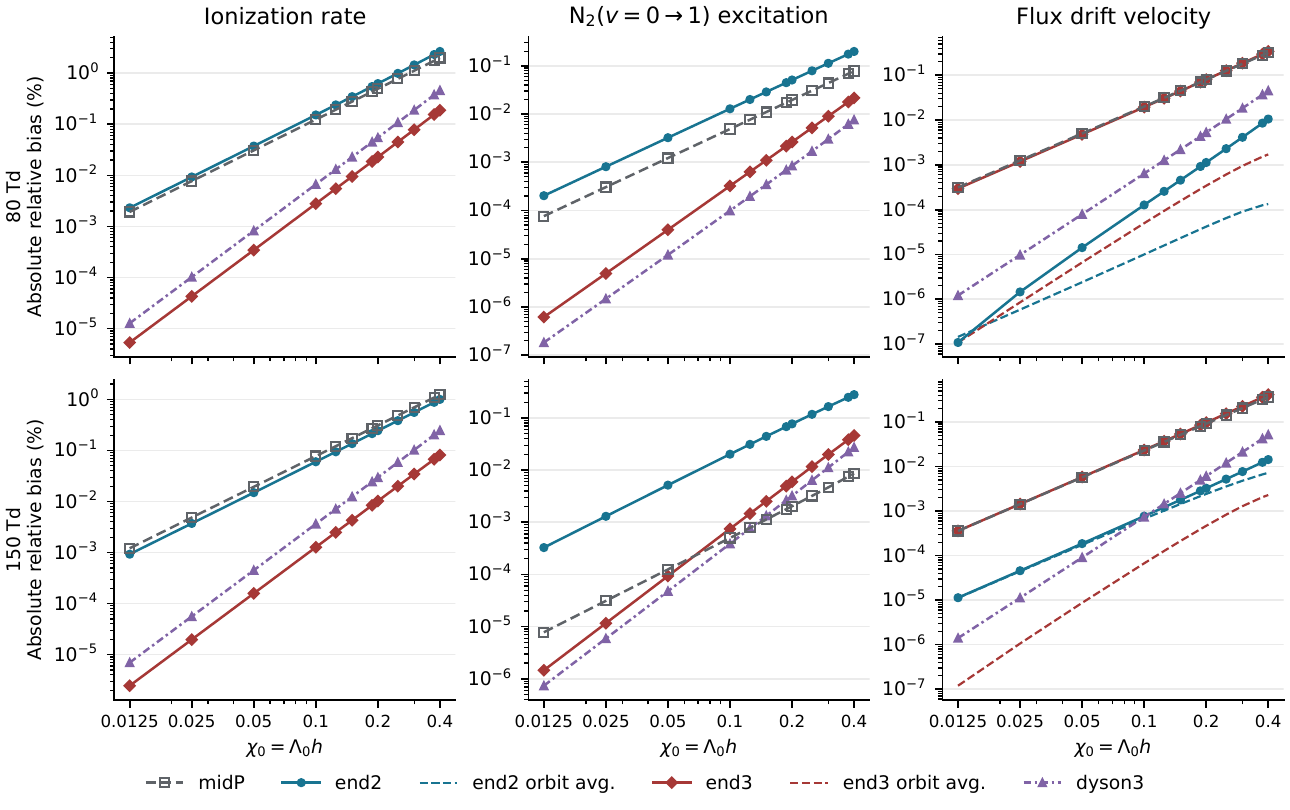}
  \caption{Absolute relative biases in pure nitrogen at 80 and $150\Td$ and $\Lambda=\Lambda_0$. Solid and broken lines with markers in the right panels give the step-boundary drift $W_{\mathrm{F},h}$, and dashed lines without markers give the orbit-averaged drift $\bar W_{\mathrm{F},h}$. The step-boundary biases of \scheme{midP} and \scheme{end3} nearly coincide in magnitude despite opposite signs. Each grid uses its own continuous reference (Table~\ref{tab:endpoint_gases}).}
  \label{fig:end3_nitrogen}
\end{figure}

The most accurate schedule for ionization need not be the most accurate for excitation. In nitrogen at $\chi_0=0.40$, \scheme{dyson3} predicts the $v=0\to1$ excitation rate more accurately than \scheme{end3}, which in turn outperforms \scheme{end2} at both fields (Figure~\ref{fig:end3_nitrogen}). In argon--nitrogen mixtures, \scheme{end3} has the smallest absolute bias at all 500 scan points for ionization but at only 113 for this excitation channel, excluding ties (Supplementary Figure~\ref{fig:end3_mixture}).

\FloatBarrier
\subsection{Timestep limits and step counts at fixed ionization accuracy}
\label{sec:endpoint_steps}

\begin{figure}[H]
  \centering
  \includegraphics[width=0.96\linewidth]{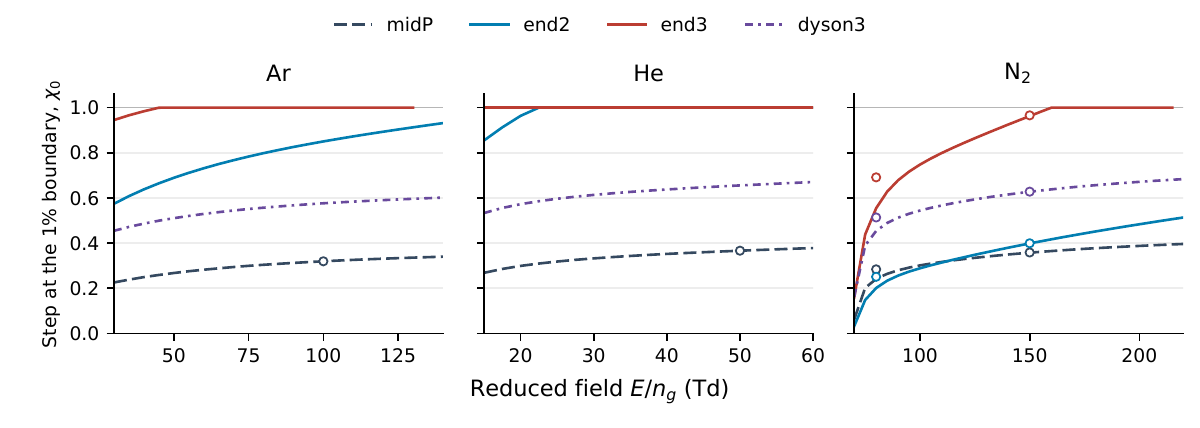}
  \caption{First crossing of $1\%$ absolute ionization-count bias. Each curve uses a fixed velocity grid at each field. A value of $\chi_0=1$ indicates that the bias stays within tolerance over the entire scan. The fixed-grid eigenvalue iteration leaves gaps for \scheme{end3} at 135 and $140\Td$ in argon and at $220\Td$ in nitrogen. Separate scans on wider velocity domains reach $\chi_0=1$ within the tolerance at those fields (Supplementary Section~\ref{app:end3_scans}). Open markers show refined-grid checks. In nitrogen at $80\Td$, refinement raises the crossing from $0.554$ to $0.691$ for \scheme{end3} and from $0.454$ to $0.514$ for \scheme{dyson3}.}
  \label{fig:end3_step_limits}
\end{figure}

With $\Lambda=\Lambda_0$, we define $\chi_{\max}$ by the first crossing of the tolerance for absolute ionization-count bias. This excludes isolated windows of agreement at larger steps. In nitrogen, the timestep limit for \scheme{end3} is $1.34$--$1.54$ times that for \scheme{dyson3} (Table~\ref{tab:nitrogen_crossings}). The sensitivity of the ionizing tail to velocity resolution is particularly evident at $80\Td$, where the $1\%$ crossing for \scheme{end3} shifts from $0.554$ on the 176-cell scan grid to $0.697$ on the 440-cell grid and $0.691$ on the 560-cell grid. We use the 560-cell thresholds for this field (Supplementary Table~\ref{tab:end3_grid80}). In argon and helium, \scheme{end3} reaches its admissibility limit $\chi_0=1$ over much of the field range (Figure~\ref{fig:end3_step_limits}).

For simulations that also require accurate transport, the admissible step depends on how the drift is measured. At $150\Td$ and $\chi_0=0.80$, \scheme{end3} meets a $1\%$ target for both ionization and vibrational excitation, yet the step-boundary drift bias reaches $1.84\%$. The same trajectories give an orbit-averaged drift bias of only $0.013\%$ (Table~\ref{tab:nitrogen_crossings}).

\begin{table}[!htbp]
  \centering
  \caption{Refined nitrogen first-crossing step limits $\chi_0$ for \scheme{end3} and \scheme{dyson3} at two ionization-count tolerances (upper block), and absolute biases (\%) of \scheme{end3} at $150\Td$, $\chi_0=0.80$ (lower block). Ratios use the unrounded step limits. The rate $R_{01,h}^{\mathrm{count}}$ is the exposure-normalized count rate for $\mathrm{N}_2(v=0\to1)$ vibrational excitation.}
  \label{tab:nitrogen_crossings}
  \small
  \begin{tabular}{@{}l r cc c@{}}
    \toprule
    Tolerance & $E/n_g$ & \scheme{end3} ($\chi_0$) & \scheme{dyson3} ($\chi_0$) & Ratio (\scheme{end3}/\scheme{dyson3}) \\
    \midrule
    $0.25\%$ & $80\Td$  & $0.44$ & $0.33$ & $1.34\times$ \\
             & $150\Td$ & $0.59$ & $0.40$ & $1.47\times$ \\
    $1.0\%$  & $80\Td$  & $0.69$ & $0.51$ & $1.35\times$ \\
             & $150\Td$ & $0.97$ & $0.63$ & $1.54\times$ \\
    \midrule
    \multicolumn{5}{@{}l@{}}{\emph{\scheme{end3} at $150\Td$ and $\chi_0=0.80$}} \\
    & \multicolumn{1}{c}{$R_{\mathrm{ion},h}^{\mathrm{count}}$} & $R_{01,h}^{\mathrm{count}}$ & $W_{\mathrm{F},h}$ & $\bar W_{\mathrm{F},h}$ \\
    Absolute bias & \multicolumn{1}{c}{$0.60\%$} & $0.32\%$ & $1.84\%$ & $0.013\%$ \\
    \bottomrule
  \end{tabular}
\end{table}

Over a duration $T$, each schedule at its limit takes approximately $\Lambda_0 T/\chi_{\max}$ steps. Our primary efficiency measure compares the step count of a baseline $b$ with that of \scheme{end3},
\begin{equation}
  S_{\rm step}(b)=\frac{N_{\rm step}^{b}}{N_{\rm step}^{\rm end3}}
  \simeq\frac{\chi_{\max}^{\rm end3}}{\chi_{\max}^{b}}.
  \label{eq:step_gain}
\end{equation}
Each schedule in Table~\ref{tab:step_gain} uses one push per interior step. When ionization accuracy sets the timestep, \scheme{end3} reduces the number of pushes relative to V\&S by about two orders of magnitude. Even relative to \scheme{midP}, the gain is a factor of 4.19 in argon and 2.43 in nitrogen.

\begin{table}[!htbp]
  \centering
  \caption{Collision steps at $1\%$ absolute ionization-count bias and step-count ratios from the unrounded crossings used in Figure~\ref{fig:regime_map}. The nitrogen calculation uses the refined 560-cell grid.}
  \label{tab:step_gain}
  \small
  \begin{tabular}{@{}lrrrrrrr@{}}
    \toprule
    & \multicolumn{4}{c}{$\chi_{\max}$} & \multicolumn{3}{c}{$S_{\rm step}(b)$} \\
    \cmidrule(lr){2-5}\cmidrule(l){6-8}
    Gas and field & V\&S & \scheme{midP} & \scheme{end2} & \scheme{end3} & V\&S & \scheme{midP} & \scheme{end2} \\
    \midrule
    Ar $30\Td$ & 0.00878 & 0.226 & 0.574 & 0.945 & 107.6 & 4.19 & 1.65 \\
    $\mathrm{N}_2$ $80\Td$ & 0.00348 & 0.284 & 0.251 & 0.691 & 198.7 & 2.43 & 2.75 \\
    \bottomrule
  \end{tabular}
\end{table}

\subsection{Particle verification and fixed-step GPU timings}
\label{sec:gpu_timing}

\paragraph{Particle verification.} Paired GPU runs resolve the predicted reduction in ionization bias from \scheme{midP} to \scheme{end2} in argon and helium (Supplementary Table~\ref{tab:gpu_verify}). In nitrogen at $\chi_0=0.40$, switching from \scheme{end2} to \scheme{end3} shifts the signed ionization-count bias by $-4.22\pm2.20$~pp at $80\Td$ and $-1.23\pm0.26$~pp at $150\Td$. Both intervals include the deterministic predictions (Supplementary Table~\ref{tab:end3_particles}).

The paired runs also resolve the predicted reduction in step-boundary drift bias at both nitrogen fields. Orbit-averaged \scheme{end3} drift agrees with the event-driven reference within $95\%$ confidence intervals of half-width about $0.03$~pp.

\paragraph{GPU performance.} At a $1\%$ ionization-count bias target in argon, the tested \scheme{midP} steps were $16$--$32$ times as large as the V\&S steps, with a measured speedup of $3.4$--$4.0\times$ for the synchronized \scheme{midP} kernels (Supplementary Table~\ref{tab:argon_timing_full}). Table~\ref{tab:gpu_timing} compares five schedules at a common step and at matched ionization accuracy in nitrogen.

\begin{table}[!htbp]
  \centering
  \caption{Median GPU kernel time (s) for five synchronized schedules at a common step and at matched nitrogen ionization accuracy. Timings use five interleaved repeats on an RTX 4070 SUPER, with 24 blocks of 4096 trajectories, warm-up $768/\Lambda_0$, and sampling $1536/\Lambda_0$. Parentheses give the largest timed step $\chi_0\le0.40$ meeting the deterministic tolerance. The lower block reuses the common-step measurements for within-step exact Poisson sampling (\scheme{event}).}
  \label{tab:gpu_timing}
  \small
  \begin{tabular}{@{}l rrrr c@{}}
    \toprule
    Gas and field & \scheme{midP} & \scheme{end2} & \scheme{end3} & \scheme{dyson3} & \scheme{event} \\
    \midrule
    \multicolumn{6}{@{}l}{Common step $\chi_0=0.40$} \\
    Ar $100\Td$              & 1.434 & 1.322 & 1.440 & 1.461 & 1.718 \\
    $\mathrm{N}_2$ $80\Td$   & 1.383 & 1.282 & 1.412 & 1.436 & 1.675 \\
    $\mathrm{N}_2$ $150\Td$  & 1.408 & 1.307 & 1.441 & 1.465 & 1.701 \\
    \midrule
    \multicolumn{6}{@{}l}{$0.25\%$ absolute ionization-count bias target} \\
    $\mathrm{N}_2$ $80\Td$   & 2.443 (0.125) & 2.472 (0.125) & 1.412 (0.40) & 1.614 (0.30) & 1.675 (0.40) \\
    $\mathrm{N}_2$ $150\Td$  & 2.270 (0.15)  & 1.962 (0.20)  & 1.441 (0.40) & 1.465 (0.40) & 1.701 (0.40) \\
    \bottomrule
  \end{tabular}
  \par\smallskip
  \parbox{0.96\linewidth}{\footnotesize In a separate five-repeat batch with the same particle count and physical duration, asynchronous \scheme{event} took $0.489\,\mathrm{s}$ at both nitrogen fields (medians rounded to milliseconds).}
\end{table}

Over time $T$, each schedule in Table~\ref{tab:gpu_timing} averages $\Lambda T$ tests per trajectory. V\&S averages $\Lambda T\beta(\chi)$, nearly as many at small $\chi$. Larger steps therefore save time mainly by reducing scheduling and loop overhead. At $\chi_0=0.40$, \scheme{end3} costs $9$--$10\%$ more than \scheme{end2} and differs from \scheme{midP} and \scheme{dyson3} by less than $2.5\%$.

To control transport and excitation errors, we cap $\chi_0$ at 0.40 and select the largest tested step that meets the ionization tolerance. In nitrogen at $80\Td$ and a $0.25\%$ tolerance, \scheme{midP} requires $0.40/0.125=3.2$ times as many steps as \scheme{end3}. Switching from \scheme{midP} to \scheme{end3} reduces the measured kernel time from $2.443$ to $1.412\,\mathrm{s}$, a $1.73\times$ speedup. At $150\Td$ and a $1\%$ tolerance, however, \scheme{end2} runs slightly faster than \scheme{end3} despite its smaller step ($\chi_0=0.375$ versus $0.40$) (Supplementary Table~\ref{tab:end3_timing}).

\paragraph{Exact Poisson baseline.}
The speedup of \scheme{end3} over synchronized \scheme{event} is only $1.18$--$1.19\times$ at $\chi_0=0.40$. In a prescribed uniform field, \scheme{event} samples collision times exactly at any synchronization interval, whereas \scheme{end3} retains a finite-step bias and requires $\Lambda h\le1$.

Without step synchronization, \scheme{event} advances directly between candidates. It outperforms \scheme{end3} by factors of 2.89 and 2.94 in nitrogen at 80 and $150\Td$, respectively. We favor this asynchronous algorithm for uniform-field swarms. In PIC--MCC the choice depends on the field update interval and the cost of segmenting trajectories.

\FloatBarrier
\section{Implications for Self-Consistent PIC--MCC}
\label{sec:pic_compat}

\subsection{When do larger collision steps save field solves?}

Let $h_{\rm PIC}$ denote the tightest common limit from field integration and particle transport. With $\chi_{\rm PIC}=\Lambda_0 h_{\rm PIC}$, the ratio of step counts in a synchronized update is
\begin{equation}
  S_{\rm PIC,step}(b)\simeq
  \frac{\min(\chi_{\max}^{\rm end3},\chi_{\rm PIC})}
       {\min(\chi_{\max}^{b},\chi_{\rm PIC})}.
  \label{eq:pic_gain}
\end{equation}
With one solve per step, this is also the ratio of field solves. It equals unity when the common limit binds for both schedules.

\begin{figure}[!htbp]
  \centering
  \includegraphics[width=\linewidth]{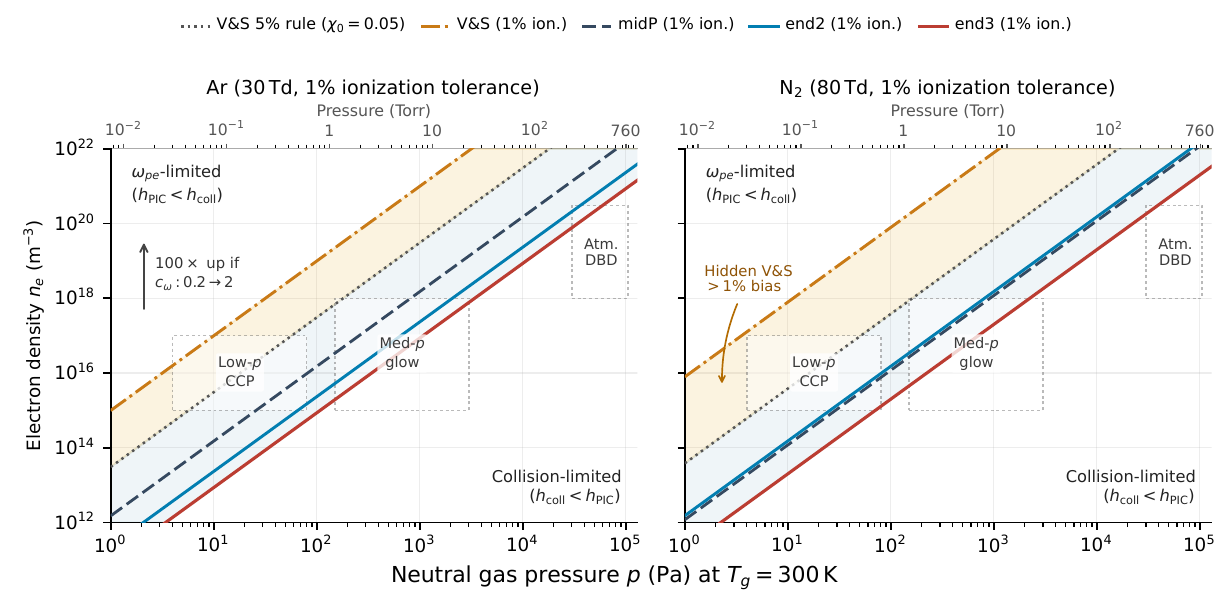}
  \caption{Timestep limits at neutral pressure $p$ and electron density $n_e$ for $T_g=300\,\mathrm{K}$ and $c_\omega=0.2$ (Eq.~\eqref{eq:pic_regime_boundary}). Each curve uses the V\&S guideline $\chi_0=0.05$ or a $1\%$ ionization threshold from Table~\ref{tab:step_gain}. Collisions set the step below each curve and plasma oscillations above it. Boxes indicate illustrative discharge regimes. The arrow shows the shift by $(c_\omega/0.2)^2$ for implicit PIC.}
  \label{fig:regime_map}
\end{figure}

\paragraph{Collision-limited timesteps.} We compare the explicit plasma-frequency limit $h_{\mathrm{PIC}}=c_\omega/\omega_{pe}$ (taking the conventional threshold $c_\omega=0.2$~\cite{vass2022}) with the homogeneous-field collision-limited step $h_{\mathrm{coll}}=\chi_{\max}/[n_g(\Lambda_0/n_g)]$ for an ideal gas $n_g=p/(k_{\mathrm B}T_g)$. Equating the two determines the crossover electron density
\begin{equation}
  n_e^*(p)
  = \frac{\varepsilon_0 m_e}{e^2}
    \left(\frac{c_\omega\,(\Lambda_0/n_g)}{\chi_{\max}}\right)^2
    \left(\frac{p}{k_{\mathrm B}T_g}\right)^2,
  \label{eq:pic_regime_boundary}
\end{equation}
below which collisions set the step (Figure~\ref{fig:regime_map}). A larger admissible collision step moves this boundary to lower densities.

Since $n_e^*\propto\chi_{\max}^{-2}$, replacing the V\&S $5\%$ guideline with the computed $1\%$ ionization limit raises $n_e^*$ by factors of 32 in argon at $30\Td$ and 206 in nitrogen at $80\Td$. At that tolerance, switching from V\&S to \scheme{end3} lowers $n_e^*$ by roughly four orders of magnitude. Consistent with the spectral criterion, switching from \scheme{midP} to \scheme{end2} shrinks the collision-limited region in argon and expands it slightly in nitrogen at $80\Td$.

In coupled PIC--MCC, gyromotion or cell crossing can set the timestep~\cite{vass2022}, and a second-order kick--drift--kick (KDK) or Boris push can limit growth-rate accuracy to second order even with \scheme{end3}. Appendices~\ref{app:magnetized} and~\ref{app:periodic} treat magnetized motion and prescribed periodic forcing.

\subsection{When does a single push save work?}

Vay et al.~\cite{vay2025} studied how centering Coulomb collisions in an explicit PIC step affects energy conservation. For electron--neutral collisions in a spatially varying gas, both endpoints of a step must share a valid majorant. A dense region can raise the global bound enough to force shorter steps for \scheme{end2} and \scheme{end3}. When $\Lambda h>1$, \scheme{midP} can still replace the V\&S test at the staggered leapfrog velocity, subject to splitting accuracy.

A local bound for an energy bin could reduce null tests if it covers all energies reachable during the field push and successive tests. Appendix~\ref{app:operators} shows how a bound based only on the incident state shifts the pure-collision equilibrium in V\&S.

In a synchronized electrostatic KDK update~\cite{sun2016}, the end tests of one step and the start tests of the next can share a pass at $t^n$. Both half kicks can reuse the interpolated field when ionization creates an electron and ion at the same position with equal weights and identical deposition shapes, so their deposited charges cancel node by node. With species subcycling, reuse requires the same field at both kicks. Charge-conserving current deposition must still account for each particle's trajectory from its creation time~\cite{roucka2011,palacky2025,esirkepov2001}.

\begin{samepage}
In a constant uniform electric field with $\bm{B}=0$, displacement divided by $h$ gives the exact orbit average $\bm{v}^{n,+}+h\bm{a}_E/2$, where $\bm{v}^{n,+}$ is the velocity after the start tests. Displacement-based currents therefore sample $\bar W_{\mathrm{F},h}$ (Appendix~\ref{app:end3}).
\end{samepage}

To compare \scheme{end3} with within-step exact Poisson sampling, we assume that field and orbit accuracy allow a common step $\chi_p=\chi_{\rm PIC}$ for the latter. The corresponding step for \scheme{end3} is $\chi_e=\min(\chi_{\max}^{\rm end3},\chi_{\rm PIC})$.

Let $c_{\rm step}$ be the per-particle cost of one step including one push and the amortized field solve, and $c_{\rm test}$ the cost of one candidate test. Each extra segment costs $c_{\rm seg}$ in repeated interpolation, orbit integration and deposition. Let $\phi$ be the fraction of candidates requiring an extra segment. If we split the trajectory at every candidate, $\phi=1$. Merging segments across null events can reduce $\phi$.

\begin{figure}[!htbp]
  \centering
  \includegraphics[width=0.94\linewidth]{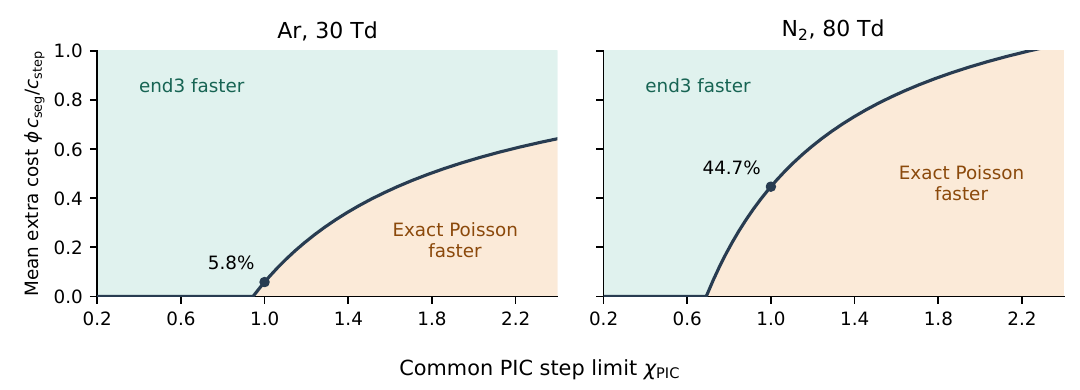}
  \caption{Cost crossover at $1\%$ ionization tolerance (Table~\ref{tab:step_gain}). Curves give the break-even mean extra cost per candidate in units of $c_{\rm step}$ (Eq.~\eqref{eq:break_even}). Dots mark $\chi_{\rm PIC}=1$.}
  \label{fig:break_even}
\end{figure}

At constant $\Lambda_0$, both methods average $\Lambda_0 T$ tests per trajectory over time $T$. Neglecting differences in scheduling overhead, the expected work is
\begin{equation}
  \frac{W_e}{\Lambda_0 T}=\frac{c_{\rm step}}{\chi_e}+c_{\rm test},\qquad
  \frac{W_p}{\Lambda_0 T}=\frac{c_{\rm step}}{\chi_p}+c_{\rm test}+\phi c_{\rm seg}.
\end{equation}
The common test cost cancels, so \scheme{end3} costs less when
\begin{equation}
  \phi\,\frac{c_{\rm seg}}{c_{\rm step}} > \frac{1}{\chi_e}-\frac{1}{\chi_p}.
  \label{eq:break_even}
\end{equation}
Writing $c_{\rm seg}=c_{\rm grid}+c_{\rm push}$ separates repeated interpolation and deposition from extra orbit integration. For $\phi>0$, the threshold for grid work is
\begin{equation}
  \frac{c_{\rm grid}}{c_{\rm step}}>
  \frac{1}{\phi}\left(\frac{1}{\chi_e}-\frac{1}{\chi_p}\right)
  -\frac{c_{\rm push}}{c_{\rm step}}.
\end{equation}
At equal steps any positive segment overhead favors \scheme{end3}. Above its accuracy limit, exact Poisson sampling saves field solves. For $\chi_{\rm PIC}=\phi=1$ and negligible $c_{\rm push}$, \scheme{end3} saves work when $c_{\rm grid}/c_{\rm step}$ exceeds $5.8\%$ in argon or $44.7\%$ in nitrogen (Figure~\ref{fig:break_even}). Measuring this fraction requires a coupled calculation.

The helium discharge benchmarks of Turner et al.~\cite{turner2013} offer a test of this prediction in self-consistent PIC--MCC.

\FloatBarrier

\section{Conclusions}
\label{sec:conclusions}

At $\Lambda h=0.05$, only $0.12\%$ of Poisson steps contain multiple candidates, yet V\&S discards $2.46\%$ of all candidates. Reduced drag populates the ionizing tail, while excess relaxation partly offsets the resulting increase in ionization. Correcting the mean count alone removes the heating term and reverses the bias. Because varying the majorant reveals only the heating contribution at leading order, a majorant scan can miss a substantial part of the error. Convergence studies of reaction yields should therefore monitor count rates directly.

We have formulated and tested three schedules that recover the majorant invariance of continuous-time null collisions while retaining one field push per interior step. Our midpoint Poisson schedule (\scheme{midP}) eliminates collision truncation for any $\Lambda h$ by modifying only the candidate count law at the leapfrog midpoint. For $\Lambda h\le1$, the endpoint schedules also bound the number of candidate tests, and jointly sampling the test counts at the two endpoints controls how collision and splitting errors combine in the swarm growth rate.

With two tests, rapid momentum relaxation relative to energy relaxation favors cancellation between collision and splitting errors, and the growth-mode projection accurately predicts the observed reversal between \scheme{end2} and \scheme{midP} in nitrogen. With three tests, \scheme{end3} makes the leading defect a commutator whose projection vanishes for every simple growth mode. The growth rate therefore converges at third order even though the distribution converges at second order. Ionization counts also show nearly third-order convergence over the measured range, although a small quadratic term persists in growing swarms.

At a $1\%$ tolerance on ionization-count bias, switching from \scheme{midP} to \scheme{end3} increases the timestep limit by a factor of 4.19 in argon at $30\Td$ and 2.43 in nitrogen at $80\Td$. In prescribed nitrogen swarms, asynchronous exact Poisson sampling was faster; in synchronized PIC--MCC, however, the benefit of avoiding segmented pushes depends on the cost of repeated interpolation and deposition as well as on the step allowed by the field solver.

The growth rate depends on the principal eigenvalue, whereas drift also depends on the eigenfunction and the sampling time. We can therefore place collision tests to cancel the leading growth-rate error and average the velocity along each orbit to reduce drift bias on the same trajectories.

An open question is how far the admissible range of $\Lambda h$ can be extended by raising the maximum number of candidate tests per step while retaining majorant invariance, one field push per interior step, and third-order accuracy in the growth rate. The associated moment constraints may also provide a framework for optimizing higher-order error coefficients.

\section*{Funding}

This work was supported by the National Key R\&D Program of China (No.~2025YFE03090000).

\section*{Declaration of competing interest}

The authors declare that they have no known competing financial interests or personal relationships that could have influenced the work reported in this article.

\section*{Data and Code Availability}

The authors will release the C++/Kokkos solvers, Python analysis scripts, benchmark results, and reproduction instructions in a public archive upon journal publication. The package identifies the versions and checksums of the IST-Lisbon cross sections used in this study~\cite{alves2014,loki_gm}, provides links to the source files, and includes the nitrogen preprocessing script. During peer review, the authors will provide the package to editors and reviewers upon request.

\FloatBarrier
\appendix
\counterwithin{equation}{section}
\counterwithin{table}{section}

\section{Additional operator identities}
\label{app:operators}

\subsection{Pure-collision bounds and local majorants}

For number-conserving collisions, Eqs.~\eqref{eq:vs_prop}--\eqref{eq:exact_prop} yield the operator total-variation bound
\begin{equation}
  \begin{aligned}
    \norm{K_\Lambda(h) - U_L(h)}_{1\to 1} &\le 2\bigl[1 - (1+\chi)\e^{-\chi}\bigr],\\
    \norm{K_\Lambda(h)^n - U_L(h)^n}_{1\to 1} &\le \min\bigl\{2,\, 2n[1 - (1+\chi)\e^{-\chi}]\bigr\},
  \end{aligned}
  \label{eq:tv_bound}
\end{equation}
which scales as $\Ocal(T \Lambda^2 h)$ at fixed $T = nh$ without assuming spectral normality or reversibility.

On a real eigenmode $L\hat{f}=-\gamma\hat{f}$, set $\tilde{\gamma}=\gamma/\Lambda$. The V\&S multiplier $\kappa=1-\tilde{\gamma}(1-\e^{-\chi})$ exceeds $\e^{-\tilde{\gamma}\chi}$ for $0<\tilde{\gamma}<1$ and equals it for $\tilde{\gamma}\in\{0,1\}$. For $\tilde{\gamma}>1$, the signed multiplier falls below $\e^{-\tilde{\gamma}\chi}$ and turns negative once $\chi>\ln[\tilde{\gamma}/(\tilde{\gamma}-1)]$. For example, two-state backscattering has $\gamma=2\nu$ and $\kappa=2\e^{-\chi}-1$ at $\Lambda=\nu$.

Under a global constant majorant $\Lambda$, any simple zero eigenmode of $L$ is preserved by $K_\Lambda(h)$ because $K_\Lambda f = f \iff Lf = 0$. Under state-dependent selection, however, each particle uses a local majorant $\Lambda(v') \ge \nu(v')$ (including direct per-particle collision probability $1 - \e^{-\nu(v')h}$, where $\Lambda(v') = \nu(v')$) with at most one candidate per step. The forward operator becomes
\begin{equation}
  K_{\mathcal{D}} = I + h L \mathcal{D}, \qquad (\mathcal{D}f)(\bm{v}') = \beta\bigl(h\Lambda(v')\bigr) f(\bm{v}').
  \label{eq:local_bound}
\end{equation}
Because $\mathcal{D}$ acts on the incident state to the right of $L$, a unique pure-collision equilibrium $f_{\mathrm{eq}}$ ($Lf_{\mathrm{eq}} = 0$) is distorted to
\begin{equation}
  f_{\mathrm{eq},\mathcal{D}} = \frac{\mathcal{D}^{-1}f_{\mathrm{eq}}}{\one^{\mathsf{T}} \mathcal{D}^{-1}f_{\mathrm{eq}}}.
  \label{eq:local_stationary}
\end{equation}
State-dependent selection therefore shifts the equilibrium distribution. If $L$ is reversible with respect to $f_{\mathrm{eq}}$, then $K_{\mathcal{D}}$ is reversible with respect to $f_{\mathrm{eq},\mathcal{D}}$: for $\bm{v}\ne\bm{v}'$, the stationary flux $K_{\mathcal{D}}(\bm{v},\bm{v}')f_{\mathrm{eq},\mathcal{D}}(\bm{v}')$ equals $hL(\bm{v},\bm{v}')f_{\mathrm{eq}}(\bm{v}')/(\one^{\mathsf{T}}\mathcal{D}^{-1}f_{\mathrm{eq}})$ and remains symmetric under exchange of $\bm{v}$ and $\bm{v}'$. The global-majorant scaling laws correspond to scalar $\mathcal{D}$.

\subsection{Coupled event representation and readout phase}

For the symmetric V\&S step, the full coefficient of $h^2$ in $G_{\Lambda,h}=G+hB_\Lambda+h^2C_\Lambda+\Ocal(h^3)$ is
\begin{equation}
  C_\Lambda=C_S+\frac{\Lambda^2}{6}L+\frac{\Lambda}{2}L^2+\frac13 L^3,
  \label{eq:C_mu}
\end{equation}
with $C_S$ given by Eq.~\eqref{eq:C_S}.

Conditioning the exact coupled flow $U_G(h)$ on the Poisson candidate times gives~\cite{longo2002}
\begin{equation}
  U_G(h) = \e^{-\Lambda h}\sum_{n=0}^{\infty} \Lambda^n
  \int_{0 < t_1 < \cdots < t_n < h}
  \e^{(h-t_n)A} P_\Lambda \e^{(t_n - t_{n-1})A} \cdots P_\Lambda \e^{t_1 A}\,\dd t_1 \cdots \dd t_n.
  \label{eq:coupled_dyson}
\end{equation}

First-order Lie splittings $K_\Lambda F = F_{h/2}^{-1} S_\Lambda F_{h/2}$ and $F K_\Lambda = F_{h/2} S_\Lambda F_{h/2}^{-1}$ are similar to $S_\Lambda$ and therefore share identical spectra. They merely add $\pm\tfrac{1}{2}\comm{L}{A}$ to $B_\Lambda$. Because those phase-shift terms are independent of $\Lambda$, they cancel in majorant differences taken at a common readout phase.

Over a fixed physical time $T = nh$, Duhamel's formula applied to Eq.~\eqref{eq:mod_gen} gives the transient bias for any initial distribution $f_{\mathrm{init}}$ and readout functional $w^{\mathsf{T}} f$:
\begin{align}
  w^{\mathsf{T}}(S_\Lambda^n - \e^{TG})f_{\mathrm{init}}
  &= h \int_0^T w^{\mathsf{T}} \e^{(T-t)G} B_\Lambda \e^{tG} f_{\mathrm{init}}\,\dd t + \Ocal(h^2),
  \label{eq:transient} \\
  w^{\mathsf{T}}(S_{\Lambda_2}^n - S_{\Lambda_1}^n)f_{\mathrm{init}}
  &= -\frac{h(\Lambda_2 - \Lambda_1)}{2}\int_0^T w^{\mathsf{T}} \e^{(T-t)G} L \e^{tG} f_{\mathrm{init}}\,\dd t + \Ocal(h^2) \nonumber \\
  &= \frac{h(\Lambda_2 - \Lambda_1)}{2}(\xi\partial_\xi - T\partial_T)\,w^{\mathsf{T}}\e^{TG}f_{\mathrm{init}} + \Ocal(h^2),
  \label{eq:transient_delta}
\end{align}
where the last equality uses $-L = \xi\partial_\xi G - G$.

To compare deterministic eigenvalues directly with particle event counts without definition mismatch, place the collision substep at time $t=h\theta$, where $\theta\in[0,1]$ is the elapsed fraction of the step. The resulting propagator is $S_\theta = F_{(1-\theta)h} K_\Lambda(h) F_{\theta h}$. In a uniform constant field, all $S_\theta$ are similar and share the same $\kappa_{\Lambda,h}$ and $\lambda_{\Lambda,h}$. When field advection conserves particle number and ionization is the sole number-changing reaction (adding $+1$ electron per event), the total electron population jumps from $1$ before collision to $\kappa_{\Lambda,h}$ after collision. Dividing the ionization count by the exposure gives
\begin{equation}
  R_{\mathrm{ion},h}^{\mathrm{count}}(\theta) = \frac{\kappa_{\Lambda,h} - 1}{h[\theta + (1-\theta)\kappa_{\Lambda,h}]}
  = \lambda_{\Lambda,h} + (\theta - \tfrac{1}{2})h\lambda_{\Lambda,h}^2
  + \bigl[(\theta - \tfrac{1}{2})^2 - \tfrac{1}{12}\bigr]h^2\lambda_{\Lambda,h}^3 + \Ocal(h^3).
  \label{eq:exposure_theta}
\end{equation}

\section{Steady-rate expansions and the two-state example}
\label{app:response}

For the normalized, number-conserving steady state, the adjoint solution
$G^{\mathsf{T}}\phi=w-O\one$ with $\phi^{\mathsf{T}}f_*=0$ gives
$w^{\mathsf{T}}\eta_\Lambda=-\phi^{\mathsf{T}}B_\Lambda f_*$.
Differentiating the finite-step fixed-point equation at fixed $h$ also yields
$(I-S_\Lambda)\partial_\Lambda f_{\Lambda,h}=(\partial_\Lambda b_\Lambda(h)) F_{h/2} L F_{h/2} f_{\Lambda,h}$, where
$\partial_\Lambda b_\Lambda(h)=[(1+\Lambda h)\e^{-\Lambda h}-1]/\Lambda^2$.
Expanding the count factor $\beta$ and the half-step field push $F_{h/2}$ in Eq.~\eqref{eq:rate_defs} gives
\begin{align}
  R_{i,\Lambda,h}^{\mathrm{dist}}-R_i &=
    h\,r_i^{\mathsf T}\eta_\Lambda+\Ocal(h^2),\\
  R_{i,\Lambda,h}^{\mathrm{count}}-R_i &=
    h\left(r_i^{\mathsf T}\eta_\Lambda+\tfrac12r_i^{\mathsf T}Af_*-\tfrac{\Lambda}{2}R_i\right)+\Ocal(h^2).
  \label{eq:rate_abs}
\end{align}

A two-state driven benchmark provides a closed-form verification of this sign reversal at arbitrary $h > 0$. We represent low- and high-energy states $0$ and $1$ by a field pumping rate $a > 0$ ($0 \to 1$) and a countable loss rate $\nu > 0$ ($1 \to 0$):
\begin{equation}
  A = \begin{pmatrix} -a & 0 \\ a & 0 \end{pmatrix},
  \qquad
  L = \begin{pmatrix} 0 & \nu \\ 0 & -\nu \end{pmatrix},
  \qquad \Lambda \ge \nu.
  \label{eq:twostate_mats}
\end{equation}
The continuous steady probability of state $1$ is $u_* = a/(a+\nu)$ and $R = \nu u_*$. Let $p_a = \e^{-ah/2}$ be the probability of remaining in state $0$ during a half field push, and $q = h\beta(\Lambda h)\nu$ the probability of a loss from state $1$ during the collision substep. The exact discrete state-$1$ probability and count rate of $S_\Lambda$ are
\begin{equation}
  u_{\Lambda,h} = \frac{(1-p_a)[1+p_a(1-q)]}{1 - p_a^2(1-q)},
  \qquad
  R_{\Lambda,h}^{\mathrm{count}} = \frac{q}{h}\frac{1-p_a^2}{1 - p_a^2(1-q)}.
  \label{eq:twostate_sol}
\end{equation}
Because $q$ decreases strictly with $\Lambda$, $u_{\Lambda,h}$ and $R_{\Lambda,h}^{\mathrm{dist}} = \nu u_{\Lambda,h}$ strictly increase with $\Lambda$, whereas $R_{\Lambda,h}^{\mathrm{count}}$ strictly decreases for every $h > 0$. With $a \propto \xi$, the slope is $s = \nu/(a+\nu) \in (0,1)$. For $a=2$, $\nu=3$, $\Lambda_1=3$, and $\Lambda_2=6$, Eq.~\eqref{eq:rate_pair} predicts $(\Delta_\Lambda u_h, \Delta_\Lambda R_h^{\mathrm{dist}}, \Delta_\Lambda R_h^{\mathrm{count}})/h \to (0.36, 1.08, -0.72)$. Direct evaluation of Eq.~\eqref{eq:twostate_sol} at $h = 10^{-4}$ gives $(0.360032, 1.080097, -0.720065)$.

\section{Proof of Proposition~\ref{prop:end2_structure}, stability, and magnetized scope of \scheme{end2}}
\label{app:stability}

\subsection{Proof of Proposition~\ref{prop:end2_structure}}
\label{app:end2_proof}

\begin{proof}[Proof of Proposition~\ref{prop:end2_structure}]
For part~(a), introduce the midpoint $\bar{\theta}=(\theta_1+\theta_2)/2$ and spacing $\delta=\theta_2-\theta_1\ge 0$. Reflection symmetry gives $\E[\bar{\theta}]=1/2$ and
\begin{equation}
  \sigma_\theta^2 = \Var_Q(\theta)
  = \frac{1}{2}\E\!\left[\left(\bar{\theta}-\tfrac12-\tfrac{\delta}{2}\right)^2
  + \left(\bar{\theta}-\tfrac12+\tfrac{\delta}{2}\right)^2\right]
  = \Var(\bar{\theta}) + \frac{1}{4}\E[\delta^2] \ge \frac{d^2}{4}.
  \label{eq:var_spacing_bound}
\end{equation}
On the eigenmode in Eq.~\eqref{eq:eigenpair}, the identity $\psi^{\mathsf T}\comm{G}{\comm{A}{L}}f_*=0$ implies
\begin{equation*}
  \psi^{\mathsf T}\comm{A}{\comm{A}{L}}f_* = -\psi^{\mathsf T}\comm{L}{\comm{A}{L}}f_* = 24\,\psi^{\mathsf T}C_Sf_*.
\end{equation*}
Substituting this relation into Eq.~\eqref{eq:unified_C} and applying Eq.~\eqref{eq:var_spacing_bound} yields Eq.~\eqref{eq:end2_extremal}. Equality holds if and only if both variances vanish and $d=1$, which means $(\theta_1,\theta_2)=(0,1)$ almost surely. Expanding $C_L - 2C_S$ with the left and right eigenmode relations then gives Eq.~\eqref{eq:end2_proj}.

For part~(b), direct multiplication of the block forms in Eq.~\eqref{eq:twoterm_blocks} gives
\begin{equation*}
  FL = \begin{pmatrix} 0 & 0 \\ 0 & L_1 \end{pmatrix},
  \qquad
  LF = \begin{pmatrix} 0 & 0 \\ h L_1 A_{10} & L_1 \end{pmatrix},
  \qquad
  LFL = \begin{pmatrix} 0 & 0 \\ 0 & L_1^2 \end{pmatrix}.
\end{equation*}
Substituting these products into Eq.~\eqref{eq:S_end2} immediately yields Eq.~\eqref{eq:end2_twoterm}. In steady state, averaging over the start test, which occurs with probability $\chi/2$, gives $\E[f_1(0^+)]=(I + \tfrac{h}{2}L_1)f_{1,*}=f_{1,*}-\tfrac{h}{2}A_{10}f_0$. The exact field push then gives
\[
  \E[f_1(t)] = f_{1,*}+(t-\tfrac{h}{2})A_{10}f_0, \qquad 0<t<h.
\]
The linear offset integrates to zero over $[0,h]$, so the time average is exactly $f_{1,*}$.
\end{proof}

\subsection{Stability of bounded-candidate mixtures}
\label{app:mixture_stability}

For the momentum balance in Proposition~\ref{prop:end2_structure}(b), a sufficient condition for invertibility of $I+hL_1/2$ is $h\norm{L_1}_{1\to 1}<2$. In a fixed-speed scattering model with $L_1=-\nu_m(v)I$ at each speed, the momentum-transfer frequency is $\nu_m(v)=\sum_i\nu_i(v)(1-\langle\mu\rangle_i)$, where $\langle\mu\rangle_i$ is the mean scattering cosine of channel $i$. If all these means are nonnegative, as in isotropic or forward-peaked scattering, then $h\nu_m(v)\le \chi \le 1$, so the factor is invertible and the pure-collision decay multiplier stays strictly in $[\tfrac12,1)$ over the entire admissible range $\chi\in(0,1]$. For pure backscatter at constant collision frequency $\nu=\Lambda$, however, $\nu_m=2\Lambda$, so the factor is singular at $\Lambda h=1$ and the discrete fixed point is no longer unique.

For number-conserving jump processes, every convex combination of Markov path operators has induced $1$-norm unity and spectrum inside the closed unit disk. For a real decay mode $L\hat{f}=-\gamma\hat{f}$, write $u=h\gamma$. The $m=2$ pure-collision multiplier $1-u+u^2/2=\tfrac12[1+(1-u)^2]$ exceeds $\e^{-u}$ for $u>0$. It returns to $+1$ at $u=2$, which is attained at $\chi=1$ for exact two-state reversal with $\gamma=2\Lambda$. The resulting loss of damping limits the usefulness of large steps in this regime. The $m=3$ multiplier $1-u+u^2/2-u^3/6$ decreases monotonically from $1$ to $-1/3$ on $[0,2]$. For ionizing processes where each event creates at most two electrons ($\norm{P_\Lambda}_{1\to 1}\le2$) under number-conserving advection, the propagator norm satisfies $\norm{S}_{1\to 1}\le\E[2^N]=\sum_{k=0}^m \chi^k/k!$.

\subsection{Magnetized crossed-field two-term scope}
\label{app:magnetized}

To delineate the scope of Proposition~\ref{prop:end2_structure}(b) in a uniform crossed $\bm{E}\times\bm{B}$ field, consider the frozen-isotropic magnetized two-term momentum equation
\begin{equation}
  \partial_t \bm{f}_1 = (L_1 + \Omega) \bm{f}_1 + \bm{g}_E,
  \qquad
  \bm{f}_{1,*} = -(L_1 + \Omega)^{-1} \bm{g}_E,
  \label{eq:mag_twoterm}
\end{equation}
Here $\bm{f}_1$ is the vector first harmonic and $\bm{g}_E=A_{10}f_0$ is its electric drive. The skew-symmetric operator $\Omega$ acts by $\Omega \bm{f}_1 = \bm{\omega}_c \times \bm{f}_1$, where $\bm{\omega}_c=-q_e\bm{B}/m_e=e\bm{B}/m_e$ points along $\bm{B}$ and $\omega_c=|\bm{\omega}_c|$. We assume that $L_1 + \Omega$ is invertible. Over step $h$, the exact collisionless Lorentz map is $\bm{f}_1 \mapsto \mathcal{R}_\Omega \bm{f}_1 + \mathcal{J}_\Omega\bm{g}_E$, with $\mathcal{R}_\Omega = \e^{h\Omega}$ and $\mathcal{J}_\Omega = \int_0^h \e^{s\Omega}\,\dd s$. Writing the block operators as
\begin{equation*}
  F = \begin{pmatrix} I & 0 \\ \mathcal{J}_\Omega A_{10} & \mathcal{R}_\Omega \end{pmatrix},
  \qquad
  L = \begin{pmatrix} 0 & 0 \\ 0 & L_1 \end{pmatrix},
\end{equation*}
and substituting them into Eq.~\eqref{eq:S_end2} preserves algebraic majorant invariance on $\Lambda h \le 1$. This yields the step-boundary recurrence $\bm{f}_{1,n+1} = \mathcal{M}_{\mathrm{end2}} \bm{f}_{1,n} + (I + \tfrac{h}{2}L_1) \mathcal{J}_\Omega\bm{g}_E$, where
\begin{equation}
  \mathcal{M}_{\mathrm{end2}} = \mathcal{R}_\Omega + \frac{h}{2}(\mathcal{R}_\Omega L_1 + L_1 \mathcal{R}_\Omega) + \frac{h^2}{2} L_1 \mathcal{R}_\Omega L_1.
  \label{eq:mag_map}
\end{equation}
Using $\mathcal{R}_\Omega \bm{f}_{1,*} + \mathcal{J}_\Omega\bm{g}_E - \bm{f}_{1,*} = \mathcal{J}_\Omega(\Omega \bm{f}_{1,*} + \bm{g}_E) = -\mathcal{J}_\Omega L_1 \bm{f}_{1,*}$, the one-step residual at the continuous fixed point is
\begin{align}
  \bm{r}_h &:= \mathcal{M}_{\mathrm{end2}} \bm{f}_{1,*} + \left(I + \frac{h}{2}L_1\right)\mathcal{J}_\Omega\bm{g}_E - \bm{f}_{1,*} \nonumber \\
      &= \left[\frac{h}{2}(I + \mathcal{R}_\Omega) - \mathcal{J}_\Omega + \frac{h}{2}L_1(h \mathcal{R}_\Omega - \mathcal{J}_\Omega)\right] L_1 \bm{f}_{1,*}
       = h^3\!\left(\frac{1}{12}\Omega^2 + \frac{1}{4}L_1\Omega\right)L_1 \bm{f}_{1,*} + \Ocal(h^4).
  \label{eq:mag_residual}
\end{align}
Because $I - \mathcal{M}_{\mathrm{end2}} = -h(L_1 + \Omega) + \Ocal(h^2)$, the discrete step-boundary steady state $\bm{f}_{1,h}$ obeys
\begin{equation*}
  \bm{f}_{1,h} - \bm{f}_{1,*} = -h^2(L_1+\Omega)^{-1}\!\left(\frac{1}{12}\Omega^2 + \frac{1}{4}L_1\Omega\right)L_1 \bm{f}_{1,*} + \Ocal(h^3).
\end{equation*}
Hence the error reverts to $\Ocal(h^2)$ whenever $\Omega L_1 \bm{f}_{1,*} \ne 0$, even if $L_1$ and $\Omega$ commute. By contrast, the unmagnetized limit ($\Omega = 0$) and any field-aligned subspace decoupled from gyromotion satisfy $\bm{r}_h = 0$ identically and retain Proposition~\ref{prop:end2_structure}(b).

For isotropic constant damping $L_1 = -\nu I$ with $\nu > 0$, we represent the component of $\bm{f}_1$ perpendicular to $\bm{B}$ by the complex scalar $f_{1,\perp} = f_{1,\mathrm{P}} + \mathrm{i} f_{1,\mathrm{H}}$. The electron Pedersen direction is $\hat{\bm{e}}_{\mathrm{P}}=-\bm{E}_\perp/|\bm{E}_\perp|$, where $\bm{E}_\perp$ is the electric field perpendicular to $\bm{B}$. The Hall direction is $\hat{\bm{B}}\times\hat{\bm{e}}_{\mathrm{P}}$. In this basis $\Omega f_{1,\perp} = \mathrm{i}\omega_c f_{1,\perp}$, and the scalar electric drive in the plane is $g_{\mathrm{P}}=\hat{\bm{e}}_{\mathrm{P}}\cdot\bm{g}_E$. The continuous steady state is $f_{1,\perp,*} = g_{\mathrm{P}}/(\nu - \mathrm{i}\omega_c)$, while the exact finite-step solution is
\begin{equation}
  f_{1,\perp,h} = \frac{(1 - \tfrac{1}{2}\nu h)\,g_{\mathrm{P}}}{1 - \bigl(1 - \nu h + \tfrac{1}{2}(\nu h)^2\bigr)\e^{\mathrm{i}\omega_c h}}\,
  \frac{\e^{\mathrm{i}\omega_c h} - 1}{\mathrm{i}\omega_c}.
  \label{eq:mag_closed}
\end{equation}
When the step spans a positive integer number of gyroperiods, $\omega_c h = 2\pi k$ ($k=1,2,\ldots$), the transverse electric impulse vanishes, which forces $f_{1,\perp,h} = 0$ even for a nonzero steady response $f_{1,\perp,*}$. For $g_{\mathrm{P}}\ne0$, expanding Eq.~\eqref{eq:mag_closed} in $\nu h$ at fixed Hall parameter $\beta_{\mathrm H} := \omega_c/\nu > 0$ gives the leading relative component errors:
\begin{equation}
  \begin{aligned}
    \frac{f_{1,\mathrm{P},h} - f_{1,\mathrm{P},*}}{f_{1,\mathrm{P},*}}
    &= -\frac{\beta_{\mathrm H}^2(5 + \beta_{\mathrm H}^2)}{12(1 + \beta_{\mathrm H}^2)}(\nu h)^2 + \Ocal\bigl((\nu h)^3\bigr), \\[2pt]
    \frac{f_{1,\mathrm{H},h} - f_{1,\mathrm{H},*}}{f_{1,\mathrm{H},*}}
    &= \frac{3 - \beta_{\mathrm H}^2}{12(1 + \beta_{\mathrm H}^2)}(\nu h)^2 + \Ocal\bigl((\nu h)^3\bigr).
  \end{aligned}
  \label{eq:mag_asymp}
\end{equation}
In the strongly magnetized, gyro-resolved limit ($\beta_{\mathrm H} \gg 1$, $\omega_c h \ll 1$), the Pedersen bias approaches $-\tfrac{1}{12}(\omega_c h)^2$ and the Hall bias approaches $-\tfrac{1}{12}(\nu h)^2$. Direct mixture assembly confirms these expressions (Supplementary Table~\ref{tab:mag_end2}). Between $\nu h = 0.005$ and $0.0025$, the empirical convergence orders are $2.0001$ and $2.0057$. A noncommuting test with $L_1=\operatorname{diag}(-1,-2)$ and $\omega_c=3$ also reproduces Eq.~\eqref{eq:mag_residual} and the $\Ocal(h^2)$ steady bias vector. The formulas describe step-boundary observables under frozen $f_0$ and exact Lorentz flow.

\FloatBarrier
\section{Propagation order and bounded-candidate benchmarks}
\label{app:dyson3}

This appendix proves the global second-order barrier for two-candidate schedules and constructs the three-candidate random-time scheme \scheme{dyson3} introduced in Remark~\ref{rem:third_order}. The Supplementary Material gives swarm benchmarks and timings against within-step exact Poisson.

\subsection{Two-candidate order barrier}
\label{app:order_barrier}

Consider a four-state unidirectional Markov chain with $A=0$ and consecutive jump rates $\gamma_1,\gamma_2,\gamma_3>0$. The exact one-step transition probability from state $1$ to state $4$ is $h^3 \gamma_1 \gamma_2 \gamma_3 / 6 + \Ocal(h^4)$. By contrast, any convex mixture of at most two applications of $P_\Lambda$ gives identically zero for this three-jump transition. Any smooth, time-homogeneous one-step method with $N\le 2$ that matches all lower-order terms therefore carries a local defect $h^3 \mathcal{E}_3$ with $(\mathcal{E}_3)_{41} = -\gamma_1 \gamma_2 \gamma_3 / 6 \ne 0$. Over a fixed horizon $T = nh$, Duhamel's formula gives leading global error $h^2 \int_0^T \e^{(T-t)L} \mathcal{E}_3 \e^{tL}\,\dd t = h^2 (T \mathcal{E}_3 + \Ocal(T^2))$, which is nonzero for sufficiently small fixed $T>0$. General third-order accuracy in this class therefore requires at least $m=3$ candidates per step.

\subsection{Three-candidate random-time construction (\scheme{dyson3})}
\label{app:dyson3_proof}

Setting $m=3$ in Eq.~\eqref{eq:pgf} yields nonnegative candidate-count probabilities on $0\le \chi=\Lambda h\le 1$:
\begin{equation}
  (p_0, p_1, p_2, p_3) = \left(1 - \chi + \frac{\chi^2}{2} - \frac{\chi^3}{6},\; \chi - \chi^2 + \frac{\chi^3}{2},\; \frac{\chi^2 - \chi^3}{2},\; \frac{\chi^3}{6}\right),
  \label{eq:w_m3}
\end{equation}
satisfying $\E[\binom{N}{k}] = \chi^k/k!$ for $k=0,1,2,3$ and $\E[N]=\Var(N)=\chi$.

We retain the conditional time law of Longo~\cite[Eqs.~(21)--(22)]{longo2002} and replace the Poisson weights by the bounded moment-matched law. In \scheme{dyson3}, we draw $N\in\{0,1,2,3\}$ from Eq.~\eqref{eq:w_m3}, draw $N$ independent uniform times on $[0,h]$, and sort them as $0 = t_0 \le t_1 \le \cdots \le t_N \le t_{N+1} = h$. We then interleave candidate tests with exact segmented field flow $F_{t_j-t_{j-1}} = \e^{(t_j-t_{j-1})A}$, accumulating electron exposure $w_p(t_j-t_{j-1})$ on each segment using the current particle weight $w_p$.

\begin{proposition}[Third-order majorant-invariant propagation of \scheme{dyson3}]
\label{prop:dyson3}
Define the Dyson terms $D_0(t) = F_t$ and $D_j(t) = \int_0^t F_{t-s} L D_{j-1}(s)\,\dd s$. On $0\le \Lambda h \le 1$, the expected one-step propagator of \scheme{dyson3} is algebraically independent of $\Lambda$ and equals the truncated Dyson expansion
\begin{equation}
  \begin{aligned}
    S_{\mathrm{dyson3}}(h) &= D_0(h) + D_1(h) + D_2(h) + D_3(h),\\
    S_{\mathrm{dyson3}}(h) - \e^{hG} &= -\sum_{j\ge 4} D_j(h) = -\frac{h^4}{24} L^4 + \Ocal(h^5).
  \end{aligned}
  \label{eq:U_dyson3}
\end{equation}
For fixed finite-dimensional linear generators $A,L$ and exact segmented field flow, telescoping one-step defects at fixed $T=nh$ yields third-order global convergence with leading modified-generator coefficient $-\tfrac{1}{24} L^4$.
\end{proposition}
\begin{proof}
Expanding $P_\Lambda = I + L/\Lambda$ in each $N$-candidate branch generates $\binom{N}{k}$ ordered subsets of $k$ insertions of $L/\Lambda$ for $0\le k\le N$. Because the $N$ candidate times are order statistics of independent $\mathcal{U}(0,h)$ variates, selecting any $k$-element subset uniformly reproduces $k$ sorted independent uniform times on $[0,h]$, whose density on the simplex $0<t_1<\cdots<t_k<h$ is $k!/h^k$. Summing over $N\ge k$ multiplies the $k$-fold integral $D_k(h)$ by $(k!/h^k)\,\Lambda^{-k}\E[\binom{N}{k}] = (k!/h^k)\,(h^k/k!) = 1$ for $k=0,1,2,3$. This yields Eq.~\eqref{eq:U_dyson3} identically independent of $\Lambda$. Since $D_j(h) = \Ocal(h^j)$ and $D_4(h) = \tfrac{h^4}{24}L^4 + \Ocal(h^5)$, the local defect is $-\tfrac{h^4}{24}L^4 + \Ocal(h^5)$. Telescoping $S_{\mathrm{dyson3}}(h)^n - \e^{nhG}$ over $n=T/h$ steps gives $\Ocal(h^3)$ global error with modified-generator coefficient $-\tfrac{1}{24}L^4$.
\end{proof}

For exposure-normalized counting in \scheme{dyson3}, retaining the candidates inside $[0,t]$ corresponds to binomial thinning with probability $t/h$, which replaces $\chi$ by $\Lambda t$ in Eq.~\eqref{eq:pgf}. The mean population at intermediate time $t\in[0,h]$ on the normalized principal mode $f_h$ is therefore $\mathcal{N}(t)=\one^{\mathsf T}S_{\mathrm{dyson3}}(t)f_h$. If ionization is the only number-changing reaction, this gives
\begin{equation}
  R_{\mathrm{ion},h}^{\mathrm{count}} = \frac{\kappa_h - 1}{\int_0^h \one^{\mathsf T} S_{\mathrm{dyson3}}(t) f_h\,\dd t}
  = \lambda_h + \Ocal(h^4).
  \label{eq:exposure_dyson3}
\end{equation}
The corresponding single-channel expected count is $\int_0^h r_i^{\mathsf T} S_{\mathrm{dyson2}}(t) f_h\,\dd t$, where $S_{\mathrm{dyson2}}(t) = D_0(t) + D_1(t) + D_2(t)$ (differentiating the $m=3$ PGF shifts the pre-candidate state polynomial to degree $m-1=2$, consistent with $\partial_t S_{\mathrm{dyson3}} = A S_{\mathrm{dyson3}} + L S_{\mathrm{dyson2}}$). On the frozen-isotropic two-term momentum equation of Proposition~\ref{prop:end2_structure}(b), \scheme{dyson3} shifts $f_1$ by $I + \tfrac{1}{24}h^3 L_1^3 + \cdots$ (negative since $L_1 < 0$), rather than canceling the momentum error identically as \scheme{end2} does.

\subsection{Convergence and invariance in a three-state benchmark}
\label{sec:three_state}

We check convergence and majorant invariance on a conserving, noncommuting three-state system. The six schemes use direct candidate mixtures and block matrix exponentials for the uniform-time integrals. The system has generators
\begin{equation}
  A = \begin{pmatrix} -1.7 & 0 & 0.2 \\ 1.7 & -0.8 & 0 \\ 0 & 0.8 & -0.2 \end{pmatrix},
  \qquad
  L = \begin{pmatrix} -0.6 & 1.2 & 0.3 \\ 0.2 & -1.6 & 1.1 \\ 0.4 & 0.4 & -1.4 \end{pmatrix}.
  \label{eq:three_state_mats}
\end{equation}
\begin{table}[!htbp]
  \centering
  \caption{Order of the full propagator, leading modified-generator error coefficient, and induced $1$-norm global error at $T=0.8$, $\Lambda=4$, for the three-state benchmark in Eq.~\eqref{eq:three_state_mats}. The final column reports $\norm{S_{\Lambda_2}-S_{\Lambda_1}}_{1\to1}$ at $h=0.005$ for $\Lambda_1=1.6$ and $\Lambda_2=4$.}
  \label{tab:three_state}
  \footnotesize
  \setlength{\tabcolsep}{2.6pt}
  \begin{tabular}{@{}lc l ccc c@{}}
    \toprule
    Method & Full order & Leading coefficient & Error ($h=0.01$) & Error ($h=0.005$) & Empirical & $\Lambda$-gap ($h=0.005$) \\
    \midrule
    \scheme{single} & $1$ & $B_\Lambda$ & $5.277\times 10^{-3}$ & $2.631\times 10^{-3}$ & $1.004$ & $9.43\times 10^{-5}$ \\
    \scheme{clip2}    & $2$ & $C_S - \tfrac{1}{6}(\Lambda^2 L + 2\Lambda L^2 + L^3)$ & $5.793\times 10^{-5}$ & $1.454\times 10^{-5}$ & $1.994$ & $3.07\times 10^{-7}$ \\
    \scheme{midP}  & $2$ & $C_S$ & $1.570\times 10^{-5}$ & $3.925\times 10^{-6}$ & $2.000$ & $0$ \\
    \scheme{dyson2} & $2$ & $C_L$ & $2.071\times 10^{-5}$ & $5.129\times 10^{-6}$ & $2.014$ & $1.13\times 10^{-16}$ \\
    \scheme{end2}   & $2$ & $C_L - 2C_S$ & $3.907\times 10^{-5}$ & $9.721\times 10^{-6}$ & $2.007$ & $1.12\times 10^{-16}$ \\
    \scheme{end3}   & $2$ & $[G,Y]$ & $1.949\times 10^{-5}$ & $4.873\times 10^{-6}$ & $2.000$ & $1.73\times 10^{-18}$ \\
    \bottomrule
  \end{tabular}
\end{table}

Table~\ref{tab:three_state} confirms second-order full propagation for the endpoint schedules and \scheme{dyson2}, with majorant differences at roundoff. On this matrix, the full-operator error of \scheme{end2} exceeds that of \scheme{midP}, consistent with the absence of the momentum--energy scale separation in Proposition~\ref{prop:end2_structure}. A branching three-state check reproduces Eq.~\eqref{eq:exposure_end2} to roundoff. A separate two-state test distinguishes the third-order growth and second-order branching count errors of \scheme{end3} (Appendix~\ref{app:end3}).

On the three-state benchmark in Eq.~\eqref{eq:three_state_mats} at $T=0.8$ and $\Lambda=4$, \scheme{dyson3} achieves induced $1$-norm global errors of $1.216\times 10^{-7}$ at $h=0.01$ and $1.506\times 10^{-8}$ at $h=0.005$, giving empirical order $3.013$. Its majorant difference between $\Lambda_1=1.6$ and $\Lambda_2=4$ is $\norm{S_{\Lambda_2}-S_{\Lambda_1}}_{1\to 1} = 1.13\times 10^{-16}$.

\FloatBarrier
\section{Three-candidate endpoint analysis}
\label{app:end3}

\subsection{Propagator and growth-rate expansion}

For clarity, take $A$ and $L$ to be fixed finite-dimensional generators, as in the velocity discretization. Given start and end counts $(k_0,k_1)$, we expand the branch operator $P_\Lambda^{k_1} F P_\Lambda^{k_0}$ in $L/\Lambda$; for each pair of powers $i,j$, the coefficient of $L^i F L^j$ is $\Lambda^{-i-j}\E[\binom{k_1}{i}\binom{k_0}{j}]$. With the probabilities in Eq.~\eqref{eq:end3_branches}, these coefficients reproduce Eq.~\eqref{eq:S_end3} term by term. To see how they set the local order, the cubic defect of a mirror-symmetric one-push schedule with matched pure-collision terms through $L^3$ has the form
\begin{equation}
 \frac{1}{12}[A,[A,L]]+
 \frac{1}{2}\left(c_{11}-\frac{1}{6}\right)[L,[A,L]],
\end{equation}
where $c_{11}$ is the coefficient of $h^2LFL$. The first coefficient follows from the missing $ALA$ word, and the second from the $LAL$ coefficient $c_{11}-1/6$ in the defect. Choosing $c_{11}=1/3$ makes both commutator coefficients equal to $1/12$.

Direct expansion of Eq.~\eqref{eq:S_end3} to fourth order produces
\begin{align}
 S_{\mathrm{end3}}-\e^{hG}
   &=h^3[G,Y]+\frac{h^4}{2}\bigl(G[G,Y]+[G,Y]G\bigr)
       -\frac{h^4}{24}\bigl(L^4+[A,L]^2\bigr)+\Ocal(h^5),\\
 \e^{h^2Y}S_{\mathrm{end3}}\e^{-h^2Y}
   &=\e^{hG}-\frac{h^4}{24}\bigl(L^4+[A,L]^2\bigr)+\Ocal(h^5).
 \label{eq:end3_processed}
\end{align}
The conjugated step has the same multiplier. Taking its logarithm and perturbing the simple principal eigenvalue of $G$ gives Eq.~\eqref{eq:end3_growth}. The principal eigenvector of the conjugated step is $f_*+\Ocal(h^3)$ after normalization. Undoing the conjugation and normalizing with $\one^{\mathsf T}$ gives
\begin{equation}
 f_h=f_*-h^2(I-f_*\one^{\mathsf T})Y f_*+\Ocal(h^3).
 \label{eq:end3_phase}
\end{equation}

To see why no single-push endpoint schedule $S = \sum_{a,b\ge 0} c_{ab} h^{a+b} L^a F L^b$ can surpass third-order principal growth rates for general noncommuting $(A,L)$ regardless of candidate cap $m$, consider the $2\times 2$ pair $A = \left(\begin{smallmatrix} 0 & 1 \\ 0 & 0 \end{smallmatrix}\right)$ and $L = \left(\begin{smallmatrix} 0 & 0 \\ 1 & 0 \end{smallmatrix}\right)$, which satisfy $A^2 = L^2 = 0$, $G = A + L$ with principal eigenvalue $\lambda = 1$, and $[A,L]^2 = I$. Because $A^2 = L^2 = 0$, all terms with $a \ge 2$ or $b \ge 2$ vanish identically and $S$ reduces to $\left(\begin{smallmatrix} c_{00} + c_{01}h^2 & c_{00}h \\ (c_{10}+c_{01})h + c_{11}h^3 & c_{00} + c_{10}h^2 \end{smallmatrix}\right)$. Consistency gives $c_{00}=1$. Writing $s=c_{10}+c_{01}$ and $d=c_{11}+(c_{10}-c_{01})^2/4$, the principal multiplier for small positive $h$ is
\begin{equation}
  \kappa_h=1+\tfrac12 s h^2+h\sqrt{s+d h^2}.
\end{equation}
Matching $\e^h$ through cubic order requires $s=1$ and $d=1/3$, without requiring symmetric endpoint weights. The square root contributes only odd powers after multiplication by $h$, so $\kappa_h-\e^h=-h^4/24+\Ocal(h^5)$ for every such choice. Thus, for general noncommuting pairs, a higher growth-rate order requires leaving this fixed-coefficient endpoint class, for example by segmenting the field push.

\subsection{Growth under prescribed periodic forcing}
\label{app:periodic}

For smooth prescribed $A(t)$ and fixed $L$ in finite dimensions, let $F_n$ and $U_n$ be the exact flows of $A(t)$ and $G(t)=A(t)+L$ over step $n$. With $F=F_n$ in Eq.~\eqref{eq:S_end3} and $Y(t)=[A(t),L]/12$, the midpoint Magnus expansion gives
\[
 S_n-U_n=h^3\bigl([G,Y]-\dot Y\bigr)_{t_n+h/2}+\Ocal(h^4),
 \qquad
 \e^{h^2Y(t_{n+1})}S_n\e^{-h^2Y(t_n)}=U_n+\Ocal(h^4).
\]
Indeed, the difference between the field and full Magnus commutator terms is $-h^3[\dot A,L]/12$, which cancels the change of the endpoint transforms. For periodic forcing with a fixed period spanning an integer number of steps, the transforms telescope and the two outer factors form a similarity. Thus a simple isolated dominant Floquet multiplier gives a third-order growth rate.

\subsection{Channel exposure and orbit-averaged momentum}

Append a channel count as a state component using
\begin{equation}
 \widetilde{L}=\begin{pmatrix}L&0\\r_i^{\mathsf T}&0\end{pmatrix},
 \qquad
 \widetilde{A}=\begin{pmatrix}A&0\\0&0\end{pmatrix}.
\end{equation}
Each candidate then adds the conditional expected channel increment $r_i^{\mathsf T}f/\Lambda$ for incoming state $f$. Applying Eq.~\eqref{eq:S_end3} to the augmented state with zero initial count advances the particle distribution and gives the expected count $\bar N_i$. The count row of $[\widetilde A,\widetilde L]/12$ is $(-r_i^{\mathsf T}A/12,\ 0)$. Define the mass projection $\mu_Y=\one^{\mathsf T}Y f_*$. Using Eq.~\eqref{eq:end3_phase} and $\one^{\mathsf T}A=0$ gives
\begin{align}
 \frac{\bar N_i}{h}
   &=R_i\left(1+\frac{h\lambda}{2}+\frac{h^2\lambda^2}{6}+h^2\mu_Y\right)
     +\frac{h^2\lambda}{12}r_i^{\mathsf T}Af_*+\Ocal(h^3),\\
 \frac{\mathcal{T}_h}{h}
   &=1+\frac{h\lambda}{2}
     +h^2\left(\frac{\lambda^2}{12}+\mu_Y\right)+\Ocal(h^3).
\end{align}
Here $\mathcal{T}_h$ is the expected electron population integrated over the step for unit initial mass. The second identity follows from $\one^{\mathsf T}L^2f_*=\lambda^2+12\mu_Y$ and the marginal start-count polynomial. Dividing the two expansions gives Eq.~\eqref{eq:end3_rate}.

In the frozen-isotropic unmagnetized two-term model, the field push increases $f_1$ linearly at rate $A_{10}f_0=-L_1 f_{1,*}$. Write $Z=hL_1$ and $\mathcal{M}_0=I+Z/2+Z^2/12$. Equation~\eqref{eq:S_end3} gives the steady step-boundary balance $Z(I+Z/2+Z^2/6)f_{1,h}=Z\mathcal{M}_0 f_{1,*}$. The average during the full push, starting from $\mathcal{M}_0 f_{1,h}$, is
\begin{align}
 f_{1,h}&=\mathcal{M}_0(I+Z/2+Z^2/6)^{-1}f_{1,*},\\
 \bar f_{1,h}&=\mathcal{M}_0 f_{1,h}-\tfrac12Z f_{1,*}
   =\left[I+\frac{Z^4}{144}(I+Z/2+Z^2/6)^{-1}\right]f_{1,*}.
\end{align}
Thus the boundary error starts at $-Z^2 f_{1,*}/12$, and the error in the orbit-averaged momentum starts at $Z^4 f_{1,*}/144$ in this model.

An independent two-state check uses $A=\left(\begin{smallmatrix}-0.8&0.3\\0.8&-0.3\end{smallmatrix}\right)$ and $L=\left(\begin{smallmatrix}-0.4&1.1\\0.4&-1.1\end{smallmatrix}\right)$, with $r_i^{\mathsf T}=(0.2,0.8)$. The branching variant adds $\operatorname{diag}(0.1,0.4)$ to $L$. An explicit branch sum agrees with the polynomial propagator, exposure, and channel count to $2\times10^{-15}$ at $\Lambda=1.4$ and $2.6$ over $h=0.005$--$0.16$. The last two step sizes give an observed count order of $3.00$ for the conserving case and $1.98$ for the branching case. The latter has observed growth-rate order $3.00$.

\FloatBarrier
\section*{Declaration of generative AI and AI-assisted technologies in the manuscript preparation process}

The authors used OpenAI GPT and Google Gemini to discuss mathematical derivations, assist with checking formulas and writing code, and improve the English wording of the manuscript. The authors take full responsibility for the mathematical arguments, numerical results, and final text.

\clearpage
\counterwithout{table}{section}
\counterwithout{equation}{section}
\setcounter{section}{0}
\setcounter{table}{0}
\setcounter{figure}{0}
\setcounter{equation}{0}
\renewcommand{\theHsection}{supp.\arabic{section}}
\renewcommand{\theHtable}{supp.\arabic{table}}
\renewcommand{\theHfigure}{supp.\arabic{figure}}
\renewcommand{\theHequation}{supp.\arabic{equation}}
\renewcommand{\thesection}{S\arabic{section}}
\renewcommand{\thetable}{S\arabic{table}}
\renewcommand{\thefigure}{S\arabic{figure}}
\renewcommand{\theequation}{S\arabic{equation}}

\section*{Supplementary Material}

Section, equation, figure, and table numbers without an S prefix refer to the accompanying article.

\section{Deterministic operator and velocity grids}
\label{app:argon_details}

\subsection{Spherical-harmonic form}

We take the polar axis $\hat{\bm{z}}$ along the electric acceleration $\bm{a}_E$ and let $P_\ell$ denote the Legendre polynomial of degree $\ell$. For an axially symmetric electron distribution $f(\bm{v}) = \sum_{\ell \ge 0} f_\ell(v) P_\ell(\hat{\bm{v}}\cdot\hat{\bm{z}})$ with radial shell densities $g_\ell(v) = 4\pi v^2 f_\ell(v)$, rotational invariance decouples the collision operator by harmonic degree $\ell$:
\begin{align}
  (L_\ell g_\ell)(\dd v)
  &= \sum_i \int_0^\infty \nu_i(v') g_\ell(v')\, \mathcal{K}_{i,\ell}(\dd v \mid v')\,\dd v' - \nu(v) g_\ell(v)\,\dd v,
  \nonumber \\
  \mathcal{K}_{i,\ell}(\dd v \mid v') &= \int_{-1}^{1} P_\ell(\mu)\,\mathcal{P}_i(\dd v, \dd\mu \mid v'),
  \label{eq:radial_coll}
\end{align}
Here $\mu=\bm{v}\cdot\bm{v}'/(vv')$ is the cosine between the incident and outgoing velocities in the laboratory frame. The joint kernel $\mathcal{P}_i$ for outgoing speed and $\mu$ is induced by the velocity kernel $\mathcal{K}_i$ in the main text and includes the thermal-target average and outgoing electron multiplicity.

Let $\bm{V}_{\mathrm{cm}}$ be the center-of-mass velocity, $v_{\mathrm{rel}}$ the outgoing speed in the center-of-mass frame, and $\zeta$ the cosine between the outgoing velocity in that frame and $\bm{V}_{\mathrm{cm}}$. The laboratory post-collision speed is then $v_{\mathrm{lab}} = (V_{\mathrm{cm}}^2 + v_{\mathrm{rel}}^2 + 2V_{\mathrm{cm}}v_{\mathrm{rel}}\zeta)^{1/2}$. With $\hat{\bm{v}}'$ the incident electron direction, the azimuth-averaged Legendre projection factor is $P_\ell(\bm{V}_{\mathrm{cm}}\cdot\hat{\bm{v}}'/V_{\mathrm{cm}}) P_\ell((V_{\mathrm{cm}} + v_{\mathrm{rel}}\zeta)/v_{\mathrm{lab}})$. Field advection couples adjacent harmonics via
\begin{equation}
  A(f_\ell P_\ell) = -a_E \left[
    \frac{\ell+1}{2\ell+1}\!\left(\partial_v f_\ell - \frac{\ell}{v}f_\ell\right) P_{\ell+1}
    + \frac{\ell}{2\ell+1}\!\left(\partial_v f_\ell + \frac{\ell+1}{v}f_\ell\right) P_{\ell-1}
  \right],
  \label{eq:field_coupling}
\end{equation}
Here $a_E = \bm{a}_E \cdot \hat{\bm{z}}$ is the field acceleration along the polar axis. The second term is omitted at $\ell = 0$.

\subsection{Discretization, eigenvalue evaluation, and checks}

Collision assembly uses Gauss--Hermite quadrature for axial thermal velocities, Gauss--Laguerre quadrature for transverse squared speed, and incident-speed quadrature segmented at the spline knots and cross-section nodes. The continuous right and left eigenmodes come from the eigenproblems for $G$ and $G^{\mathsf T}$. The V\&S and baseline finite-step calculations use matrix-free shift-invert eigenvalue iteration. The dense bounded-candidate scans use a bordered Newton solve for $(S-I)f_h/h=\tilde{\lambda}_h f_h$, where $\tilde{\lambda}_h=(\kappa_h-1)/h$ is the difference-quotient growth rate.

With the Dyson terms $D_k(t)$ from Appendix~\ref{app:dyson3} of the main text, let $S^{[j]}(t)=\sum_{k=0}^j D_k(t)$ be the sum through $j$ collision insertions, so $S^{[3]}=S_{\mathrm{dyson3}}$. The relations $\partial_t S^{[0]}=AS^{[0]}$ and $\partial_t S^{[j]}=AS^{[j]}+LS^{[j-1]}$ for $j\ge1$, with $S^{[j]}(0)=I$, give a Taylor recurrence that evaluates the propagators and integrates exposure term by term. Raising the Taylor degree gives a maximum difference-quotient eigenvalue residual below $3.4\times10^{-12}$.

The assembled collision blocks satisfy the discrete number balance to quadrature and roundoff accuracy
\begin{equation}
  b^{\mathsf T}L=r_{\mathrm{ion}}^{\mathsf T}-r_{\mathrm{esc}}^{\mathsf T}.
  \label{eq:disc_mass_balance}
\end{equation}

Here $b^{\mathsf T}$ is the spline quadrature row representing the velocity-space integral $\one^{\mathsf T}$ from the main text. It acts on the isotropic radial coefficients because the higher Legendre modes integrate to zero. The rows $r_{\mathrm{ion}}^{\mathsf T}$ and $r_{\mathrm{esc}}^{\mathsf T}$ give the rates of physical ionization and electron escape beyond the velocity cutoff, respectively. The code assembles the reaction and escape rows separately and verifies this balance before solving for the growth modes.

Our grid-refinement study tested eight discretizations at $50$ and $100\Td$ and three at $30\Td$, varying radial resolution ($160$--$640$ cells), angular degree ($\ell_{\max}=6$--$14$), high-speed cutoff ($64$ or $100\eV$), and quadrature order. The spread of the V\&S leading coefficient scaled to $\chi_0=0.05$ stays below $2\times10^{-4}$ percentage points (pp) at $50$ and $100\Td$. Finite-step grid differences remain at most $4.2\times10^{-5}$ pp at $50$ and $100\Td$ and $1.2\times10^{-3}$ pp at $30\Td$. On the primary fine grid, negative radial B-spline mass stays below $3.0\times10^{-7}$. Table~\ref{tab:grids} summarizes the reference and targeted-refinement grids. Section~\ref{app:end3_scans} describes the broader pure-gas and mixture scans.

\begin{table}[!htbp]
  \centering
  \caption{Reference and targeted-refinement velocity grids (radial B-spline cells, maximum Legendre degree $\ell_{\max}$, upper energy cutoff, and high-speed escape relative to ionization). Section~\ref{app:end3_scans} gives the broader scan grids.}
  \label{tab:grids}
  \footnotesize
  \setlength{\tabcolsep}{6pt}
  \begin{tabular}{@{}l cccc@{}}
    \toprule
    Benchmark case & Radial cells & $\ell_{\max}$ & Cutoff ($\mathrm{eV}$) & Escape / ionization \\
    \midrule
    Ar primary fine grid ($30$--$100\Td$) & $480$ & $12$ & $64$  & $< 5\times 10^{-8}$ \\
    Ar multi-observable scan ($30$--$100\Td$) & $320$ & $10$ & $64$  & $< 5\times 10^{-8}$ \\
    Ar sign-reversal check ($300\Td$) & $400$ & $10$ & $100$ & $< 1\times 10^{-8}$ \\
    He multi-observable scan ($15$--$50\Td$) & $360$ & $10$ & $144$ & $< 3.4\times 10^{-7}$ \\
    He sign-reversal check ($200\Td$) & $420$ & $12$ & $196$ & $< 3.4\times 10^{-7}$ \\
    $\mathrm{N}_2$ scan ($80$ and $150\Td$) & $320$ & $10$ & $144$ & $<6\times10^{-6}$ \\
    $\mathrm{N}_2$ refinement ($80$ and $150\Td$) & $440$ & $12$ & $196$ & $<4\times10^{-7}$ \\
    $\mathrm{N}_2$ low-field check ($80\Td$) & $560$ & $14$ & $196$ & $<2\times10^{-9}$ \\
    $\mathrm{N}_2$ large-step thresholds ($150\Td$) & $208$ & $12$ & $256$ & $9.7\times10^{-9}$ \\
    $\mathrm{N}_2$ wider-domain check ($150\Td$) & $144$ & $10$ & $324$ & $2.2\times10^{-8}$ \\
    \bottomrule
  \end{tabular}
\end{table}

\FloatBarrier

\section{Reference values and particle verification}
\label{app:particle_checks}

Table~\ref{tab:cont_ref} checks continuous-time agreement between the deterministic operator and the event-driven particle benchmark. Tables~\ref{tab:pointwise_vs}--\ref{tab:helium_vs} give pointwise V\&S biases, energy-resolved quantiles, and the helium decomposition. Tables~\ref{tab:gpu_verify} and~\ref{tab:end3_particles} collect paired GPU contrasts. Uncertainties refer to contrasts normalized by the common event-driven reference, and deterministic biases are evaluated relative to the continuous operator on the same velocity grid.

\paragraph{Paired sampling.} In paired runs, \scheme{event}, \scheme{midP}, V\&S, and \scheme{clip2} share a Poisson stream with rate $\Lambda_{\rm env}$ at least as large as every majorant in the comparison. Each arrival carries a uniform rank on $[0,\Lambda_{\rm env})$ and common random numbers for neutral velocities and scattering. Each scheme retains ranks below its own $\Lambda$ and applies its candidate cap, if any. Using the same rank for channel selection reproduces the same real collisions and moments block by block when the \scheme{event} majorant doubles. Runs with endpoint schedules start from matched initial ensembles and draw their own joint candidate counts.

\paragraph{Conditional counts.} Given the incoming electron state and sampled neutral velocity, the conditional expectation of a weighted channel indicator is the incident weight $w_p$ times the channel acceptance probability. We accumulate this Rao--Blackwell estimate alongside direct event counts and divide both totals by the time-integrated electron weight over the sampling window. Paired contrasts use the same reference within each independent block.

\paragraph{Particle sampling.} The standard argon scan uses 48 independent blocks of 8192 trajectories, with 96 blocks at the $30$ and $100\Td$ baselines for $\chi_0=0.05$. Warm-up and sampling each last $3072/\Lambda_0$. Doubling the warm-up window to $6144/\Lambda_0$ at 50 and $100\Td$ produced no statistically significant drift in either mean energy or the ionization rate estimated from conditional-expectation counts. Mean terminal effective sample size (ESS) fractions range from $0.33$ to $0.99$ in argon, $0.68$ to $1.00$ in nitrogen, and $0.10$ to $0.97$ in helium. We shorten the observation windows in the high-field reversal tests.

At $50\Td$ in helium, the mean terminal ESS fraction fell to 0.099 for V\&S at $2\Lambda_0$ and $\chi_0=0.05$. We drew $10^5$ bootstrap samples of 48 block indices with replacement (NumPy PCG64, seed 20261208), using the same indices for all three runs to recompute the two GPU contrasts in Table~\ref{tab:helium_vs}. The percentile $95\%$ intervals were $[1.47,3.14]\%$ for the V\&S ionization bias and $[4.02,5.79]\%$ for the shift on doubling the majorant. Each endpoint was within 0.05 percentage points of its Student-$t$ counterpart. Omitting any one block changed either estimate by less than 0.19 percentage points.

\paragraph{Majorant sensitivity.} At the metastable crossover in argon ($100\Td$), the deterministic slope is $1.02$. At $\chi_0 = 0.05$, the 96-block total V\&S biases relative to the event-driven reference are $+1.72 \pm 0.18\%$ for the step-boundary rate integral and $-0.74 \pm 0.17\%$ for the count rate estimated by conditional expectation. In the high-field sign-reversal tests (Figure~\ref{fig:reversal}), adjacent-field particle fits give metastable slopes of $0.751 \pm 0.018$ in argon and $0.565 \pm 0.024$ in helium. Each test uses 96 blocks of 8192 trajectories. The warm-up and sampling windows are $144\,\Lambda_0^{-1}$ and $192\,\Lambda_0^{-1}$ in argon (ESS fraction about $0.44$), and $96\,\Lambda_0^{-1}$ each in helium (ESS fraction about $0.16$).

\paragraph{Linear collision probability.} At $\chi_0=0.05$, replacing the V\&S collision stage by $I+hL$ in the symmetric split changes the deterministic ionization biases from $+5.83\%$, $+3.72\%$, and $+2.08\%$ to $-6.73\%$, $-4.89\%$, and $-3.50\%$ in argon at $30$, $50$, and $100\Td$, respectively. The latter values agree with the first-order $L^2$ contribution in Table~\ref{tab:first_order_abs} to within $0.12$~pp. In helium at $15$, $30$, and $50\Td$, the corresponding biases change from $+5.29\%$, $+2.63\%$, and $+1.85\%$ to $-5.26\%$, $-3.45\%$, and $-2.87\%$.

\paragraph{Finite-step particle checks.} The joint chi-squared consistency tests for the four V\&S steps in Table~\ref{tab:pointwise_vs} give $p=0.76$ at $50\Td$ and $p=0.48$ at $100\Td$. In 48-block runs at $\chi_0=0.10$ and $0.20$, all six deterministic \scheme{clip2} biases lie within the corresponding 95\% intervals, and the joint tests of \scheme{clip2} and \scheme{midP} give $p=0.28$--$0.49$ across fields. At $100\Td$ in argon, all 30 observable--scheme--step checks at $\chi_0=0.20$ and $0.40$ fall within their 95\% intervals. The 24-block \scheme{end2} check at $30\Td$ and $\chi_0=0.20$ gives $-3.05 \pm 9.34\%$ for ionization, with uncertainty larger than the sub-percent deterministic bias.

\begin{table}[!htbp]
  \centering
  \caption{Continuous-time argon and helium reference coefficients from the fine-grid operator ($480$ cells, $\ell_{\max}=12$) and event-driven particles ($96$ blocks at $30$ and $100\Td$ argon; $48$ blocks elsewhere; $95\%$ CI half-widths). With ionization as the sole number-changing process, $\lambda/n_g$ is the net ionization rate coefficient and the exposure-normalized particle count estimates $\lambda$. All $18$ operator values lie within the corresponding particle intervals.}
  \label{tab:cont_ref}
  \footnotesize
  \setlength{\tabcolsep}{2.4pt}
  \begin{tabular}{@{}l cccccc@{}}
    \toprule
    & \multicolumn{2}{c}{\shortstack{Growth rate coefficient \\ $\lambda/n_g$ ($\mathrm{m^3/s}$)}} & \multicolumn{2}{c}{Mean energy $\bar{\varepsilon}$ ($\mathrm{eV}$)} & \multicolumn{2}{c}{Flux drift $W_{\mathrm{F},*}$ ($\mathrm{m/s}$)} \\
    \cmidrule(lr){2-3}\cmidrule(lr){4-5}\cmidrule(lr){6-7}
    Case & Operator & Particle (\scheme{event}) & Operator & Particle (\scheme{event}) & Operator & Particle (\scheme{event}) \\
    \midrule
    Ar, $30\Td$  & $3.45770\times 10^{-19}$ & $(3.452 \pm 0.066)\times 10^{-19}$ & $5.89578$ & $5.8932 \pm 0.0032$ & $28917$ & $28930 \pm 140$ \\
    Ar, $50\Td$  & $4.80764\times 10^{-18}$ & $(4.821 \pm 0.041)\times 10^{-18}$ & $6.21657$ & $6.2164 \pm 0.0033$ & $45311$ & $45240 \pm 240$ \\
    Ar, $100\Td$ & $6.51920\times 10^{-17}$ & $(6.532 \pm 0.024)\times 10^{-17}$ & $6.78842$ & $6.7900 \pm 0.0022$ & $83296$ & $83090 \pm 260$ \\
    \midrule
    He, $15\Td$  & $5.82234\times 10^{-19}$ & $(5.79 \pm 0.10)\times 10^{-19}$   & $7.00047$ & $7.0013 \pm 0.0094$ & $33162$ & $33240 \pm 200$ \\
    He, $30\Td$  & $1.03250\times 10^{-17}$ & $(1.0291 \pm 0.0048)\times 10^{-17}$ & $8.23044$ & $8.2288 \pm 0.0049$ & $68669$ & $68580 \pm 290$ \\
    He, $50\Td$  & $5.08255\times 10^{-17}$ & $(5.071 \pm 0.028)\times 10^{-17}$ & $9.44690$ & $9.455 \pm 0.013$   & $118674$ & $117800 \pm 1100$ \\
    \bottomrule
  \end{tabular}
\end{table}

\begin{table}[!htbp]
  \centering
  \caption{Pointwise V\&S ionization-rate bias (\%) relative to the continuous-time reference in argon: finite-step operator predictions ($480$ cells, $\ell_{\max}=12$) versus paired $48$-block particle simulations ($95\%$ CI half-widths). All $12$ deterministic predictions lie within the corresponding particle intervals.}
  \label{tab:pointwise_vs}
  \small
  \begin{tabular}{@{}r cc cc cc@{}}
    \toprule
    & \multicolumn{2}{c}{$30\Td$ (\%)} & \multicolumn{2}{c}{$50\Td$ (\%)} & \multicolumn{2}{c}{$100\Td$ (\%)} \\
    \cmidrule(lr){2-3}\cmidrule(lr){4-5}\cmidrule(lr){6-7}
    $\chi_0$ & Finite-step & Particle & Finite-step & Particle & Finite-step & Particle \\
    \midrule
    $0.0125$ & $+1.425$ & $+1.09 \pm 4.14$ & $+0.915$ & $+1.23 \pm 0.86$ & $+0.514$ & $+0.19 \pm 0.52$ \\
    $0.0250$ & $+2.871$ & $+1.83 \pm 4.25$ & $+1.840$ & $+2.33 \pm 1.18$ & $+1.032$ & $+0.92 \pm 0.55$ \\
    $0.0500$ & $+5.827$ & $+5.35 \pm 3.96$ & $+3.719$ & $+3.62 \pm 1.31$ & $+2.080$ & $+1.66 \pm 0.55$ \\
    $0.1000$ & $+12.003$ & $+12.63 \pm 4.99$ & $+7.594$ & $+7.24 \pm 1.16$ & $+4.229$ & $+3.82 \pm 0.65$ \\
    \bottomrule
  \end{tabular}
\end{table}

\begin{table}[!htbp]
  \centering
  \caption{Integrated energy-resolved V\&S ionization-rate biases at $\chi_0 = 0.05$ and the $10\%$--$90\%$ cumulative positive-bias energy quantiles (relative integral closure $< 4.3\times 10^{-7}$).}
  \label{tab:energy_summary}
  \small
  \begin{tabular}{@{}r rrr c@{}}
    \toprule
    $E/n_g$ & \shortstack{Step-boundary\\rate integral} & \shortstack{Pre-collision\\rate integral} & \shortstack{Exposure-normalized\\count rate} & \shortstack{$10$--$90\%$ positive\\count range (median)} \\
    \midrule
    $30\Td$  & $+8.320\%$ & $+8.494\%$ & $+5.827\%$ & $16.17$--$18.23\eV$ ($16.99\eV$) \\
    $50\Td$  & $+6.123\%$ & $+6.333\%$ & $+3.719\%$ & $16.56$--$19.71\eV$ ($17.82\eV$) \\
    $100\Td$ & $+4.371\%$ & $+4.654\%$ & $+2.080\%$ & $17.84$--$23.47\eV$ ($19.98\eV$) \\
    \bottomrule
  \end{tabular}
\end{table}

\begin{table}[!htbp]
  \centering
  \caption{Helium V\&S ionization-rate bias (\%) and first-order $\Lambda_0 L / L^2$ decomposition at $\chi_0 = \Lambda_0 h = 0.05$, compared with paired $48$-block GPU particle total biases and majorant-doubling ($\Lambda_0 \to 2\Lambda_0$) jumps ($95\%$ CI half-widths).}
  \label{tab:helium_vs}
  \footnotesize
  \setlength{\tabcolsep}{4pt}
  \begin{tabular}{@{}r rrr r cc@{}}
    \toprule
    $E/n_g$ & $\Lambda_0 L$ term & $L^2$ term & $|L^2|/|\Lambda_0 L|$ & Det.\ \scheme{single} & GPU \scheme{single} & GPU $\Lambda_0 \to 2\Lambda_0$ \\
    \midrule
    $15\Td$ & $+10.484\%$ & $-5.317\%$ & $50.7\%$ & $+5.290\%$ & $+5.99 \pm 1.99\%$ & $+10.90 \pm 1.95\%$ \\
    $30\Td$ & $+6.055\%$  & $-3.469\%$ & $57.3\%$ & $+2.630\%$ & $+3.19 \pm 0.61\%$ & $+5.59 \pm 0.60\%$ \\
    $50\Td$ & $+4.691\%$  & $-2.873\%$ & $61.3\%$ & $+1.850\%$ & $+2.28 \pm 0.87\%$ & $+4.91 \pm 0.92\%$ \\
    \bottomrule
  \end{tabular}
\end{table}

\FloatBarrier
\begin{table}[!htb]
  \centering
  \caption{High-signal-to-noise $48$-block GPU particle verification ($8192$ trajectories per block, warm-up and sampling $3072/\Lambda_0$) at $\chi_0 = 0.40$ versus deterministic operator predictions ($95\%$ CI half-widths). Top block: total ionization-rate bias (\%) relative to \scheme{event} in argon ($100\Td$). Lower blocks: direct paired contrasts \scheme{end2} minus \scheme{midP} (pp) across observables in argon ($100\Td$) and helium ($50\Td$).}
  \label{tab:gpu_verify}
  \footnotesize
  \setlength{\tabcolsep}{6pt}
  \begin{tabular}{@{}l l r r@{}}
    \toprule
    Case & Comparison / Observable & GPU particle ($95\%$ CI) & Deterministic \\
    \midrule
    Ar, $100\Td$ & \scheme{clip2} minus \scheme{event} ($R_{\mathrm{ion},h}^{\mathrm{count}}$, \%) & $+3.22 \pm 0.51$ & $+3.07$ \\
                 & \scheme{midP} minus \scheme{event} ($R_{\mathrm{ion},h}^{\mathrm{count}}$, \%) & $+1.58 \pm 0.48$ & $+1.57$ \\
                 & \scheme{end2} minus \scheme{event} ($R_{\mathrm{ion},h}^{\mathrm{count}}$, \%) & $+0.36 \pm 0.72$ & $+0.19$ \\
    \midrule
    Ar, $100\Td$ & \scheme{end2} minus \scheme{midP} ($R_{\mathrm{ion},h}^{\mathrm{count}}$, pp) & $-1.22 \pm 0.68$ & $-1.37$ \\
                 & \scheme{end2} minus \scheme{midP} ($R_{\mathrm{meta},h}^{\mathrm{count}}$, pp) & $-0.50 \pm 0.25$ & $-0.40$ \\
                 & \scheme{end2} minus \scheme{midP} (flux drift $W_{\mathrm{F},h}$, pp) & $-0.90 \pm 0.65$ & $-0.85$ \\
    \midrule
    He, $50\Td$  & \scheme{end2} minus \scheme{midP} ($R_{\mathrm{ion},h}^{\mathrm{count}}$, pp) & $-1.51 \pm 1.01$ & $-1.11$ \\
                 & \scheme{end2} minus \scheme{midP} ($R_{\mathrm{meta},h}^{\mathrm{count}}$, pp) & $-0.86 \pm 0.44$ & $-0.73$ \\
    \bottomrule
  \end{tabular}

  \vspace{3pt}
  \parbox{0.96\linewidth}{\footnotesize\emph{Note:} Particle rates use the conditional-expectation count estimator. The \scheme{midP} and \scheme{event} runs share the rank-marked Poisson stream. Paired \scheme{end2} runs use matched initial ensembles and their own endpoint schedules.}
\end{table}

\subsection{Nitrogen particle verification}
\label{app:nitrogen_replication}

\begin{table}[!htbp]
  \centering
  \caption{Nitrogen contrasts (first schedule minus second) at $\chi_0=0.40$, in percentage points relative to the common event-driven reference. The GPU columns give means and paired 95\% interval half-widths. The \scheme{end3} contrasts pool two independent batches totaling 288 blocks at $80\Td$ and 320 at $150\Td$. Mean terminal ESS fractions across the pooled runs are $0.998$ at $80\Td$ and $0.759$--$0.763$ at $150\Td$. The \scheme{end2} minus \scheme{midP} contrast uses 48 blocks at $150\Td$. Each block uses 8192 trajectories, with warm-up and sampling each lasting $3072/\Lambda_0$. Rates use conditional-expectation counts, with $R_{01,h}^{\mathrm{count}}$ denoting $\mathrm{N}_2(v=0\to1)$ excitation.}
  \label{tab:end3_particles}
  \footnotesize
  \begin{tabular}{@{}l l rr rr@{}}
    \toprule
      & & \multicolumn{2}{c}{$80\Td$} & \multicolumn{2}{c}{$150\Td$}\\
    \cmidrule(lr){3-4}\cmidrule(l){5-6}
    Contrast & Observable & GPU & Deterministic & GPU & Deterministic\\
    \midrule
    \scheme{end3} $-$ \scheme{end2} & $R_{\mathrm{ion},h}^{\mathrm{count}}$ & $-4.219\pm2.197$ & $-2.847$ & $-1.227\pm0.255$ & $-1.085$ \\
                  & $R_{01,h}^{\mathrm{count}}$ & $+0.191\pm0.025$ & $+0.220$ & $+0.294\pm0.029$ & $+0.327$ \\
                  & $W_{\mathrm{F},h}$ & $-0.315\pm0.072$ & $-0.352$ & $-0.406\pm0.074$ & $-0.428$ \\
    \midrule
    \scheme{end3} $-$ \scheme{dyson3} & $R_{\mathrm{ion},h}^{\mathrm{count}}$ & $-1.298\pm2.249$ & $+0.271$ & $+0.133\pm0.241$ & $+0.166$ \\
                    & $R_{01,h}^{\mathrm{count}}$ & $+0.003\pm0.027$ & $+0.014$ & $-0.027\pm0.029$ & $+0.019$ \\
                    & $W_{\mathrm{F},h}$ & $-0.220\pm0.077$ & $-0.296$ & $-0.336\pm0.080$ & $-0.362$ \\
    \midrule
    \scheme{end3} $-$ \scheme{event} & $\bar W_{\mathrm{F},h}$ & $-0.011\pm0.030$ & $-0.002$ & $+0.006\pm0.028$ & $-0.002$ \\
    \midrule
    \scheme{end2} $-$ \scheme{midP} & $R_{\mathrm{ion},h}^{\mathrm{count}}$ & & & $-0.580\pm0.658$ & $-0.240$ \\
                                     & $R_{01,h}^{\mathrm{count}}$ & & & $-0.243\pm0.066$ & $-0.272$ \\
                                     & $\bar{\varepsilon}$ & & & $+0.027\pm0.068$ & $+0.035$ \\
                                     & $W_{\mathrm{F},h}$ & & & $-0.354\pm0.186$ & $-0.352$ \\
    \bottomrule
  \end{tabular}
  \par\smallskip\raggedright
  \noindent For $v=0\to1$ excitation, three of the four paired 95\% intervals comparing \scheme{end3} with \scheme{end2} or \scheme{dyson3} lie below the deterministic predictions. An independent run at $150\Td$ (1024 new paired blocks, seed 937614283) gave $+0.0117\pm0.0150$~pp for the prespecified \scheme{end3} minus \scheme{dyson3} contrast, consistent with the predicted $+0.0188$~pp. In the same run, the secondary \scheme{end3} minus \scheme{end2} contrast was $+0.3194\pm0.0150$~pp (prediction $+0.3268$~pp).
\end{table}

\clearpage

\section{Additional finite-step benchmarks}

\subsection{Argon, helium, and nitrogen swarms}

\begin{figure}[H]
  \centering
  \includegraphics[width=\linewidth]{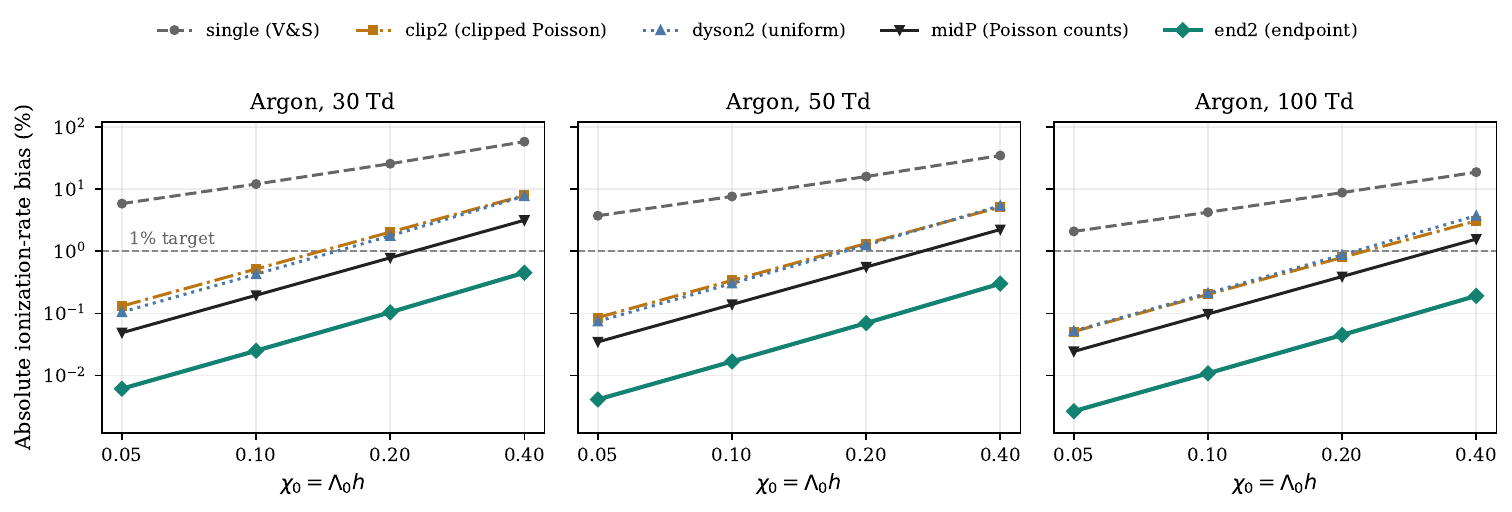}
  \caption{Absolute exposure-normalized ionization-rate bias (\%) versus dimensionless step size $\chi_0 = \Lambda_0 h$ across the five baseline schedules (\scheme{single}, \scheme{clip2}, \scheme{dyson2}, \scheme{midP}, and \scheme{end2}) computed with the deterministic argon operator ($320$ cells, $\ell_{\max}=10$; fine-grid $480$-cell recheck at $\chi_0=0.20$ agrees to $<2.0\times 10^{-4}$ pp). The dashed horizontal line marks the $1\%$ target.}
  \label{fig:schemes}
\end{figure}

\begin{figure}[t]
  \centering
  \includegraphics[width=\linewidth]{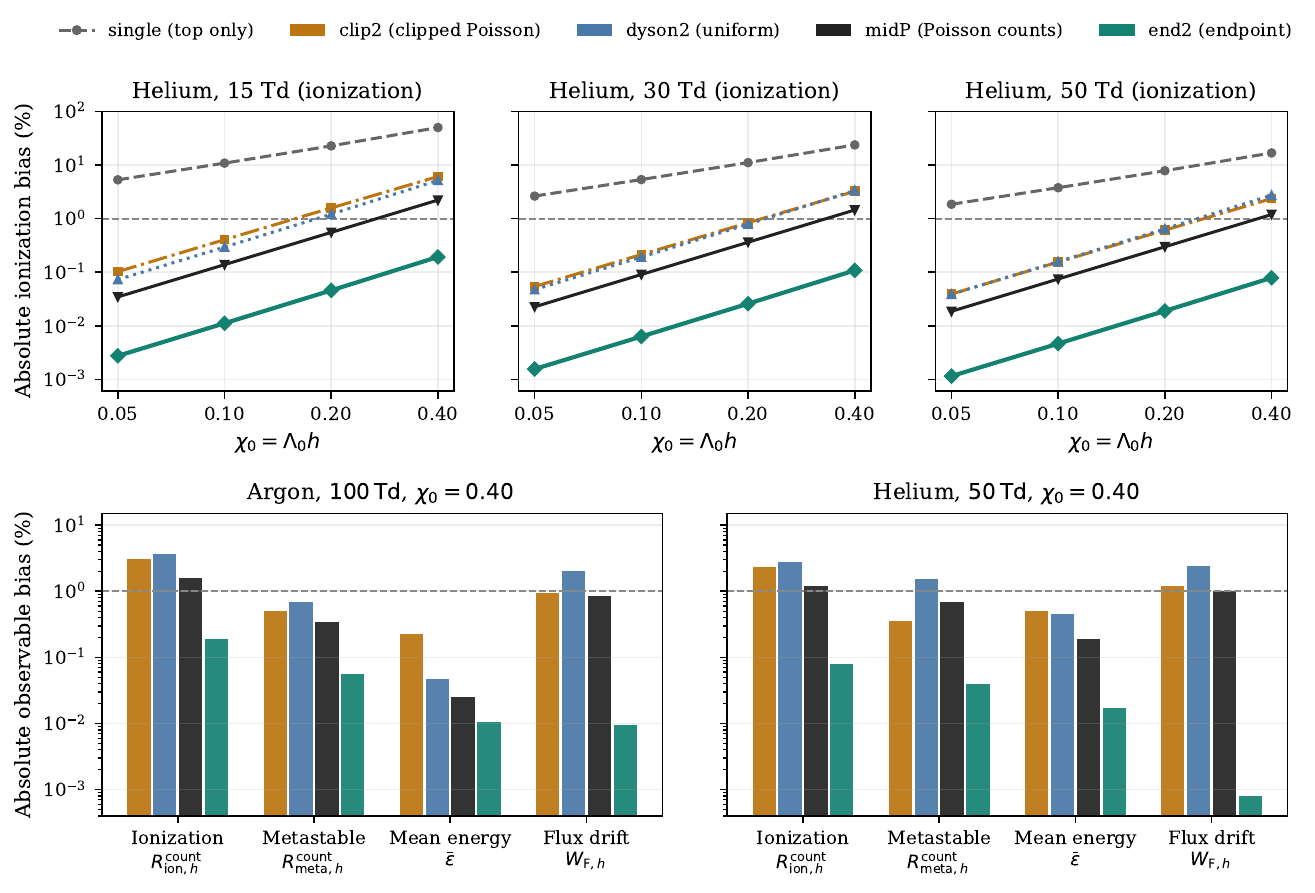}
  \caption{Top row: absolute helium ionization-count bias (\%) versus $\chi_0$ at $15$, $30$, and $50\Td$ ($360$ cells, $\ell_{\max}=10$). Fine-grid checks at $\chi_0=0.20$ agree within $5.9\times10^{-5}$ pp for all schemes except \scheme{single}. Bottom row: absolute biases for four observables at $\chi_0=0.40$ in argon ($100\Td$) and helium ($50\Td$). The leading growth-mode projections are $c_S$ for \scheme{midP}, $c_L$ for \scheme{dyson2}, and $c_L-2c_S$ for \scheme{end2}.}
  \label{fig:helium_multi}
\end{figure}

Figure~\ref{fig:schemes} and Table~\ref{tab:argon_schemes} give the argon timestep curves and spectral projections used in the two-candidate comparison. The helium sweep and the multi-observable atomic benchmarks are in Figure~\ref{fig:helium_multi} and Table~\ref{tab:multi_gas_obs}. Table~\ref{tab:end3_nitrogen} gives the signed nitrogen biases underlying the trends in Figure~\ref{fig:end3_nitrogen} of the article.

\begin{table}[H]
  \centering
  \caption{Relative biases (\%) of exposure-normalized argon ionization counts at $\Lambda=\Lambda_0$ ($320$ cells, $\ell_{\max}=10$). The lower block gives leading relative growth-rate biases from $c_X=\psi^{\mathsf T}C_Xf_*$ and the finite-step \scheme{end2} count bias at $\chi_0=0.20$.}
  \label{tab:argon_schemes}
  \small
  \begin{tabular}{@{}rr rrrrr@{}}
    \toprule
    $E/n_g$ & $\chi_0$ & \scheme{single} & \scheme{clip2} & \scheme{dyson2} & \scheme{midP} & \textbf{\scheme{end2}} \\
    \midrule
    $30\Td$  & $0.05$ & $+5.8259$ & $+0.1311$ & $+0.1053$ & $+0.0489$ & $\mathbf{+0.0062}$ \\
             & $0.10$ & $+12.0020$ & $+0.5177$ & $+0.4273$ & $+0.1957$ & $\mathbf{+0.0251}$ \\
             & $0.20$ & $+25.4847$ & $+2.0268$ & $+1.7661$ & $+0.7837$ & $\mathbf{+0.1043}$ \\
             & $0.40$ & $+57.5746$ & $+7.8758$ & $+7.6731$ & $+3.1472$ & $\mathbf{+0.4511}$ \\
    \midrule
    $50\Td$  & $0.05$ & $+3.7187$ & $+0.0859$ & $+0.0747$ & $+0.0348$ & $\mathbf{+0.0041}$ \\
             & $0.10$ & $+7.5943$ & $+0.3392$ & $+0.3030$ & $+0.1393$ & $\mathbf{+0.0169}$ \\
             & $0.20$ & $+15.8401$ & $+1.3275$ & $+1.2494$ & $+0.5575$ & $\mathbf{+0.0699}$ \\
             & $0.40$ & $+34.4800$ & $+5.1295$ & $+5.3807$ & $+2.2322$ & $\mathbf{+0.3010}$ \\
    \midrule
    $100\Td$ & $0.05$ & $+2.0803$ & $+0.0511$ & $+0.0523$ & $+0.0245$ & $\mathbf{+0.0027}$ \\
             & $0.10$ & $+4.2285$ & $+0.2024$ & $+0.2118$ & $+0.0979$ & $\mathbf{+0.0109}$ \\
             & $0.20$ & $+8.7354$ & $+0.7936$ & $+0.8721$ & $+0.3916$ & $\mathbf{+0.0450}$ \\
             & $0.40$ & $+18.6355$ & $+3.0689$ & $+3.7317$ & $+1.5650$ & $\mathbf{+0.1919}$ \\
    \bottomrule
  \end{tabular}

  \vspace{4pt}
  \begin{tabular}{@{}l r rrrrr@{}}
    \multicolumn{7}{@{}l@{}}{\emph{Leading relative growth-rate biases at $\chi_0=0.20$ (pp)}} \\
    \toprule
    Gas & $E/n_g$ & $100h^2c_S/\lambda$ & $100h^2c_L/\lambda$ & $\rho=c_L/c_S$ & $100h^2(c_L-2c_S)/\lambda$ & Finite-step \scheme{end2} \\
    \midrule
    Ar & $30\Td$  & $+0.7826$ & $+1.6621$ & $2.124$ & $+0.0968$ & $+0.1043$ \\
       & $50\Td$  & $+0.5573$ & $+1.1798$ & $2.117$ & $+0.0651$ & $+0.0699$ \\
       & $100\Td$ & $+0.3917$ & $+0.8257$ & $2.108$ & $+0.0422$ & $+0.0450$ \\
    \midrule
    He & $15\Td$  & $+0.5530$ & $+1.1494$ & $2.079$ & $+0.0435$ & $+0.0458$ \\
       & $30\Td$  & $+0.3619$ & $+0.7484$ & $2.068$ & $+0.0247$ & $+0.0258$ \\
       & $50\Td$  & $+0.2982$ & $+0.6146$ & $2.061$ & $+0.0182$ & $+0.0189$ \\
    \bottomrule
  \end{tabular}
\end{table}

\begin{table}[!htbp]
  \centering
  \caption{Multi-observable relative finite-step biases (\%) at $\chi_0 = 0.40$ ($\Lambda=\Lambda_0$) in argon ($320$ cells, $\ell_{\max}=10$) and helium ($360$ cells, $\ell_{\max}=10$). Intermediate fields ($50\Td$ argon and $30\Td$ helium) follow the same ordering and are archived in the repository. Table~\ref{tab:dyson3_summary} gives the \scheme{dyson3} results.}
  \label{tab:multi_gas_obs}
  \footnotesize
  \setlength{\tabcolsep}{4pt}
  \begin{tabular}{@{}l l rrrr rrrr@{}}
    \toprule
    & & \multicolumn{4}{c}{Low field (Ar $30\Td$ / He $15\Td$)} & \multicolumn{4}{c}{High field (Ar $100\Td$ / He $50\Td$)} \\
    \cmidrule(lr){3-6}\cmidrule(lr){7-10}
    Gas & Method & $R_{\mathrm{ion},h}^{\mathrm{count}}$ & $R_{\mathrm{meta},h}^{\mathrm{count}}$ & $\bar{\varepsilon}$ & $W_{\mathrm{F},h}$ & $R_{\mathrm{ion},h}^{\mathrm{count}}$ & $R_{\mathrm{meta},h}^{\mathrm{count}}$ & $\bar{\varepsilon}$ & $W_{\mathrm{F},h}$ \\
    \midrule
    Ar & \scheme{clip2}    & $+7.876$ & $+0.259$ & $+0.170$ & $+0.922$ & $+3.069$ & $-0.498$ & $+0.227$ & $+0.941$ \\
       & \scheme{dyson2} & $+7.673$ & $+1.080$ & $-0.129$ & $+1.744$ & $+3.732$ & $+0.693$ & $-0.048$ & $+2.010$ \\
       & \scheme{midP}  & $+3.147$ & $+0.501$ & $-0.057$ & $+0.741$ & $+1.565$ & $+0.345$ & $-0.025$ & $+0.845$ \\
       & \textbf{\scheme{end2}}   & $\mathbf{+0.451}$ & $\mathbf{-0.016}$ & $\mathbf{+0.002}$ & $\mathbf{-0.002}$ & $\mathbf{+0.192}$ & $\mathbf{-0.057}$ & $\mathbf{+0.010}$ & $\mathbf{-0.010}$ \\
    \midrule
    He & \scheme{clip2}    & $+6.092$ & $+1.144$ & $+0.474$ & $+1.228$ & $+2.358$ & $-0.360$ & $+0.510$ & $+1.210$ \\
       & \scheme{dyson2} & $+5.161$ & $+2.735$ & $+0.419$ & $+2.718$ & $+2.730$ & $+1.515$ & $+0.448$ & $+2.403$ \\
       & \scheme{midP}  & $+2.216$ & $+1.226$ & $+0.185$ & $+1.113$ & $+1.191$ & $+0.694$ & $+0.190$ & $+0.995$ \\
       & \textbf{\scheme{end2}}   & $\mathbf{+0.193}$ & $\mathbf{-0.020}$ & $\mathbf{+0.002}$ & $\mathbf{+0.0002}$ & $\mathbf{+0.079}$ & $\mathbf{-0.039}$ & $\mathbf{+0.017}$ & $\mathbf{-0.0008}$ \\
    \bottomrule
  \end{tabular}
\end{table}

The nitrogen grid refinement compares \scheme{end2} and \scheme{midP} at $\chi_0=0.05$, $0.10$, $0.20$, and $0.40$. At $80\Td$, ionization is rare and the absolute ionization biases shift by up to $0.32$~pp between the two finest grids. The ordering of the schemes agrees across all three grids, and the other tabulated biases change by less than $0.001$~pp between the finest two grids. At $150\Td$, refining from $320$ to $440$ cells changes those biases by less than $0.003$~pp.

\begin{table}[!t]
  \centering
  \caption{Signed deterministic relative biases (\%) in nitrogen at $\chi_0=0.40$ with the grids of Figure~\ref{fig:end3_nitrogen}. The rate $R_{01,h}^{\mathrm{count}}$ counts $\mathrm{N}_2(v=0\to1)$ vibrational excitation.}
  \label{tab:end3_nitrogen}
  \small
  \begin{tabular}{@{}r l rrrr@{}}
    \toprule
    $E/n_g$ & Method & $R_{\mathrm{ion},h}^{\mathrm{count}}$ & $R_{01,h}^{\mathrm{count}}$ & $\bar{\varepsilon}$ & $W_{\mathrm{F},h}$ \\
    \midrule
    $80\Td$ & \scheme{midP}  & $+1.988$ & $+0.078$ & $+0.175$ & $+0.321$ \\
            & \scheme{end2}   & $+2.659$ & $-0.198$ & $+0.447$ & $+0.011$ \\
            & \scheme{end3}   & $-0.189$ & $+0.022$ & $-0.032$ & $-0.341$ \\
            & \scheme{dyson3} & $-0.460$ & $+0.008$ & $-0.057$ & $-0.045$ \\
    \midrule
    $150\Td$ & \scheme{midP}  & $+1.244$ & $-0.009$ & $+0.154$ & $+0.367$ \\
             & \scheme{end2}   & $+1.004$ & $-0.280$ & $+0.188$ & $+0.014$ \\
             & \scheme{end3}   & $-0.081$ & $+0.046$ & $-0.015$ & $-0.414$ \\
             & \scheme{dyson3} & $-0.247$ & $+0.027$ & $-0.036$ & $-0.052$ \\
    \bottomrule
  \end{tabular}
\end{table}

Table~\ref{tab:subcycle_vs} illustrates the fixed-midpoint subcycling limit derived in Section~\ref{sec:splitting} of the main text. At $\chi_0=0.40$, the ionization-count bias decreases monotonically toward the \scheme{midP} value in all four cases. In nitrogen at $80\Td$, for example, the bias is $+5.68\%$ after 32 collision substeps and $+1.99\%$ for \scheme{midP}. At the same step, \scheme{end3} keeps the absolute ionization-count bias below $0.2\%$ in all four cases with at most three tests (Table~\ref{tab:endpoint_gases} of the main text).

\begin{table}[!htbp]
  \centering
  \caption{Signed deterministic relative biases (\%) of collision-subcycled V\&S ($m$ collision substeps per symmetric field push) at $\chi_0=0.40$ and $\Lambda=\Lambda_0$, evaluated on the four grids of Table~\ref{tab:endpoint_gases}. The $m=1$ row is classic V\&S (\scheme{single}), and the $m\to\infty$ limit is exact-collision Strang splitting (\scheme{midP}). The channel column reports the lowest metastable excitation in argon and helium and $v=0\to 1$ vibrational excitation in nitrogen.}
  \label{tab:subcycle_vs}
  \footnotesize
  \setlength{\tabcolsep}{4.5pt}
  \begin{tabular}{@{}l r l rrrrr@{}}
    \toprule
    Gas & $E/n_g$ & Subcycles $m$ & $R_{\mathrm{ion},h}^{\mathrm{count}}$ & $R_{\mathrm{chan},h}^{\mathrm{count}}$ & $\bar{\varepsilon}$ & $W_{\mathrm{F},h}$ & $\bar W_{\mathrm{F},h}$ \\
    \midrule
    Ar & $100\Td$ & $m=1$ (\scheme{single}) & $+18.636$ & $-5.526$ & $+2.656$ & $+3.755$ & $+3.754$ \\
       &          & $m=2$                   & $+9.966$  & $-2.663$ & $+1.318$ & $+2.269$ & $+2.269$ \\
       &          & $m=4$                   & $+5.732$  & $-1.177$ & $+0.647$ & $+1.550$ & $+1.550$ \\
       &          & $m=8$                   & $+3.640$  & $-0.421$ & $+0.311$ & $+1.196$ & $+1.195$ \\
       &          & $m=16$                  & $+2.600$  & $-0.039$ & $+0.143$ & $+1.020$ & $+1.019$ \\
       &          & $m=32$                  & $+2.082$  & $+0.153$ & $+0.059$ & $+0.932$ & $+0.932$ \\
       &          & $\infty$ (\scheme{midP}) & $+1.565$ & $+0.345$ & $-0.025$ & $+0.845$ & $+0.844$ \\
    \addlinespace[2pt]
    He & $50\Td$  & $m=1$ (\scheme{single}) & $+16.758$ & $-7.946$ & $+3.319$ & $+5.858$ & $+5.857$ \\
       &          & $m=4$                   & $+4.897$  & $-1.595$ & $+0.953$ & $+2.091$ & $+2.090$ \\
       &          & $m=16$                  & $+2.107$  & $+0.114$ & $+0.379$ & $+1.262$ & $+1.261$ \\
       &          & $m=32$                  & $+1.648$  & $+0.403$ & $+0.285$ & $+1.128$ & $+1.127$ \\
       &          & $\infty$ (\scheme{midP}) & $+1.191$ & $+0.694$ & $+0.190$ & $+0.995$ & $+0.994$ \\
    \addlinespace[2pt]
    $\mathrm{N}_2$ & $80\Td$ & $m=1$ (\scheme{single}) & $+200.484$ & $-9.158$ & $+19.304$ & $+7.536$ & $+7.536$ \\
                   &         & $m=4$                   & $+35.145$  & $-2.102$ & $+4.457$  & $+2.045$ & $+2.045$ \\
                   &         & $m=16$                  & $+9.499$   & $-0.459$ & $+1.214$  & $+0.748$ & $+0.748$ \\
                   &         & $m=32$                  & $+5.683$   & $-0.190$ & $+0.692$  & $+0.534$ & $+0.534$ \\
                   &         & $\infty$ (\scheme{midP}) & $+1.988$ & $+0.078$ & $+0.175$  & $+0.321$ & $+0.321$ \\
    \addlinespace[2pt]
    $\mathrm{N}_2$ & $150\Td$ & $m=1$ (\scheme{single}) & $+72.001$ & $-19.446$ & $+14.161$ & $+7.492$ & $+7.491$ \\
                   &          & $m=4$                   & $+16.263$ & $-5.156$  & $+3.635$  & $+2.053$ & $+2.053$ \\
                   &          & $m=16$                  & $+4.845$  & $-1.312$  & $+1.022$  & $+0.783$ & $+0.782$ \\
                   &          & $m=32$                  & $+3.032$  & $-0.662$  & $+0.588$  & $+0.574$ & $+0.574$ \\
                   &          & $\infty$ (\scheme{midP}) & $+1.244$ & $-0.009$ & $+0.154$  & $+0.367$ & $+0.367$ \\
    \bottomrule
  \end{tabular}
\end{table}

\subsection{Segmented three-candidate and magnetized two-term checks}

\begin{table}[!htbp]
  \centering
  \caption{Deterministic multi-observable relative biases (\%) of \scheme{dyson3} across step sizes in argon ($320$ cells, $\ell_{\max}=10$) and helium ($360$ cells, $\ell_{\max}=10$). Compare with Table~\ref{tab:argon_schemes} and Table~\ref{tab:multi_gas_obs}: although \scheme{dyson3} converges cubically for small $\chi_0$, at $\chi_0=0.40$ the single-push \scheme{end2} scheme achieves smaller ionization and drift-velocity biases in every tested argon and helium field.}
  \label{tab:dyson3_summary}
  \footnotesize
  \setlength{\tabcolsep}{4.5pt}
  \begin{tabular}{@{}l r rrrr rrr@{}}
    \toprule
    & & \multicolumn{4}{c}{$R_{\mathrm{ion},h}^{\mathrm{count}}$ bias (\%) vs.\ $\chi_0$} & \multicolumn{3}{c}{Other observables at $\chi_0=0.40$ (\%)} \\
    \cmidrule(lr){3-6}\cmidrule(lr){7-9}
    Gas & $E/n_g$ & $0.05$ & $0.10$ & $0.20$ & $0.40$ & $R_{\mathrm{meta},h}^{\mathrm{count}}$ & $\bar{\varepsilon}$ & $W_{\mathrm{F},h}$ \\
    \midrule
    Ar & $30\Td$  & $-0.0012$ & $-0.0099$ & $-0.0812$ & $-0.6740$ & $-0.0833$ & $+0.0138$ & $-0.1453$ \\
       & $50\Td$  & $-0.0009$ & $-0.0070$ & $-0.0568$ & $-0.4720$ & $-0.0661$ & $+0.0119$ & $-0.1574$ \\
       & $100\Td$ & $-0.0006$ & $-0.0048$ & $-0.0391$ & $-0.3249$ & $-0.0532$ & $+0.0074$ & $-0.1742$ \\
    \midrule
    He & $15\Td$  & $-0.0008$ & $-0.0061$ & $-0.0500$ & $-0.4131$ & $-0.2531$ & $-0.0415$ & $-0.2434$ \\
       & $30\Td$  & $-0.0005$ & $-0.0040$ & $-0.0325$ & $-0.2688$ & $-0.1666$ & $-0.0370$ & $-0.2225$ \\
       & $50\Td$  & $-0.0004$ & $-0.0033$ & $-0.0265$ & $-0.2193$ & $-0.1409$ & $-0.0423$ & $-0.2059$ \\
    \bottomrule
  \end{tabular}
\end{table}

The \scheme{end3} ionization-count bias crosses zero near $\chi_0=0.38$ in Ar ($100\Td$) and $0.14$ in He ($50\Td$), staying below $0.002\%$ and $0.008\%$ in magnitude through $\chi_0=0.40$.

Table~\ref{tab:dyson3_summary} reports the deterministic argon and helium biases of \scheme{dyson3}. In our $48$-block GPU verification runs at $\chi_0=0.20$ and $0.40$, $9/10$ argon ($100\Td$) observable--step checks fall inside their $95\%$ confidence intervals. At $\chi_0=0.40$, \scheme{dyson3} yields a total argon ionization bias of $-0.25\pm 0.68\%$, matching the deterministic $-0.32\%$. Its paired contrasts against \scheme{midP} in argon ($100\Td$) are $-1.83\pm 0.57$ pp in ionization, $-0.52\pm 0.23$ pp in metastable count, and $-1.30\pm 0.55$ pp in drift velocity; in helium ($50\Td$), they are $-2.20\pm 1.02$ pp in ionization and $-0.94\pm 0.48$ pp in metastable count.

\begin{table}[!htbp]
  \centering
  \caption{Step-end relative steady-state Pedersen and Hall momentum biases (\%) of \scheme{end2} in the frozen-isotropic constant-$\nu$ crossed-field model at Hall parameter $\beta_{\mathrm H} = \omega_c/\nu = 10$ (exact mixture assembly, matching Eq.~\eqref{eq:mag_closed} to machine precision).}
  \label{tab:mag_end2}
  \small
  \begin{tabular}{@{}rrrr@{}}
    \toprule
    $\nu h$ & $\omega_c h$ & Pedersen bias (\%) & Hall bias (\%) \\
    \midrule
    $0.200$ & $2.00$ & $-36.821$ & $-0.511$ \\
    $0.100$ & $1.00$ & $-8.805$  & $-0.098$ \\
    $0.050$ & $0.50$ & $-2.176$  & $-0.022$ \\
    $0.025$ & $0.25$ & $-0.542$  & $-0.005$ \\
    \bottomrule
  \end{tabular}
\end{table}

\FloatBarrier

\section{Fixed-step GPU timings}
\label{app:gpu_timings}

Table~\ref{tab:argon_timing_full} gives the baseline argon runs with three repeats. The archived runs retain the seed, execution order, and kernel time of every repeat.

\paragraph{GPU kernel comparison.} For \scheme{end2} in argon at $30\Td$ and $\chi_0=0.20$, an individual lane reaches either given endpoint with probability $0.10$. The probability that at least one of 32 lanes reaches that endpoint is $1 - 0.9^{32} \approx 0.97$. The GPU implementation of Algorithm~\ref{alg:end2} combines both groups of tests in one loop. Each lane applies the field push after its first $k_0$ tests, including when $k_0=0$ or $k_1=0$. Lanes testing different endpoints thus share a collision call site. This change reduced the three-repeat median runtime from $2.57$ to $2.00\,\mathrm{s}$ ($1.28\times$) with identical statistics. With diagnostic counters disabled, the speedup was $1.26\times$.

\begin{table}[!htbp]
  \centering
  \caption{Fixed-step GPU timings and deterministic ionization biases for the baseline argon comparison in a prescribed uniform field. Timings use a common synchronized loop ($24$ blocks of $4096$ trajectories, warm-up $768/\Lambda_0$, sampling $1536/\Lambda_0$, medians over three repeats on an RTX 4070 SUPER). The matched-step column gives the cost of \scheme{midP} at the same step size as \scheme{end2}.}
  \label{tab:argon_timing_full}
  \footnotesize
  \setlength{\tabcolsep}{4pt}
  \begin{tabular}{@{}r l ccccc@{}}
    \toprule
    & & \multicolumn{4}{c}{At most $1\%$ ionization bias} & Matched $\chi_0 = 0.40$ \\
    \cmidrule(lr){3-6}\cmidrule(l){7-7}
    $E/n_g$ & Measure & \scheme{single} & \scheme{clip2} & \scheme{midP} & \textbf{\scheme{end2}} & \scheme{midP} \\
    \midrule
    \multirow{2}{*}{$30\Td$} & Step $\chi_0$ (bias) & $0.00625$ ($+0.71\%$) & $0.10$ ($+0.52\%$) & $0.20$ ($+0.78\%$) & $0.40$ ($+0.45\%$) & $0.40$ ($+3.15\%$) \\
      & GPU time (s) & $8.615$ & $3.243$ & $2.171$ & $\mathbf{1.458}$ & $1.549$ \\
    \midrule
    \multirow{2}{*}{$50\Td$} & Step $\chi_0$ (bias) & $0.0125$ ($+0.92\%$) & $0.10$ ($+0.34\%$) & $0.20$ ($+0.56\%$) & $0.40$ ($+0.30\%$) & $0.40$ ($+2.23\%$) \\
      & GPU time (s) & $7.327$ & $3.179$ & $2.173$ & $\mathbf{1.472}$ & $1.563$ \\
    \midrule
    \multirow{2}{*}{$100\Td$} & Step $\chi_0$ (bias) & $0.0125$ ($+0.51\%$) & $0.20$ ($+0.79\%$) & $0.20$ ($+0.39\%$) & $0.40$ ($+0.19\%$) & $0.40$ ($+1.57\%$) \\
      & GPU time (s) & $7.501$ & $2.107$ & $2.190$ & $\mathbf{1.472}$ & $1.595$ \\
    \bottomrule
  \end{tabular}

  \vspace{3pt}
  \parbox{0.96\linewidth}{\footnotesize\emph{Note:} \scheme{single}, \scheme{clip2}, and \scheme{midP} use merged-push Strang splitting (one full push per interior step), and \scheme{end2} uses the single-loop implementation of Algorithm~\ref{alg:end2}. For reference, an asynchronous exponential-clock \scheme{event} kernel that skips candidate-free intervals in a prescribed uniform field takes $0.484$--$0.489\,\mathrm{s}$.}
\end{table}

Because \scheme{dyson3} uses segmented field pushes inside $[0,h]$, we compare it to \emph{within-step exact Poisson}, which samples exponential waiting times and advances the particle between successive tests until the step ends. We restart the clock at each step. For constant $\Lambda$, the exponential distribution is memoryless, so restarting the clock preserves the distribution of the residual waiting time. The exact Poisson loop has no collision truncation error, and at $\chi_0=0.40$ with $\Lambda=\Lambda_0$ it exceeds three candidates with probability $0.078\%$. In the argon benchmark of Table~\ref{tab:argon_timing_full} at $\chi_0=0.40$, \scheme{dyson3} runs faster than the within-step \scheme{event} loop at all three fields. Their respective runtimes are $1.589$ and $1.888\,\mathrm{s}$ at $30\Td$, $1.588$ and $1.942\,\mathrm{s}$ at $50\Td$, and $1.619$ and $1.891\,\mathrm{s}$ at $100\Td$. The bounded schedule avoids the exponential-clock logarithms and caps loop depth at $N\le3$. Single-push \scheme{end2} takes $1.458$--$1.472\,\mathrm{s}$ in the same benchmark. Section~\ref{sec:pic_compat} of the article discusses trajectory segmentation in PIC--MCC.

Table~\ref{tab:end3_timing} gives the five-repeat nitrogen study at a common step and at matched ionization tolerances. Table~\ref{tab:gpu_timing} of the article includes the synchronized \scheme{event} timings from the same nitrogen and argon batches. For the separate asynchronous nitrogen runs we retained the same five seeds, particle count, warm-up and sampling intervals. The exponential clock then runs across step boundaries until the next observation. The median times were $0.48885\,\mathrm{s}$ at $80\Td$ and $0.48942\,\mathrm{s}$ at $150\Td$. The lower block reports a companion five-repeat nitrogen batch comparing classical V\&S (\scheme{single}) at matched deterministic ionization tolerances against interleaved \scheme{end3} anchors at $\chi_0=0.40$ ($1.445\,\mathrm{s}$ at $80\Td$ and $1.476\,\mathrm{s}$ at $150\Td$, within $2.4\%$ of the primary batch).

\begin{table}[H]
  \centering
  \caption{Fixed-step GPU timings in pure nitrogen at a common step and at two ionization accuracy targets. Each entry gives the timed step $\chi_0$ and the median kernel time in seconds over five interleaved repeats on an RTX 4070 SUPER. Runs use 24 blocks of 4096 trajectories with warm-up $768/\Lambda_0$ and sampling $1536/\Lambda_0$. Each accuracy row uses a tested step up to $0.40$ meeting the deterministic target. The lower block gives a companion five-repeat batch pairing classical V\&S (\scheme{single}, deterministic biases $+0.898\%$ at $\chi_0=0.003125$ and $+0.229\%$ at $\chi_0=0.0008$ for $80\Td$; $+0.884\%$ at $\chi_0=0.00625$ and $+0.226\%$ at $\chi_0=0.0016$ for $150\Td$) with interleaved \scheme{end3} anchors.}
  \label{tab:end3_timing}
  \footnotesize
  \begin{tabular}{@{}rl cccc@{}}
    \toprule
    $E/n_g$ & Condition & \scheme{midP} & \scheme{end2} & \scheme{end3} & \scheme{dyson3}\\
    \midrule
    $80\Td$  & $\chi_0=0.40$           & $0.40,\ 1.383$  & $0.40,\ 1.282$  & $0.40,\ 1.412$ & $0.40,\ 1.436$ \\
             & $\le 1\%$ bias       & $0.25,\ 1.717$  & $0.25,\ 1.710$  & $0.40,\ 1.412$ & $0.40,\ 1.436$ \\
             & $\le 0.25\%$ bias    & $0.125,\ 2.443$ & $0.125,\ 2.472$ & $0.40,\ 1.412$ & $0.30,\ 1.614$ \\
    \midrule
    $150\Td$ & $\chi_0=0.40$           & $0.40,\ 1.408$  & $0.40,\ 1.307$  & $0.40,\ 1.441$ & $0.40,\ 1.465$ \\
             & $\le 1\%$ bias       & $0.30,\ 1.615$  & $0.375,\ 1.368$ & $0.40,\ 1.441$ & $0.40,\ 1.465$ \\
             & $\le 0.25\%$ bias    & $0.15,\ 2.270$  & $0.20,\ 1.962$  & $0.40,\ 1.441$ & $0.40,\ 1.465$ \\
    \midrule
    \multicolumn{6}{@{}l}{\emph{Companion paired V\&S batch (interleaved \scheme{end3} anchor at $\chi_0=0.40$)}} \\
    $E/n_g$ & Condition & \multicolumn{2}{c}{\scheme{single} (V\&S)} & \scheme{end3} anchor & \scheme{end3} speedup \\
    \midrule
    $80\Td$  & $\le 1\%$ bias       & \multicolumn{2}{c}{$0.003125,\ 9.544$} & $0.40,\ 1.445$ & $6.60\times$ \\
             & $\le 0.25\%$ bias    & \multicolumn{2}{c}{$0.0008,\ 17.624$}  & $0.40,\ 1.445$ & $12.20\times$ \\
    $150\Td$ & $\le 1\%$ bias       & \multicolumn{2}{c}{$0.00625,\ 8.197$}  & $0.40,\ 1.476$ & $5.55\times$ \\
             & $\le 0.25\%$ bias    & \multicolumn{2}{c}{$0.0016,\ 12.364$}  & $0.40,\ 1.476$ & $8.38\times$ \\
    \bottomrule
  \end{tabular}
\end{table}

\FloatBarrier

\section{Deterministic parameter scans}
\label{app:end3_scans}

Table~\ref{tab:scheme_overview} of the accompanying article summarizes the propagation order, majorant invariance, candidate counts, and field pushes for the eight fixed-step schedules and the continuous-time reference.

The scan compares \scheme{single}, \scheme{clip2}, \scheme{free2}, \scheme{midP}, \scheme{end2}, \scheme{end3}, \scheme{dyson2}, and \scheme{dyson3}. We vary the reduced field in $5\Td$ increments from 60 to $220\Td$ in nitrogen and from 30 to $140\Td$ in argon. In helium, the scan spans 15 to $60\Td$ in $2.5\Td$ increments. We evaluate 40 steps from $0.025$ to $1$ and 18 smaller steps from $0.00025$ to $0.0225$, giving 34,800 schedule--field--step combinations.

At each comparison point, the eight methods share the same velocity grid and its continuous reference. The main grids $(n_r,\ell_{\max},\varepsilon_{\max}/\mathrm{eV})$ are $(176,8,100)$ in argon, $(144,8,196)$ in helium, and $(176,8,225)$ in nitrogen. Medium grids use $(240,10,64)$, $(216,10,144)$, and $(272,10,144)$, respectively. The pointwise grid labels, including quadrature orders and any recovery grids, are in the archived \texttt{pure-grid.csv} and \texttt{fine-step-grid.csv}, together with independently evaluated propagation residuals. The plots start at $70\Td$ in nitrogen because ionization at $60$--$65\Td$ remains sensitive to velocity-grid refinement.

\begin{figure}[!htbp]
  \centering
  \includegraphics[width=\linewidth]{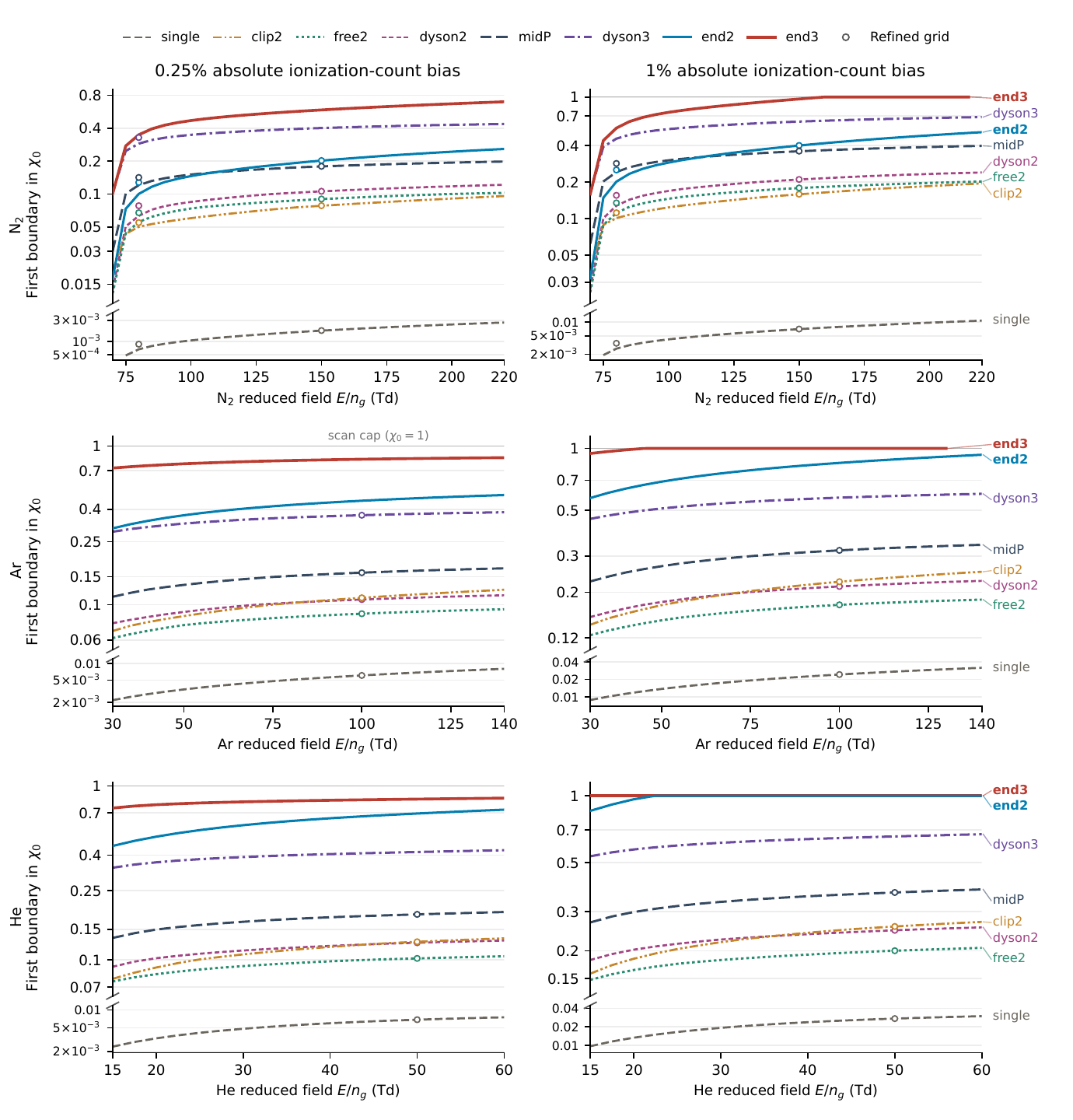}
  \caption{First step crossing of the 0.25\% and 1\% absolute ionization-count bias thresholds. Each panel uses a broken vertical axis to separate the first-order \scheme{single} baseline (lower band) from the seven higher-order schedules (upper panels). Each curve uses a fixed grid at each field, and an open marker denotes a crossing independently located on a finer grid. A value of $\chi_0=1$ indicates that the tolerance holds throughout the scan. A gap indicates that the fixed-grid deterministic eigenvalue solve did not converge before locating the first crossing.}
  \label{fig:end3_step_limits_all}
\end{figure}

At each field, we interpolate the first crossing of an absolute ionization tolerance from below on a fixed velocity grid (Figure~\ref{fig:end3_step_limits_all}). Later returns to the tolerance band do not affect this threshold. In argon at $30\Td$, the $1\%$ crossing for \scheme{end3} is $0.9449$, $0.9448$ and $0.9447$ on grids with 176, 240 and 320 radial cells, respectively.

\begin{table}[!htbp]
\centering
\caption{Nitrogen at $80\Td$: signed \scheme{end3} ionization-count biases (\%) relative to the continuous mode on each grid and interpolated first crossings in $\chi_0$. The grid columns specify radial cells, angular degree and energy cutoff. The 720-cell scan ends at $\chi_0=0.55$.}
\label{tab:end3_grid80}
\small
\begin{tabular}{rrr rrr rr}
\toprule
&&&\multicolumn{3}{c}{Bias at $\chi_0$}&\multicolumn{2}{c}{First crossing}\\
\cmidrule(lr){4-6}\cmidrule(lr){7-8}
$n_r$ & $\ell_{\max}$ & $\varepsilon_{\max}$ (eV) & 0.20 & 0.40 & 0.45 & 0.25\% & 1\%\\
\midrule
320 & 10 & 144 & $-0.0243$ & $-0.2013$ & $-0.2886$ & 0.429 & 0.676\\
440 & 12 & 196 & $-0.0237$ & $-0.1919$ & $-0.2733$ & 0.436 & 0.697\\
560 & 14 & 196 & $-0.0228$ & $-0.1886$ & $-0.2703$ & 0.439 & 0.691\\
720 & 14 & 196 & $-0.0226$ & $-0.1874$ & $-0.2687$ & 0.439 & $>0.55$\\
\bottomrule
\end{tabular}
\end{table}

The timestep expansions use fixed velocity matrices. With piecewise linear cross sections, the error constants may depend on how the grid resolves changes in slope. We therefore check velocity-grid convergence separately from timestep convergence.

At $80\Td$, refining the grid from 176 radial cells and angular degree 8 to 560 cells and degree 14 shifts the $1\%$ ionization crossings from $0.55$ to $0.69$ for \scheme{end3} and from $0.45$ to $0.51$ for \scheme{dyson3}. All four grids in Table~\ref{tab:end3_grid80} place the $0.25\%$ crossing between $0.40$ and $0.45$. At the timed step $0.40$, the last refinement changes the bias by $0.0012$ percentage points. It also raises the radial, thermal and scattering quadrature orders from $(8,7,14)$ to $(10,8,16)$. The 560-cell scan brackets the crossing at $[0.435,0.440]$ and the 720-cell scan at $[0.40,0.45]$, so their agreement after interpolation is less informative than the direct comparison at the timed step.

The \scheme{end3} and \scheme{dyson3} thresholds in Section~\ref{sec:endpoint_steps} use the 560-cell grid at $80\Td$ and the $(208,12,256)$ grid at $150\Td$ from Table~\ref{tab:grids}. At $150\Td$ the \scheme{end3} crossing for the $1\%$ target is $\chi_0=0.966$ on $(208,12,256)$ and $0.949$ on $(144,10,324)$. On the 560-cell grid at $80\Td$, the first $1\%$ crossings are $\chi_0\simeq0.0035$, $0.111$, $0.134$, $0.155$, and $0.284$ for \scheme{single}, \scheme{clip2}, \scheme{free2}, \scheme{dyson2}, and \scheme{midP}, respectively.

In the fixed-grid \scheme{end3} scans, the first unconverged points in argon occur at $\chi_0=0.950$ for $135\Td$ and $\chi_0=0.875$ for $140\Td$. In nitrogen at $220\Td$, the first such point occurs at $\chi_0=0.900$. Separate scans on $(128,8,144)$ in argon and $(144,10,324)$ in nitrogen pass the propagation residual check at all 29 sampled steps from $\chi_0=0.10$ to $1.00$. The signed ionization biases at $\chi_0=1$ are $+0.585\%$, $+0.578\%$, and $-0.632\%$, respectively, and all sampled steps on these grids meet the $1\%$ target.

\subsection{Common-grid comparisons and mixtures}

\begin{figure}[!htbp]
  \centering
  \includegraphics[width=\linewidth]{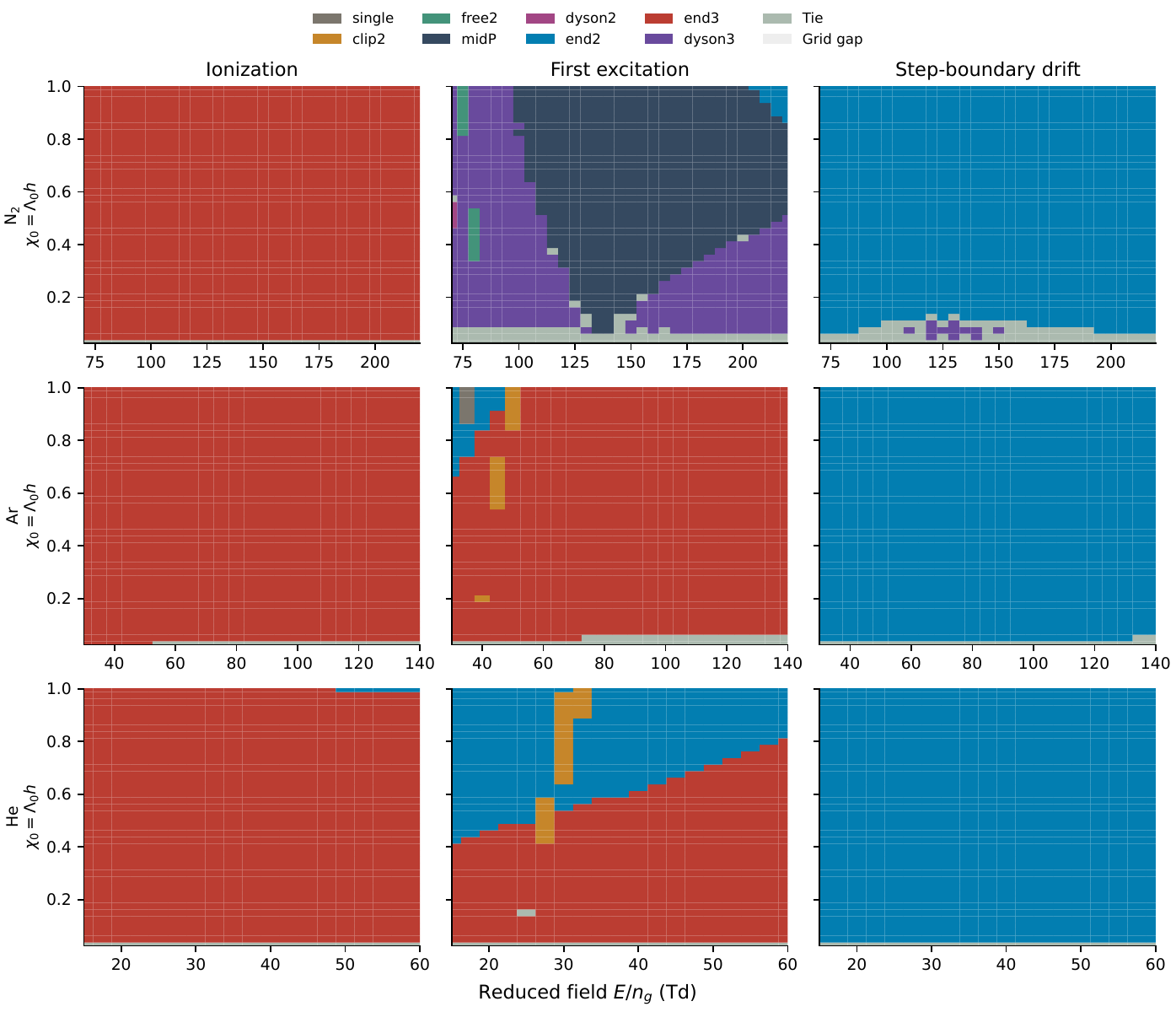}
  \caption{Schedule giving the smallest absolute bias on each common velocity grid. First excitation is the lowest metastable channel in argon and helium, and $v=0\to1$ in nitrogen. The two smallest biases are shown as a tie when their absolute magnitudes differ by at most $10^{-4}$ percentage points. A grid gap denotes an absent common-grid comparison.}
  \label{fig:end3_winners}
\end{figure}

Figure~\ref{fig:end3_winners} compares the smallest absolute bias at each common-grid point. For $\chi_0\ge0.10$, \scheme{end3} gives the smallest ionization bias at all 851 argon points, 698 of 703 helium points, and all 1147 nitrogen points over $70$--$220\Td$. For step-boundary drift, \scheme{end2} has the smallest bias at all those argon and helium points and at 1132 nitrogen points. In nitrogen, \scheme{midP} or \scheme{dyson3} most often minimizes the first vibrational-excitation bias. These rankings use pointwise absolute biases. A narrow band can arise when a signed error changes sign with field. For example, at $\chi_0=0.20$ in argon, the \scheme{clip2} excitation bias goes from $+0.0257\%$ at $35\Td$ to $-0.0004\%$ at $40\Td$ and $-0.0225\%$ at $45\Td$. The threshold curves summarize accuracy over contiguous timestep ranges.

\begin{figure}[!htbp]
  \centering
  \includegraphics[width=0.74\linewidth]{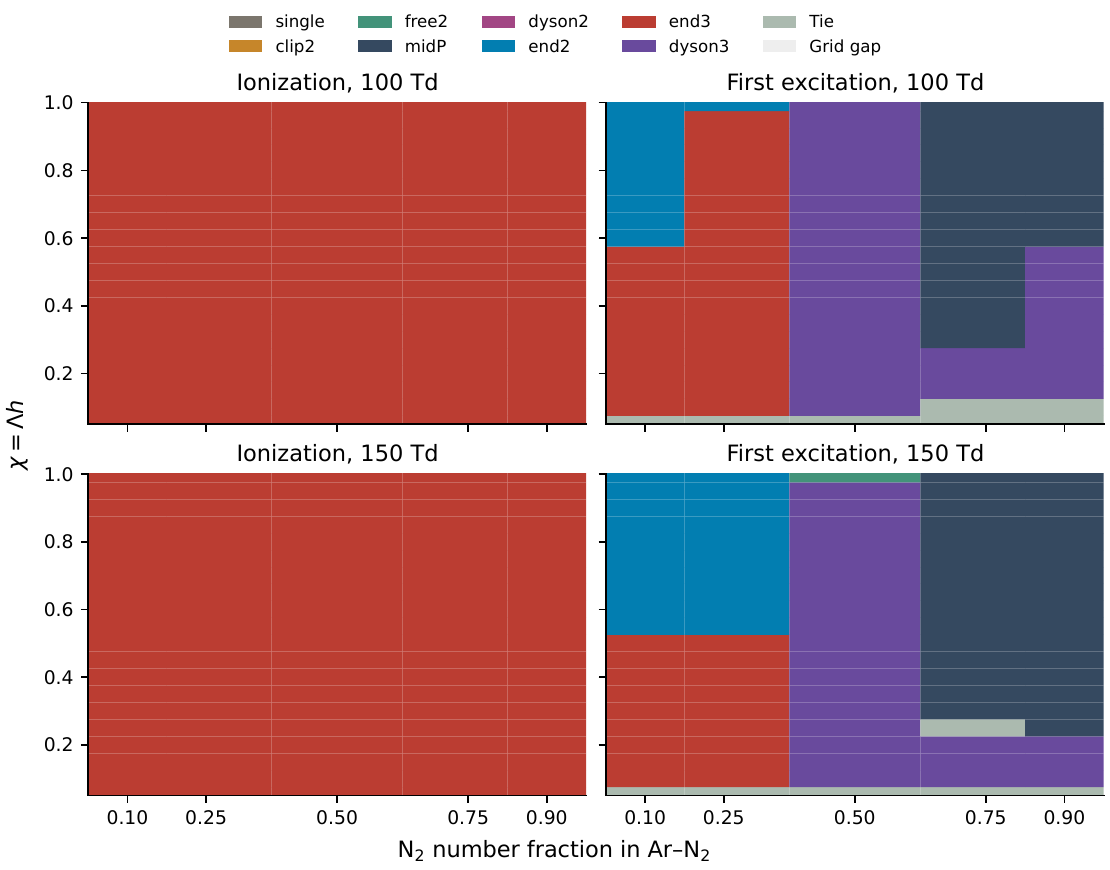}
  \caption{Schedule giving the smallest absolute bias for ionization and nitrogen $v=0\to1$ excitation in argon--nitrogen mixtures at 100 and $150\Td$. The color and tie conventions match Figure~\ref{fig:end3_winners}. Column widths follow the spacing of the sampled nitrogen fractions.}
  \label{fig:end3_mixture}
\end{figure}

\begin{samepage}
An exploratory argon--nitrogen scan adds 4000 method evaluations at five nitrogen number fractions (0.10, 0.25, 0.50, 0.75, and 0.90), five fields (80, 100, 120, 150, and $180\Td$), and 20 steps $\chi=0.05,\ldots,1$. Here $\chi=\Lambda h$, where the sampling majorant $\Lambda$ is the number-fraction-weighted sum of the pure-gas reference majorants. The common grids are $(176,8,225)$ and $(224,10,256)$, with the pointwise choice recorded in \texttt{mixture-grid.csv}. Across the 500 common-grid comparisons, \scheme{end3} gives the smallest absolute bias in ionization at all 500 points and in $v=0\to1$ excitation at 113 points, excluding ties under the criterion of Figure~\ref{fig:end3_winners}. Figure~\ref{fig:end3_mixture} shows the rankings at 100 and $150\Td$. At a nitrogen fraction of 0.25, independent mesh checks for \scheme{end3} at $\chi=1$ give ionization biases of about $+0.24\%$ at both 100 and $150\Td$.

\end{samepage}

\FloatBarrier

\end{document}